\documentclass[aps,prd,preprint,superscriptaddress,preprintnumbers,eqsecnum,showpacs,nolongbibliography,nofootinbib,nobibnotes,noeprint]{revtex4-2}
\usepackage[linkcolor=blue,citecolor=blue,urlcolor=blue,colorlinks=true,breaklinks]{hyperref} 

\usepackage{amsfonts,bm}
\usepackage{amsfonts,amssymb,amsmath}
\usepackage{cases}

\usepackage[export]{adjustbox}
\usepackage{enumitem}
\usepackage[english]{babel}
\usepackage{slashed}
\usepackage{xcolor}
\usepackage{mathtools}
\usepackage[makeroom]{cancel}
\usepackage{color}
 \usepackage{booktabs} 
\usepackage{multirow}
\usepackage{hhline}

\def\srm#1{{\rm{\scriptscriptstyle #1}}}

\newcommand{\be}{\begin{equation}}
\newcommand{\bea}{\begin{eqnarray}}
\newcommand{\ee}{\end{equation}}
\newcommand{\eea}{\end{eqnarray}}

\def\1eq#1{Eq.~(\ref{#1})}

\def\2eqs#1#2{Eqs.~(\ref{#1}) and~(\ref{#2})}
\def\3eqs#1#2#3{Eqs.~(\ref{#1}),~(\ref{#2}) and~(\ref{#3})}

\def\fig#1{Fig.~\ref{#1}}

\def\ie{{\it i.e.}, }
\def\eg{{\it e.g.}, }

\newcommand{\Ls}{ \mathit{L}_{{sg}}}   
\def\g{\Gamma}

\def\s#1{{\scriptscriptstyle #1}}

\newcommand{\fatg}{{\rm{I}}\!\Gamma}

\newcommand{\gb}{\overline{\Gamma}}

\newcommand{\G}{{\mathbb G}}

\def\pslash{p\hspace{-0.18cm}\slash}

\def\MOMt{$\widetilde{\text{MOM}}$}

\DeclareMathOperator{\Tr}{Tr}

\newcommand{\Trc}{\Tr_\srm{C}}

\newcommand{\LambdaUV}{\Lambda_{\srm{UV}}}

\newcommand{\LUV}{L_{\srm{UV}}}

\newcommand{\chicond}{\langle \bar{\psi} \psi\rangle}

\newcommand{\zconv}{z_\srm{as,qg}}

\begin{document}

\title{\texorpdfstring{Multiplicative renormalization \\ of the quark-sector Schwinger-Dyson equations}{Multiplicative renormalization of the quark-sector Schwinger-Dyson equations}}

\author{M.~N.~Ferreira}
\affiliation{\mbox{
Instituto de Física, Universidade Federal do Rio Grande do Sul, Porto Alegre, 150151, Brazil}}

\author{J.~Papavassiliou}
\affiliation{\mbox{Department of Theoretical Physics and IFIC, 
University of Valencia and CSIC},
E-46100, Valencia, Spain}

\begin{abstract}

The derivation of reliable physical 
predictions from the  
Schwinger-Dyson equations (SDEs) of QCD 
depends crucially on the 
successful implementation of the 
non-perturbative multiplicative renormalization. 
In the present work we introduce a novel, 
truncation-free framework for this procedure for the coupled equations that 
control the evolution of the quark propagator and the quark-gluon vertex.
The operational device 
enabling this formulation is the exact algebraic elimination of the renormalization constants from 
the quark-sector SDEs in favor of their own diagrammatic representation.
This algebraic arrangement exposes the underlying ultraviolet cancellations, 
facilitating their smooth realization prior to any numerical computation.
The applicability of this procedure hinges on a simple left-right invariance 
criterion for the vertex SDE, which, in turn, imposes a severe restriction on 
viable truncations. 
Most notably, 
this requirement is naturally satisfied by the coupled system derived from the 
three-particle irreducible effective action, where the straightforward 
application of our procedure yields manifestly cutoff-independent results for the
quark dressing function, the 
constituent quark mass, and the vertex form factors.
Remarkably, an asymptotic analysis corroborated by a detailed numerical study 
reveals that the vertex and mass renormalization constants vanish identically as 
the cutoff tends to infinity. The numerical investigation further demonstrates an 
impressive stability of the quark and vertex form factors as the hard integration 
cutoff is varied over eight orders of magnitude.
Crucially, when this renormalization framework 
is properly implemented, the genuine strength of the interaction kernel is fully exposed, yielding a 
constituent quark mass of approximately $350$~MeV effortlessly and without the 
need for artificial infrared enhancements.

\end{abstract}

\maketitle

\newpage 

\section{Introduction}\label{sec:intro}

Renormalization is of central importance in quantum field theory, connecting sophisticated mathematics with empirical observations. Its 
consistent implementation has historically proven crucial for the development of gauge theories in general, and of the Standard Model of strong 
and electroweak interactions in particular \cite{Schwinger:1948iu,Schwinger:1948yk,Feynman:1948ur,Feynman:1948id,Dyson:1949bp,Bogoliubov:1957yk,Hepp:1966eg,Zimmermann:1969jj,Zimmermann:197390,Symanzik:1970rt,Epstein:19735a,tHooft:1972tcz,tHooft:1971qvi,tHooft:1971akt, tHooft:1973mfk,Lee:1972yxa,Becchi:1975df,Piguet:1995er,Kraus:1997bi}. 
Within the perturbative domain, this procedure translates into a complex,
albeit conceptually transparent book-keeping 
exercise. 
However, within the non-perturbative framework 
of the coupled Schwinger-Dyson equations
(SDEs) of QCD
\cite{Roberts:1994dr,Alkofer:2000wg,
Fischer:2006ub, Binosi:2009qm,Binosi:2008qk,Huber:2018ned,Eichmann:2025wgs}, the 
renormalization procedure,
and especially the implementation of multiplicative renormalization 
(MR),
becomes vastly more intricate \cite{Bloch:2002eq,Bloch:2001wz,Williams:2015cvx}.

Since within a genuine  SDE treatment 
the various components 
(\ie dressed propagators, vertices, and kernels) may not be expanded perturbatively, the crucial underlying 
cancellations must be realized self-consistently within the full non-linear integral 
equations. Due to the subtleties of the non-perturbative dynamics, casual or 
unguided truncations can easily frustrate the underlying field-theoretic mechanisms, leading 
to an incomplete cancellation of ultraviolet divergences. Since obtaining the final 
answers is almost exclusively accomplished by means of laborious numerical treatments, 
residual cutoff dependences – which typically manifest as weak powers of logarithms – are 
practically impossible to identify within the generated data.
Consequently, a controlled implementation of MR
is mandatory to ensure clean physical 
predictions.

To surmount this long-standing hurdle, in this article we introduce a novel 
non-perturbative realization of MR in the quark sector of QCD \cite{Alkofer:2008tt,Williams:2015cvx,Gao:2021wun,Aguilar:2024ciu,Wieland:2026iml,Alkofer:2026zhf}, which yields manifestly finite integral 
equations \emph{prior} to any numerical computation. The operational device 
enabling this formulation is the exact algebraic elimination of the multiplicative 
renormalization constants from the quark-sector SDEs in favor of their own diagrammatic 
representation: by solving for a given renormalization constant $Z$ from its own 
renormalization condition, we express it as a functional combination of fully 
dressed SDE components. 
When injected back into the master equations, these 
newly introduced structures operate as effective counterterms, interacting dynamically 
with the graphs that contain the problematic divergences. 
Consequently, cancellations that are otherwise buried beneath layers of 
diagrammatic complexity are now exposed and transparently realized. 
Once this 
non-perturbative MR has been successfully implemented, one ends up with integral 
equations whose primitive degree of divergence is at most logarithmic; at this stage, 
a standard subtractive renormalization is carried out to eliminate these remaining 
divergences, thereby yielding completely convergent and physically normalized results. 
Crucially, this entire procedure does not rely on a perturbative expansion; rather, 
it proceeds through an exact manipulation of the full non-perturbative kernel.

The successful application of this non-perturbative renormalization procedure 
hinges on a particularly simple structural criterion: since the SDE 
for the quark-gluon vertex can be formulated by treating either the quark or the 
antiquark leg as the primary directional reference, full diagrammatic consistency 
dictates that the underlying kernel must remain strictly invariant under this choice. 
In the absence of such left-right symmetry, the delicate 
cancellations outlined above are inevitably compromised. 

It turns out that, quite interestingly, the SDE of the quark-gluon vertex obtained 
from the three-particle irreducible
(3PI) effective action 
at the three-loop level~\cite{Cornwall:1974vz,Cornwall:1973ts,Berges:2004pu,Berges:2004yj,Alkofer:2008tt,Carrington:2010qq,York:2012ib,Williams:2015cvx} satisfies precisely this crucial criterion. By virtue of this key property, the MR of the coupled SDE 
system -- comprising both the vertex and the quark propagator -- can be carried out 
exactly, leading to completely cutoff-independent expressions. In fact, a detailed 
ultraviolet asymptotic analysis reveals that the resulting renormalization constants, 
$Z_1$ and $Z_m$, {\it vanish identically} as the ultraviolet cutoff is removed ($\LambdaUV^2 \to \infty$). 
While the formal possibility that a renormalization constant may diverge perturbatively 
but vanish non-perturbatively was noted long ago \cite{Collins:1984xc}, 
the quantitative circumstances that may produce such a result within an SDE 
context have remained virtually unexplored. Our derivation establishes that this 
intriguing non-perturbative possibility is indeed realized within the full, unquenched 
framework of QCD.
This analytical derivation is subsequently corroborated by a detailed 
numerical investigation, which demonstrates, in addition to the vanishing behavior of $Z_1$ 
and $Z_m$, an impressive stability of the quark and vertex form factors under vast 
variations of the hard integration cutoff $\LambdaUV^2$ spanning over eight orders of 
magnitude.

Furthermore, this non-perturbative realization of MR can be implemented in two 
equivalent ways. In the first approach, the renormalization constants are 
eliminated from the beginning, rendering the integral equations manifestly finite 
prior to any numerical computation. The second approach preserves the standard 
structure of the SDEs, but determines the renormalization constants dynamically 
from their own conditions at each step of the iterative procedure. Impressively, numerical 
evaluations of the quark mass function, $B(p^2)$, using both 
methods yield identical results within a numerical precision 
of $10^{-4}$. This dual-track convergence provides a 
clear internal consistency check, 
demonstrating that the 
manifest finiteness of the equations and the dynamical determination of the constants 
represent two equivalent facets of the same cancellation mechanism.


The self-consistent implementation of MR carries profound practical 
implications at the level of the quark gap equation. Specifically, within standard 
truncations found in the literature, the resulting gap equations have frequently 
lacked the necessary infrared strength to trigger a phenomenologically  acceptable constituent quark 
mass of approximately $350$~MeV. To circumvent this limitation, conventional 
treatments have often resorted to physically motivated but otherwise artificial enhancements 
of the interaction kernel in the infrared domain, see, \eg  \cite{Fischer:2003rp,Aguilar:2010cn,Aguilar:2018epe}. Our framework demonstrates that 
this missing strength is fundamentally a renormalization artifact, arising from the 
incomplete or compromised realization of the underlying cancellations: with the 
non-perturbative MR program properly executed, the genuine strength of the kernel 
is exposed, yielding the physical chiral mass scale effortlessly and without the 
need for artificial enhancement. This important result is demonstrated in the right 
panel of \fig{A_M_lat}, and will be addressed in greater detail in a forthcoming, 
dedicated publication.

Finally, we note that the present formulation shares some similarities with the approach developed in~\cite{Baker:1976vz}, but differs from it in two important respects. First, the latter relies on differentiating the SDE for the quark mass function, ${\cal M}(p^2)$, and subsequently integrating the resulting equation. Although this strategy is readily applicable for nonzero current quark mass, $m$, its extension to the chiral limit is not straightforward, since in that case the integration constant cannot be fixed by a natural boundary condition. Second, \cite{Baker:1976vz} explicitly uses an on-shell renormalization prescription, whose applicability to confined quarks remains ambiguous. By contrast, our formulation accommodates general renormalization schemes, and is particularly well-suited to the momentum subtraction (MOM) schemes~\cite{Celmaster:1979km,Hasenfratz:1980kn,Braaten:1981dv} commonly employed in SDE and lattice studies~\cite{Martinelli:1994ty,Skullerud:2002ge,Sturm:2009kb,Kizilersu:2021jen,Aguilar:2024ciu,Ferreira:2026gbe}.

The remainder of 
this article is organized as follows:

\vspace{0.15cm}
\noindent
In Sec.~\ref{sec:SDEs} we review our notation and conventions, and set up the 
system of SDEs for the quark propagator and the quark-gluon vertex.

\vspace{0.15cm}
\noindent
In Sec.~\ref{sec:renSDEs} we discuss the renormalization of this coupled system, 
focusing on the subtle complications associated with the non-perturbative 
implementation of MR.

\vspace{0.15cm}
\noindent
In Sec.~\ref{sec:MRQGV} we carry out the exact algebraic elimination of the 
renormalization constants, yielding a manifestly finite vertex SDE expressed 
in terms of an effective 2PI 
\footnote{Throughout this work, $n$-particle-irreducible and $n$-particle-reducible 
structures are abbreviated as $n$PI and $n$PR, respectively.}
Bethe--Salpeter (BS) kernel.

\vspace{0.15cm}
\noindent
In Sec.~\ref{sec:MRAF} the same MR procedure is applied at the level of the quark 
dressing functions. 

\vspace{0.15cm}
\noindent
In Sec.~\ref{sec:MRMass} the implementation of the MR 
in the more complicated case of the constituent quark 
mass is presented in detail.

\vspace{0.15cm}
\noindent
In Sec.~\ref{sec:truncation} we establish the structural criterion on the vertex 
equation in BS form that guarantees non-perturbative renormalizability. In particular, 
we demonstrate that the truncation derived from the three-loop 3PI effective action 
naturally satisfies this requirement.

\vspace{0.15cm}
\noindent
In Sec.~\ref{sec:uv_behavior} we deploy an asymptotic analysis in the Landau gauge 
to demonstrate that this 3PI-based truncation reproduces the correct anomalous 
dimensions. In addition, analytical proofs show that the renormalization constants vanish 
identically in the infinite-cutoff limit.

\vspace{0.15cm}
\noindent
In Sec.~\ref{sec:num} the coupled system of SDEs is solved using lattice 
inputs for the gluon propagator and three-gluon vertex simulated with $N_f = 2 + 1$ 
dynamical quarks. Our main numerical findings are: 
(\textit{i}) chiral symmetry is dynamically broken, with the physical constituent mass scale 
emerging effortlessly without ad-hoc infrared enhancements; 
(\textit{ii}) the quark dressing function, $A(p^2)$, is monotonic for a light quark and 
exhibits only slight non-monotonicity in the chiral limit;
(\textit{iii}) the full cutoff independence of the resulting non-perturbative solutions 
is confirmed over the entire momentum grid;
(\textit{iv}) the two equivalent versions of the SDEs -- the manifestly finite formulation 
and the dynamically determined $Z_1$ setup, -- produce identical results for 
the scalar component $B(p^2)$;
(\textit{v}) the ultraviolet tails of the numerical solutions match the analytical predictions 
for the one-loop anomalous dimensions; and
(\textit{vi}) the numerical evolution of the renormalization constants confirms their 
vanishing behavior as the cutoff tends to infinity.

\vspace{0.15cm}
\noindent
In Sec.~\ref{sec:conc} we discuss the main results and present our conclusions. 

Finally, certain  technical details and specialized derivations are relegated to 
six appendices: App.~\ref{sec:PCR} discusses the power-counting rules used in our non-perturbative considerations; 
in App.~\ref{sec:logint} 
we review 
logarithmically divergent 
integrals and their subtractive renormalization; in App.~\ref{sec:fin} we invoke Weinberg's theorem to demonstrate the finiteness of the renormalized SDE for the quark propagator; App.~\ref{sec:RG} demonstrates that the 3PI-based truncation of the quark sector SDEs displays the correct scaling required by the renormalization group (RG);
App.~\ref{sec:fits} contains the parametric fits used for the numerical inputs; and App.~\ref{sec:pertrel} 
contains some perturbative results used in our analysis and their comparison to the UV tails of the SDE solutions.

\section{\texorpdfstring{SDE\lowercase{s}}{SDEs} of the quark sector\label{sec:SDEs} }

In this section we 
introduce the notation and conventions employed in the ensuing analysis, and 
review the 
coupled system of SDEs that governs the quark propagator and the quark-gluon vertex.

The equations 
and main derivations 
of this article 
are formulated 
in Minkowski space, 
using the 
Feynman rules collected in the  
Appendix~B of \cite{Binosi:2009qm}. 
When numerical computations are required,
the relevant equations will be transformed 
to the Euclidean metric,
following standard 
conversion rules, 
see, \eg Section~IV.~B and Appendix~A of \cite{Aguilar:2024ciu}.
The key ingredients of this work 
are the quark propagator and quark-gluon vertex, together with the corresponding 
SDEs, 
whose multiplicative renormalization is the focal point of this study. 

The quark propagator is 
denoted by $S^{ab}(p) = i \delta^{ab} S(p)$, and is described by the general kinematic decomposition 
\be 
S^{-1}(p) = A(p^2) \slashed{p} - B(p^2)  = A(p^2)\left[ \slashed{p} - {\cal M}(p^2) \right] \,,
\label{quarkprop}
\ee
where $A(p^2)$ and $B(p^2)$ denote the vector and scalar dressing functions 
of the quark propagator, respectively,
and ${\cal M}(p^2) = B(p^2)/A(p^2)$ is 
the renormalization group invariant (RGI)
constituent mass function of the quark.  
At tree-level we have that  
\be 
S_{0}^{-1}(p) = \slashed{p} - m_{\s B} \,, \qquad\qquad 
A_0 = 1, \qquad\qquad  B_0 = m_{\s B}, 
\label{tree-level-S}
\ee
where $m_{\s B}$ 
denotes the bare current quark mass, originating from the Yukawa interactions of the electroweak sector.

The quark-gluon vertex is represented by 
$\g^a_\mu(q,p_2,-p_1) = i g t^a \g_\mu(q,p_2,-p_1)$, where 
$g$ denotes the gauge coupling, while 
$q$ and $p_2$ are the incoming gluon and quark momenta, and $p_1 = q + p_2$ is the outgoing antiquark momentum. 
The $t^a \, (a = 1, 2, \ldots, N^2-1)$ 
are the SU($N$) generators in the fundamental representation, satisfying 
the closed algebra
$[t^a, t^b] = i f^{abc} t^c$, with $f^{abc}$ the totally antisymmetric structure constants. In the case of  SU(3), we have that $t^a = \lambda^a/2$, where $\lambda^a$ are the Gell-Mann matrices. Finally, at tree-level, 
$\g^\mu_{\! 0} = \gamma^\mu$.

In addition, the SDE treatment of  the quark propagator and the quark-gluon vertex involves the 
following correlation functions, originating from the gauge and ghost sectors of the theory: 

($\it i$) 
The gluon propagator in the Landau gauge, 
indicated by $\Delta^{ab}_{\mu\nu}(q) = - i \delta^{ab} \Delta_{\mu\nu}(q)$, with 
\be 
\Delta_{\mu\nu}(q) = P_{\mu\nu}(q)\Delta(q^2) \,, \qquad P_{\mu\nu}(q) \coloneqq g_{\mu\nu} - q_\mu q_\nu/q^2 \,.
\label{gluonprop}
\ee
It is convenient to define also the gluon dressing function, ${\cal Z}(q^2)$,
\be 
{\cal Z}(q^2) \coloneqq q^2\Delta(q^2) \,.
\ee

($\it ii$)  
The three-gluon  and four-gluon 
vertices, denoted by 
$\g^{abc}_{\alpha\mu\nu}(q,r,p) = g f^{abc}\g_{\alpha\mu\nu}(q,r,p)$
and $\g^{abcd}_{\alpha\mu\nu\rho}(q,r,p,t)$,
respectively, describing the gluon self-interactions.

($\it iii$) The relevant ingredients originating from the ghost sector are  
the ghost propagator, \mbox{$D^{ab}(q) = i\delta^{ab}D(q^2)$},
the ghost-gluon vertex, $\G^{abc}_{\mu}(q,p_2,-p_1) = -g f^{abc} \G_{\mu}^{}
(q,p_2,-p_1)$, 
and the quark-ghost scattering kernel, $H^a(q,p_2,-p_1) = - g t^a H(q,p_2,-p_1)$, where $q$, $p_2$, and $p_1 = q + p_2$, denote the momenta of the ghost, quark, and antighost \cite{Ferreira:2023fva}. These particular functions do not enter explicitly in the 
SDEs that we consider; nonetheless, 
they participate in the renormalization 
procedure, because they 
appear in the renormalization conditions [see \1eq{MOM_cond}] and the Slavnov-Taylor identities (STIs)~\cite{Taylor:1971ff,Slavnov:1972fg}. 

 Since we work in the Landau gauge, 
it is natural to consider the 
{\it transversely-projected} quark-gluon and three-gluon vertices, defined as 
\begin{align}
\gb_\mu(q,p_2,-p_1) \coloneqq&\, P_\mu^\nu(q) \g_\nu(q,p_2,-p_1) \,, \nonumber\\ \gb_{\alpha\beta\gamma}(q,r,p) \coloneqq&\, P_\alpha^{\alpha^\prime}(q)P_\beta^{\beta^\prime}(r)P_\gamma^{\gamma^\prime}(p) \g_{\alpha^\prime\mu^\prime\gamma^\prime}(q,r,p) \,. \label{transv_vert}
\end{align}

In particular, the vertex 
$\gb_\mu(q,p_2,-p_1)$
can be decomposed into a basis 
consisting of eight independent tensor structures \cite{Mitter:2014wpa,Cyrol:2017ewj,Gao:2021wun,Aguilar:2024ciu,Ferreira:2025wpu,Ferreira:2026gbe,Alkofer:2026zhf}, 
\be 
\gb^\mu(q,p_2,-p_1) = \sum_{i = 1}^8 \lambda_i(q^2,p_2^2,p_1^2)\bar{\tau}_i^\mu(p_2,-p_1) \,, \qquad \bar{\tau}_i^\mu(p_2,-p_1)\coloneqq P^\mu_{\nu}(q)\tau_i^\nu(p_2,-p_1)\,,  \label{qg_basis}
\ee
where 
\begin{align}
\label{Taus}
    &\tau^\nu_{1}(p_2,-p_1) =\gamma^\nu\,, \quad &&\tau^\nu_{2}(p_2,-p_1) =  (p_1+p_2)^\nu\,, \nonumber \\
    &\tau^\nu_{3}(p_2,-p_1) = (\slashed{p}_1+\slashed{p}_2)\gamma^\nu\,, \quad &&\tau^\nu_{4}(p_2,-p_1) = (\slashed{p}_1-\slashed{p}_2)\gamma^\nu\,,\nonumber\\
    &\tau^\nu_{5}(p_2,-p_1) =  (\slashed{p}_1-\slashed{p}_2)(p_1+p_2)^\nu\,, \quad &&\tau^\nu_{6}(p_2,-p_1) =(\slashed{p}_1+\slashed{p}_2)(p_1+p_2)^\nu\,,\nonumber\\
    &\tau^\nu_{7}(p_2,-p_1) = -\frac{1}{2}[\slashed{p}_1,\slashed{p}_2]\gamma^\nu\,, \quad &&\tau^\nu_{8}(p_2,-p_1) = -\frac{1}{2}[\slashed{p}_1,\slashed{p}_2](p_1+p_2)^\nu \,.
\end{align}
At tree level, $\lambda_1^0 = 1$, and $\lambda_i^0 = 0$ for $i=2, \ldots, 8$.

The unrenormalized correlation functions, $S(p)$ and $\g_\mu(q,p_2,-p_1)$, satisfy the coupled system of SDEs shown in \fig{fig:SDEs}, which read
\cite{Roberts:1994dr,Alkofer:2008tt}
\begin{subequations}\label{SDEs_bare}
\begin{align}
S^{-1}(p) =&\, S_0^{-1}(p) - i \Sigma(p) \,, \label{quark_gap_bare} \\
\g_\mu(q,p_2,-p_1) =&\, \g_\mu^0 + \g^Q_\mu(q,p_2,-p_1) \,, \label{vertex_SDE_bare}
\end{align}
\end{subequations}
where $\Sigma(p)$ and $\g^Q_\mu(q,p_2,-p_1)$ are, respectively, the quark self-energy and the quantum part of the quark-gluon vertex,
\begin{subequations}
\begin{align}
\Sigma(p) \coloneqq&\, - g^2 C_{\rm F}  \!\!\int_k \g_\mu(p-k,k,-p) S(k) \g_\nu^0 \,\Delta^{\mu\nu}(p-k) \,, \label{Sigma_bare} \\
\g^Q_\mu(q,p_2,-p_1) \coloneqq&\, g^2  \!\!\int_k K_{\srm{SD},\mu\sigma}(q,p_2-k,k,-p_1)S(k)\g_\rho^0\,\Delta^{\rho\sigma}(k-p_2) \,, \label{Gamma_Q_bare}
\end{align}
\end{subequations}
with $C_F$ 
denoting the Casimir eigenvalue of the fundamental representation [$C_F = 4/3$ for SU(3)].

\begin{figure}[h!]
\includegraphics[width=0.75\textwidth]{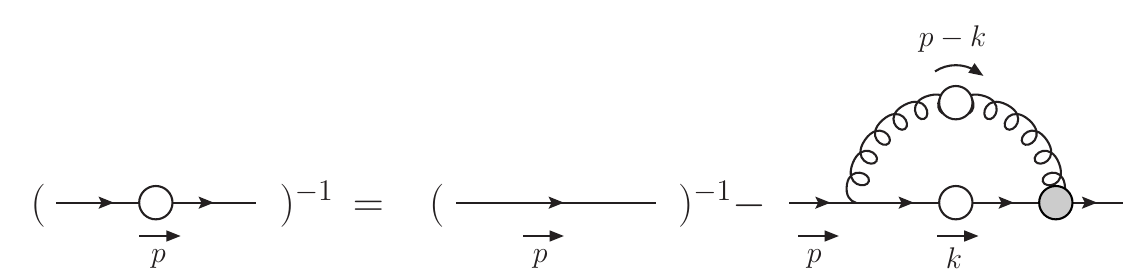}\\
\includegraphics[width=0.75\textwidth]{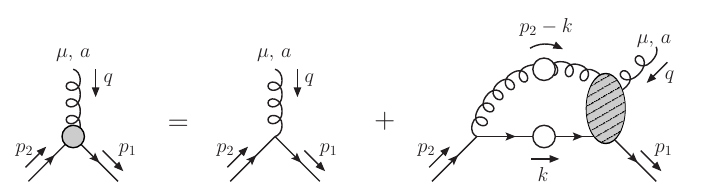}
  \vspace{-0.5cm}
 \caption{System of coupled SDEs for the quark propagator, $S^{ab}(p)$ (top), and quark-gluon vertex, $\g_\mu^a(q,p_2,-p_1)$ (bottom). Circles denote full propagators and 1PI vertices, while the hatched ellipse represents the SDE scattering kernel, $K^{ab}_{\srm{SD},\mu\sigma}(q,p_2-k,k,-p_1)$, whose decomposition into 1PI functions is given in \fig{fig:K_SDE}. }
\label{fig:SDEs_bare}
\end{figure}

\begin{figure}[h!]
 \includegraphics[width=1\textwidth]{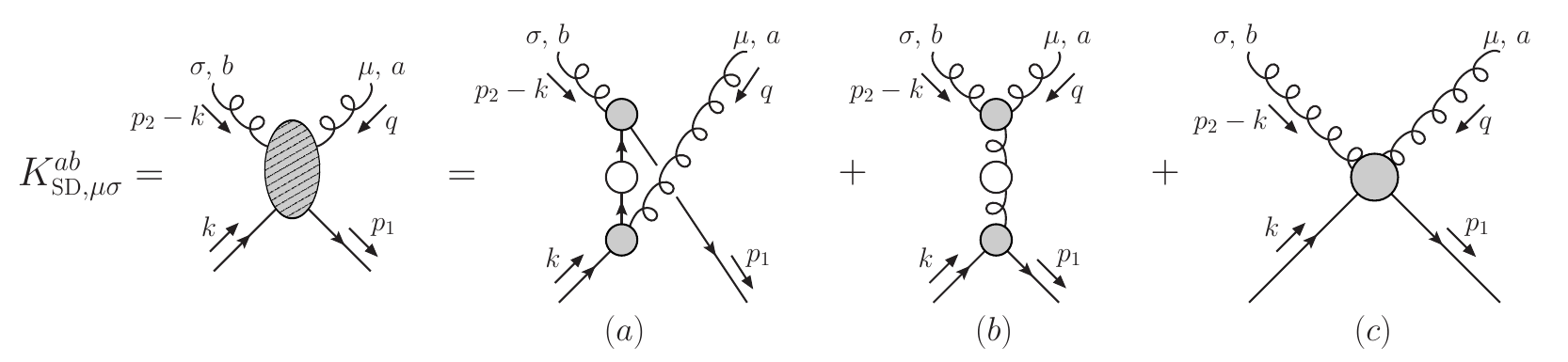}
 \vspace{-1cm}
 \caption{Decomposition of the SDE scattering kernel,  $K^{ab}_{\srm{SD},\mu\sigma}(q,p_2-k,k,-p_1)$, into 1PI functions. Note the appearance of the 1PI four-point function, $\g^{ab}_{\mu\sigma}(q,p_2-k,k,-p_1)$. }
\label{fig:K_SDE}
\end{figure}

In the above integral expressions we 
employ the shorthand notation
\be 
\int_k \coloneqq \frac{1}{(2\pi)^4}\int d^4k \,.
\label{intreg}
\ee
It is understood that a translationally invariant regularization scheme, such as 
dimensional regularization ~\cite{Bollini:1972ui,tHooft:1972tcz,Collins:1984xc}, is implicitly employed to ensure that the various 
algebraic manipulations and key cancellations are safely executed. Beyond this point, and once the measure in \1eq{intreg} has been expressed in hyperspherical coordinates [see \1eq{ang_msr}], we implement a hard ultraviolet cutoff $\Lambda_{\srm{UV}}$ to regulate the radial part of the integration.

For the kernel $K_{\srm{SD}}$ in 
\1eq{Gamma_Q_bare} we write 
\be 
g^2 K_{\srm{SD},\mu\sigma}(q,p_2-k,k,-p_1) \coloneqq \frac{1}{c_{\s K}}\Trc\left [t^a K^{ab}_{\srm{SD},\mu\sigma}(q,p_2-k,k,-p_1) t^b \right] \,, \label{colorless_KSD}
\ee
where $K^{ab}_{\srm{SD},\mu\sigma}(q,p_2-k,k,-p_1)$ denotes the SDE scattering kernel of \fig{fig:K_SDE}, and 
$\Trc$ 
represents the trace over the color
indices; since in the standard normalization $\Tr(t^a t^b) = 
\frac{1}{2} \delta^{ab}$, we have 
that, for SU($N$),  $c_{\s K} \coloneqq \Trc[t^a t^a] = (N^2-1)/2$. We have explicitly factored out a $g^2$,  thus making manifest that the leading contribution to the kernel is of this order. 

We stress that 
$K_\srm{SD}$ is {\it not} 1PI,
due to the presence of the first two graphs in \fig{fig:K_SDE}, which are 1PR. All 
1PI contributions of $K_\srm{SD}$ 
are captured by the 
gluon-gluon-quark-antiquark 
four-point vertex, denoted by 
\mbox{$\g^{ab}_{\mu\sigma}(q,p_2-k,k,-p_1)$}, corresponding to graph $(c)$ in \fig{fig:K_SDE}. 

\begin{figure}[h!]
\includegraphics[width=0.65\textwidth]{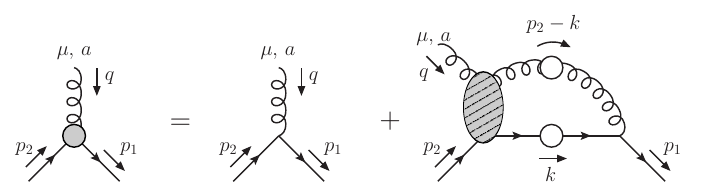}
  \vspace{-0.5cm}
 \caption{The SDE of the quark-gluon vertex constructed from the perspective of the antiquark field.}
\label{fig:vertex_SDE_anti}
\end{figure}

Note that the 
vertex SDE in \fig{fig:SDEs_bare} has been constructed from the perspective of the quark field. An equivalent form of this SDE, derived from the perspective of the antiquark field and shown in \fig{fig:vertex_SDE_anti}, will also be necessary in the ensuing treatment of the MR. Crucially, the kernel in \fig{fig:vertex_SDE_anti}
is {\it identical} to the $K^{ab}_{\srm{SD},\mu\sigma}$ of \fig{fig:K_SDE}.

\section{Renormalization of the quark-sector SDE\texorpdfstring{\lowercase{s}}{s} }\label{sec:renSDEs}

In this section we focus 
on the renormalized 
version of the system of SDEs 
introduced in the previous section, 
placing emphasis on the 
subtleties related to the 
non-perturbative 
implementation of the MR.

\begin{figure}[h!]
\includegraphics[width=0.75\textwidth]{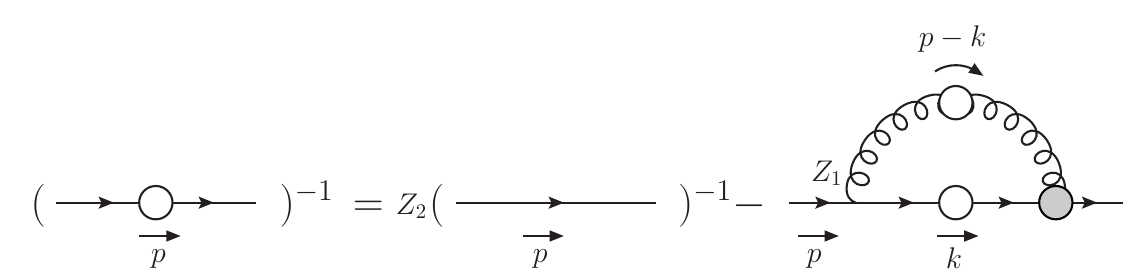}\\
 \includegraphics[width=0.75\textwidth]{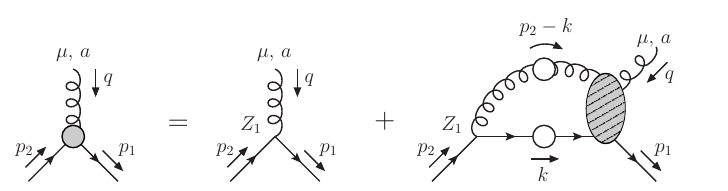}
  \vspace{-0.5cm}
 \caption{SDEs for renormalized  quark propagator $S^{ab}(p)$ (top), and quark-gluon vertex
 $\g_\mu^a(q,p_2,-p_1)$ (bottom). From now on, the circles and ovals denote {\it renormalized} Green's functions and kernels. Note the presence of explicit renormalization constants, $Z_1$ and $Z_2$, multiplying the tree-level terms.}
\label{fig:SDEs}
\end{figure}

All correlation functions
that we consider, together 
with the gauge coupling and the current quark mass, 
are multiplicatively renormalized. 
Specifically, 
denoting the
renormalized quantities with the index ``$R$'', 
we have
\begin{align} 
\label{renconst}
    &S_{\s R}(p)= Z_{2}^{-1} S(p)\,, \qquad \Delta_{\s R}(q^2)= Z^{-1}_{A} \Delta(q^2)\,, \qquad  D_{\s R}(q^2)= Z^{-1}_{c} D(q^2)\,, \nonumber\\
    &\g_{\s R}^{\mu}(q,p_2,-p_1) = Z_1 \g^{\mu}(q,p_2,-p_1)\,, \qquad \g_{\!\s R}^{\alpha\mu\nu}(q,r,p) =  Z_3 \,\g^{\alpha\mu\nu}(q,r,p)\,, \nonumber\\ 
    &H_{\s R}(q,p_2,-p_1) = Z_H H(q,p_2,-p_1) \,, \qquad g_{\s R} = Z_g^{-1} g\,, \qquad m_{\s R} = Z_m^{-1} m \,,
\end{align} 
where the various 
(cutoff-dependent) $Z$ 
denote the corresponding renormalization constants.

The STIs of the theory enforce exact relations among the renormalization constants,
valid to all orders in perturbation theory as well as non-perturbatively. 
The relevant relations 
for our analysis are given by
\be
Z_g^{-1} = Z_1^{-1} Z_A^{1/2} Z_2\, = Z_3^{-1} Z_A^{3/2}  \,.
\label{eq:sti_renorm}
\ee  
Note finally that the renormalization of 
the SD kernel proceeds through the relation
\be
g^2_{\s R} K_{\srm{SD},\mu\sigma}^{\!\s R} = Z_A^{-1} Z_2^{-1} g^2 K_{\srm{SD},\mu\sigma} \,.
\label{Kren}
\ee
Indeed, by virtue of 
\2eqs{renconst}{eq:sti_renorm}, the  
terms $(a)$ and $(b)$ in 
\fig{fig:K_SDE} renormalize as 
in \1eq{Kren}, and so does the 
term $(c)$, given that the 
vertex $\g^{ab}_{\mu\sigma}$ is the 1PI part of 
the four-point function 
$\langle 0 \vert \mathrm{T} \left[ A_{\mu}^a(x_1) A_{\sigma}^b(x_2) \bar{\psi}_i(x_3) \psi_j(x_4)  \right] \vert 0 \rangle$.

The renormalized Green's functions depend on the choice of renormalization scheme 
and scale. We adopt the MOM scheme~\cite{Celmaster:1979km,Hasenfratz:1980kn,Braaten:1981dv}, in which 
propagators assume their tree-level values at the renormalization scale $\mu$. 
Specifying the corresponding condition for the vertices defines distinct 
variants of the MOM prescription; here, we require that the classical form 
factor of the quark-gluon vertex acquire its tree-level value at the totally 
symmetric point, $q^2=r^2=p^2=\mu^2$,
yielding the set of renormalization conditions
\be 
\Delta_{\s R}(\mu^2) = \mu^{-2}\,, \qquad D_{\s R}(\mu^2) = \mu^{-2} \,, \qquad A_{\s R}(\mu^2) = 1 \,, \qquad \lambda_{1}^{\!\s R}(\mu^2,\mu^2,\mu^2) = 1 \,. \label{MOM_cond}
\ee
For related renormalization schemes often employed in lattice studies, such as the \MOMt~and RI/MOM schemes, see~\cite{Martinelli:1994ty,Skullerud:2002ge,Sturm:2009kb,Kizilersu:2021jen,Aguilar:2024ciu,Ferreira:2026gbe}.

In the chiral limit ($m = 0$), the above conditions suffice to completely 
specify the renormalization scheme. Conversely, in the presence of nonvanishing 
current masses, one imposes the additional condition
\be 
B_{\s R}(\mu^2) = m_{\s R}(\mu^2) \,. \label{MOM_cond_2}
\ee
In this case, as explicitly detailed later in \1eq{eq:M_OPE_unified}, $B_{\s R}(\mu^2)$ 
contains contributions from both the perturbative running of the current mass and the 
component generated by dynamical chiral symmetry breaking. Critically, the value of 
$B_{\s R}(\mu^2)$ cannot be treated as a completely free parameter choice; imposing 
a value smaller than that generated by the chiral-limit solution causes the mass 
function to become unphysically negative in the deep ultraviolet. 

To avoid this issue, one must either adopt a two-step procedure that enforces 
a strict lower bound relative to the chiral value, 
or renormalize directly in the far ultraviolet where the dynamical chiral symmetry 
breaking effects have sufficiently decayed. In practice, our choice of $\mu = 10$~GeV 
is explicitly motivated by the latter approach. 
By choosing a sufficiently deep scale, we ensure that $B_{\srm{R}}(\mu^2)$ is 
entirely dominated by the perturbative mass and free from dynamical 
contributions, rendering the resulting values directly comparable to standard 
definitions.

To implement 
the transition from the unrenormalized system of SDEs in \1eq{SDEs_bare}
to the renormalized one we use the relations in 
\1eq{renconst}, the first equality of 
\1eq{eq:sti_renorm}, and \1eq{Kren}.
From this point on, all quantities 
are understood to be renormalized; therefore, in order to simplify the 
notation, we will suppress the index
``$R$'' throughout. 

The correlation functions $S(p)$ and $\g_\mu(q,p_2,-p_1)$ satisfy the coupled system of (renormalized) SDEs shown in \fig{fig:SDEs}, which read
\begin{subequations}\label{SDEs}
\begin{align}
S^{-1}(p) =&\, Z_2 S_0^{-1}(p) - i \Sigma(p) \,, \label{quark_gap} \\
\g_\mu(q,p_2,-p_1) =&\, Z_1 \g_\mu^0 + \g^Q_\mu(q,p_2,-p_1) \,, \label{vertex_SDE}
\end{align}
\end{subequations}
where 
\begin{align}
\Sigma(p) \coloneqq&\, - g^2 C_{\rm F} Z_1 \!\!\int_k \g_\mu(p-k,k,-p) S(k) \g_\nu^0 \,\Delta^{\mu\nu}(p-k) \,, \nonumber\\
\g^Q_\mu(q,p_2,-p_1) \coloneqq&\, g^2 Z_1 \!\!\int_k K_{\srm{SD},\mu\sigma}(q,p_2-k,k,-p_1)S(k)\g_\rho^0\,\Delta^{\rho\sigma}(k-p_2) \,. \label{quantum_parts}
\end{align}

We note that the only place where the renormalization constant 
$Z_2$ appears explicitly is 
in the gap equation of \1eq{quark_gap}, where it 
multiplies the tree-level term 
$S^{-1}_0(p)$.
Instead, $Z_1$ multiplies both  
the corresponding tree-level term 
$\g_\mu^0$ in \1eq{vertex_SDE} 
{\it and} the 
integral expressions that define 
$\Sigma(p)$ and $\g^Q_\mu(q,p_2,-p_1)$  in \1eq{quantum_parts}.  

The divergences associated with the 
tree-level terms are straightforward to handle by means of the so-called ``subtractive renormalization". Specifically, after projecting out the independent tensor structures, the system of equations can be recast as \cite{Eichmann:2025wgs}
\begin{subequations}\label{SDEs_scalar}
\begin{align}
A(p^2) =&\, Z_2 + \Sigma_A(p^2) \,, \label{A_eq}\\
B(p^2) =&\, Z_4 m(\mu^2) + \Sigma_B(p^2)  \,, \label{B_eq}\\
\lambda_i(p_1^2,p_2^2,q^2) =&\, Z_1 \delta_{i,1} + {\cal Q}_i(p_1^2,p_2^2,q^2) \,, \label{lambda_eq} 
\end{align}
\end{subequations}
where 
\begin{subequations}
\begin{align} 
Z_4 \coloneqq&\, Z_2 Z_m \,,
\label{Z4}\\
\Sigma_A(p^2) \coloneqq&\, - \frac{i}{4p^2}\Tr[ \slashed{p}\Sigma(p) ] \,, \label{SigmaA}\\
\Sigma_B(p^2) \coloneqq&\, \frac{i}{4}\Tr[ \Sigma(p) ] \,, \label{SigmaB}\\
{\cal Q}_i(p_1^2,p_2^2,q^2) \coloneqq&\, {\cal P}_i^\mu(p_2,-p_1)\g^Q_\mu(q,p_2,-p_1) \,, \label{LambdaQ}
\end{align}
\end{subequations}
and ${\cal P}_i^\mu(p_2,-p_1)$ denote projectors that extract the form factors of the vertex, \ie \mbox{${\cal P}_i^\mu\g_\mu = \lambda_i$}. For the transversely projected vertex and the basis of \1eq{qg_basis}, the corresponding projectors are given in Eq.~(3.9) of \cite{Aguilar:2024ciu}. 

Then, imposing the MOM prescriptions of \2eqs{MOM_cond}{MOM_cond_2} yields
\begin{subequations}\label{Zs_MOM}
\begin{align}
Z_2 =&\, 1 - \Sigma_A(\mu^2)\,, \label{Z2_MOM} \\
Z_4 =&\, 1 - \frac{\Sigma_B(\mu^2)}{m(\mu^2)}\,, \label{Z4_MOM} \\
Z_1 =&\, 1 - {\cal Q}_1(\mu^2,\mu^2,\mu^2)\,, \label{Z1_MOM}
\end{align}
\end{subequations}
which upon substitution into \1eq{SDEs_scalar} furnishes the renormalized expressions
\begin{subequations}\label{SDEs_scalar_ren}
\begin{align}
A(p^2) =&\, 1 + \Sigma_A(p^2) - \Sigma_A(\mu^2)  \,, \label{A_eq_ren} \\
B(p^2) =&\, m(\mu^2) + \Sigma_B(p^2) - \Sigma_B(\mu^2) \,, \label{B_eq_ren} \\
\lambda_i(p_1^2,p_2^2,q^2) =&\, \delta_{i,1} + {\cal Q}_i(p_1^2,p_2^2,q^2) - \delta_{i,1} {\cal Q}_1(\mu^2,\mu^2,\mu^2) \,. \label{lambda_eq_ren}
\end{align}
\end{subequations}
Hence, the $Z$'s multiplying the tree-level terms amount to appropriate subtractions. In the chiral limit, the $B(p^2)$ is not subtracted, \ie $B(p^2) = \Sigma_B(p^2)$.

\begin{figure}[h!]
 \includegraphics[width=1\textwidth]{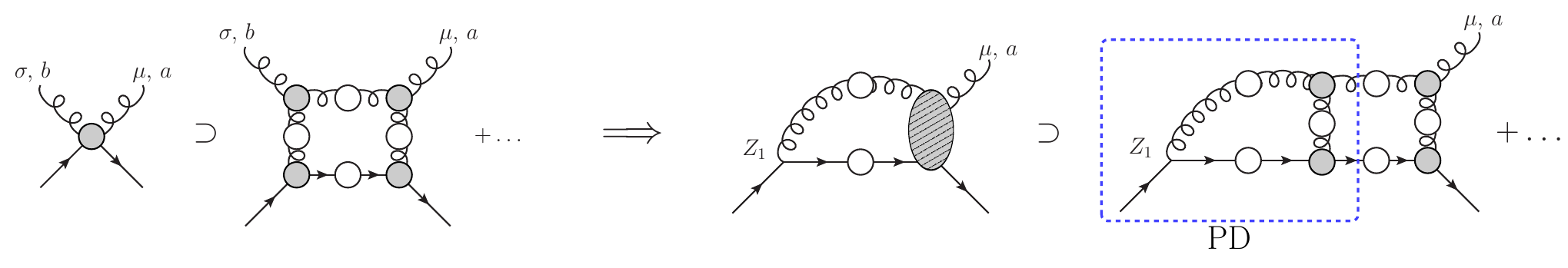}\\ \includegraphics[width=1\textwidth]{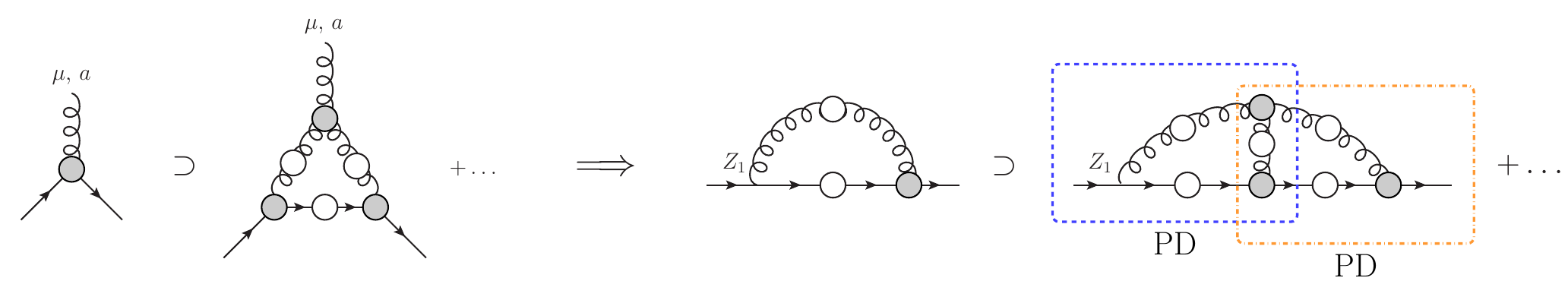}
  \vspace{-1.5cm}
 \caption{Upper panel: Representative example of a box diagram contained in the 
SDE kernel $K^{ab}_{\srm{SD},\mu\sigma}$ through the four-point function 
$\g^{ab}_{\mu\sigma}$; its insertion into the vertex SDE generates a 
superficially divergent subdiagram, highlighted by a blue box.
Bottom panel: Representative example of a non-Abelian triangle graph contained 
in the quark-gluon vertex; its insertion into the quark self-energy
generates overlapping subdivergences, highlighted by blue and orange boxes.}
\label{fig:subdivs}
\end{figure}

Instead, the disposal of  
the $Z_{1}$ that multiplies the integrals in \1eq{quantum_parts} is far more intricate, because the underlying cancellations 
involve
subdivergences that are disguised by the dressed vertices and kernels~\cite{Brown:1989hy,Curtis:1990zs,Curtis:1993py,Bloch:2001wz,Bloch:2002eq,Kizilersu:2009kg}\footnote{ 
Setting $Z_1=1$ gives rise to
a ${\cal M}(p^2)$ with 
incorrect anomalous dimension.
The usual expedient~\cite{Fischer:2003rp,Aguilar:2010cn,Aguilar:2018epe,Ferreira:2025wpu} of 
replacing $Z_1 \int_k \to \int_k {\cal C}(k^2)$,   
with ${\cal C}(k^2) \xrightarrow[]{k^2\to \infty}  \lambda_1(k^2)$, restores the correct RG behavior; however, the infrared completions of 
${\cal C}(k^2)$
introduce artificial momentum-dependences into the SDE kernels.\label{fn:Z1_anomaly}}.
To identify the presence of such subdivergences in the vertex SDE, note that the four-point function, $\g^{ab}_{\mu\sigma}$, in \fig{fig:subdivs} contains 2PR contributions, such as the box diagram in the top panel of \fig{fig:subdivs}. As shown in that panel, the insertion of this diagram into the vertex SDE leads to a subdiagram that is superficially divergent. At the level of the propagator, subdivergences also arise when a triangle diagram from the vertex is inserted into the self-energy, as shown in the bottom panel of \fig{fig:subdivs}; in fact, in this case, the divergences are overlapping.

This type of subdivergence \emph{cannot} be absorbed into any further redefinitions of fields or couplings, since all ingredients in \1eq{quantum_parts} are already renormalized, nor do they cancel by the single subtractions in \1eq{SDEs_scalar_ren}. Instead, they have to be canceled by the $Z_1$ multiplying the integrals. 

In the next three sections we demonstrate how the subdivergences of the quark-sector SDEs are explicitly canceled by the $Z_1$ factors multiplying the quantum corrections, $\Sigma(p)$ and $\g^Q_\mu(q,p_2,-p_1)$. The final outcome of this analysis is a set of closed and \emph{manifestly finite} expressions for the quark propagator and the quark-gluon vertex, with the properties ($P_i$):
\begin{enumerate}[label=({\itshape P}\textsubscript{\arabic*\,})]
\item\label{prop1} Every subdiagram of $\Sigma(p)$ and $\g^Q_\mu(q,p_2,-p_1)$ is finite and expressed in terms of renormalized propagators, the quark-gluon vertex, the BS kernel, defined in \2eqs{K_BS_op}{BSK} 
 [see \fig{fig:vertex_BS}], and certain partial derivatives of these quantities.

\item\label{prop2} The resulting integral expressions do not contain $Z_1$ multiplying them, \ie the multiplicative renormalization constant has been fully canceled against the subdivergences of the original SDEs.

\item\label{prop3} The final diagrams contain, at most, an overall logarithmic divergence, to be canceled by the subtractions in \1eq{SDEs_scalar}. Moreover, in the chiral limit, the equation for $B(p^2)$ is finite, as it should be, given that it does not admit any subtractions.
\end{enumerate}

The strategy employed 
in order to achieve the above results is rather different 
for each of the three basic quantities, namely $\g_\mu(q,p_2,-p_1)$, $A(p^2)$, and $B(p^2)$. Therefore, in the next three sections we treat these cases separately. Nonetheless, the ensuing demonstrations share the same key idea: the full cancellation of the subdivergences is accomplished by using the 
vertex SDE itself in order 
to eliminate every instance of a multiplicative $Z_1$.

The validity of these results rests upon three fundamental assumptions,
labeled by $(A_i)$:

\begin{enumerate}
[label=({\itshape A}\textsubscript{\arabic*\,})]
\item\label{cond1} 
The quark--gluon vertex must simultaneously satisfy the two equivalent SDEs 
displayed in
Fig~\ref{fig:vertex_BS} and in  Fig~\ref{fig:vertex_BS_anti}, derived from the quark and antiquark perspectives, respectively. 
While this condition is automatically 
satisfied in the full theory, it may be violated by uncontrolled truncations.

\item\label{cond2} 
We assume that, up to logarithms, the Green's functions and BS kernels appearing 
in the SDEs decay in the ultraviolet at least as fast as indicated by their 
leading-order perturbative behavior. This assumption is instrumental in 
establishing the power-counting rules in App.~\ref{sec:PCR}, used to demonstrate 
the finiteness of the final expressions. While we do not attempt to rigorously 
prove this property, it is fully consistent with the general features of QCD, 
where higher-order diagrams are suppressed in the ultraviolet by virtue of asymptotic 
freedom and perturbative renormalizability.

\item\label{cond3} 
The gauge-sector Green's functions appearing in the SDEs are treated as external, properly renormalized inputs, which in the ultraviolet approach asymptotically their well-known perturbative forms.

\end{enumerate}

\section{MR of the Quark-gluon vertex}\label{sec:MRQGV}

The treatment of the quark-gluon vertex may be 
initiated by adopting two equivalent procedures, 
one diagrammatic and one algebraic, referred to below as ($\it a$) and ($\it b$), 
respectively. 

\begin{figure}[h!]
 \includegraphics[width=0.75\textwidth]{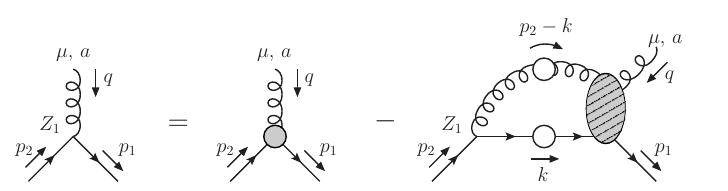}
  \vspace{-0.5cm}
 \caption{The SDE of the quark-gluon vertex rewritten as an equation for $Z_1\g^0_\mu$. }
\label{fig:Z1_eq}
\end{figure}

\begin{figure}[h!]
\includegraphics[width=1\textwidth]{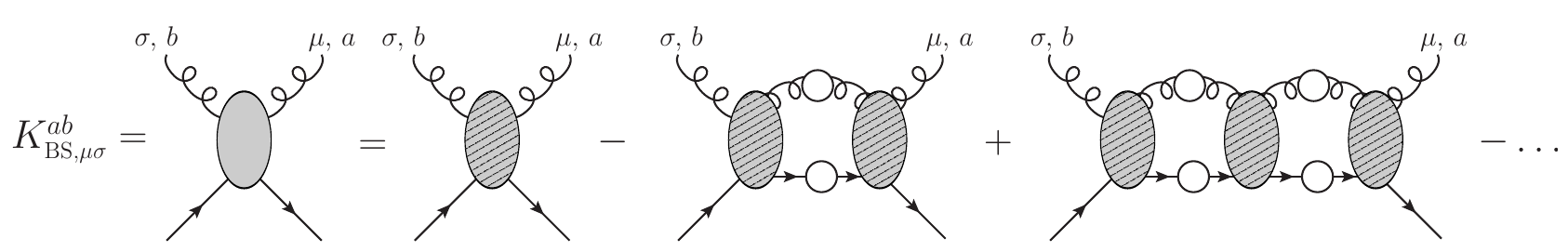}\\
\includegraphics[width=0.65\textwidth]{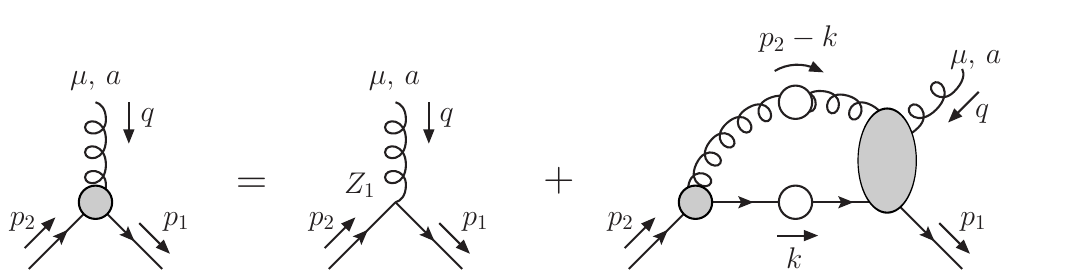}
\caption{Upper panel: relation between the BS kernel and the SDE kernels of \fig{fig:K_SDE}. Bottom panel: the SDE of the quark-gluon vertex cast in BS form. }
\label{fig:vertex_BS}
\end{figure}

($\it a$)
The second line of \fig{fig:SDEs} is rewritten as shown in \fig{fig:Z1_eq}, where $Z_1\g_\mu^0$ appears in isolation on the l.h.s., 
while on the r.h.s. it 
multiplies the loop diagram. Note that although both diagrams on the r.h.s. depend on the momenta $q$, $p_1$, and $p_2$, the term $Z_1\g_\mu^0$ does not; the 
momentum-dependence of the terms on the r.h.s. cancels out exactly as long as the vertex is a solution of the SDE. 
Then, this equation is iterated on itself infinitely many times,
eliminating at each step 
the $Z_1\g_\mu^0$ in favor of the r.h.s. of \fig{fig:Z1_eq}.
This procedure clearly generates terms with alternating signs, 
finally giving rise 
to the effective 
kernel $K_{\srm{BS},\mu\sigma}^{ab}$, shown  diagrammatically in the first line of \fig{fig:vertex_BS}. This kernel corresponds precisely to the so-called BS kernel, 
known from the early QED analyses  
(see, \eg Ch.~19 of \cite{Bjorken:1965zz}). 

 ($\it b$)
The original SDE of \fig{vertex_SDE} is written in operator notation as
\be 
\g = Z_1 \g^0 + g^2 Z_1 K_\srm{SD} S \Delta\g^0  = \left[ 1 + g^2 K_\srm{SD}S\Delta \right] Z_1 \g^0\,, \label{vertex_SDE_operator}
\ee
where we suppress all indices, and interpret $g^2 K_\srm{SD} S\Delta$ as an integral operator. The above equation can be formally solved for $Z_1 \g^0$ as
\be 
Z_1 \g^0 = \left[ 1 + g^2 K_\srm{SD}S\Delta \right]^{-1}\g \,,
\ee
which substituted back in the first line of \1eq{vertex_SDE_operator} yields
\be 
\g = Z_1 \g^0 + g^2 K^\prime S \Delta \g \,, \label{SDE_BS_operator}
\ee
where we define the kernel $K^{\prime}$ as 
\be 
K^{\prime}   \coloneqq K_\srm{SD} S \Delta \left[ 1 + g^2 K_\srm{SD} S\Delta \right]^{-1} ( S \Delta ) ^{-1}\,. \label{K_BS_op}
\ee
If we 
formally expand \1eq{K_BS_op} in powers of $g^2 K_\srm{SD} S\Delta$, we obtain
\be 
K^{\prime} = K_\srm{SD} - g^2 K_\srm{SD}S \Delta K_\srm{SD} + g^4 K_\srm{SD}S \Delta K_\srm{SD}S \Delta K_\srm{SD} - g^6 K_\srm{SD}S \Delta K_\srm{SD}S \Delta K_\srm{SD}S \Delta K_\srm{SD}  + \ldots \,,
\label{BSK}
\ee
which is none other than the alternating series in \fig{fig:vertex_BS}.
Thus, we conclude that 
$K^{\prime} = K_\srm{BS}$, namely the 
BS kernel defined in $(a)$.

From $(a)$ and $(b)$ follows that 
the resulting SDE for the 
quark-gluon vertex is obtained by 
recasting 
the $\g^Q_\mu(q,p_2,-p_1)$
of \1eq{quantum_parts}
into the form 
\be
\g^Q_\mu(q,p_2,-p_1) =  g^2  \!\!\int_k 
K_{\srm{BS},\mu\sigma}(q,p_2-k,k,-p_1)S(k)\g_\rho(k-p_2,p_2,-k)\Delta^{\rho\sigma}(k-p_2) \,, 
\label{skeleton}
\ee
where the renormalization constant $Z_1$ has been traded for the 
new kernel $K_{\srm{BS}}$ 
and a fully-dressed 
quark-gluon vertex, thus satisfying property \ref{prop2}. In analogy to \1eq{colorless_KSD}, in the above equation, we define 
\be 
g^2 K_{\srm{BS},\mu\sigma}(q,p_2-k,k,-p_1) \coloneqq \frac{1}{c_{\s K}}\Trc\left [t^a K^{ab}_{\srm{BS},\mu\sigma}(q,p_2-k,k,-p_1) t^b \right] \,.
\ee

\begin{figure}[h!]
 \includegraphics[width=1\textwidth]{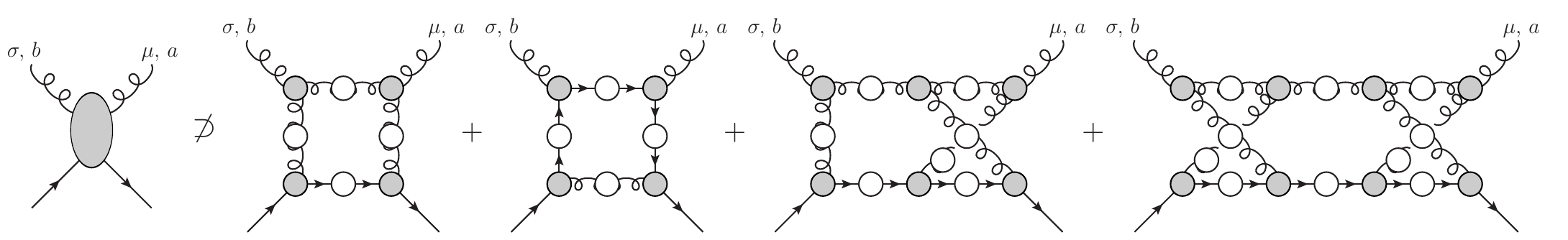}
  \vspace{-1cm} 
 \caption{Examples of 2PR diagrams, which are \emph{not} present in the BS kernel $K^{ab}_{\srm{BS},\mu\sigma}$.}
\label{fig:BS_kernel_2PR}
\end{figure}

The alternative version of 
$\g^Q_\mu(q,p_2,-p_1)$ 
given in \1eq{skeleton}
is 
instrumental for implementing
MR at the level of the 
quark-gluon vertex. 
In particular, the 
alternating signs in 
\1eq{BSK} guarantee 
that all 2PR diagrams in the quark-gluon channel cancel identically. Here the term  
2PR denotes those diagrams that are obtained 
as a repetition of two or more basic structures connected by a quark and a gluon propagator, see examples in \fig{fig:BS_kernel_2PR}. Indeed, such 2PR contributions are automatically generated by the iteration of the vertex BSE in the second line of \fig{fig:vertex_BS} into itself; consequently, 
their inclusion in the kernel would lead to overcounting.

\begin{figure}[h!]
 \includegraphics[width=1\textwidth]{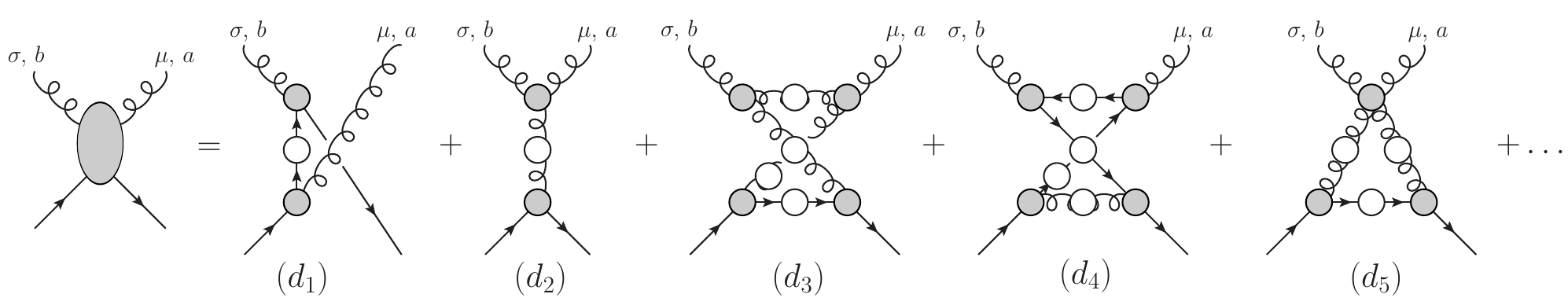}
  \vspace{-1cm} 
 \caption{Skeleton expansion of the BS kernel, $K^{ab}_{\srm{BS},\mu\sigma}$, which contains only 2PI diagrams.}
\label{fig:BS_kernel_skeleton}
\end{figure}

Thus $K^{ab}_{\srm{BS},\mu\sigma}$ is 2PI, representing 
the standard BS kernel structure\footnote{
In QED, the photon-perspective vertex SDE yields a BS kernel that is 2PI in the electron-positron  channel~\cite{Bjorken:1965zz}. In QCD, the gluon-perspective SDE contains the tree-level four-gluon vertex~\cite{Alkofer:2007qf,Fischer:2008sp}, which complicates the analysis. Instead, our (anti)quark-perspective SDEs are simpler and sufficient for demonstrating the MR.}. Its skeleton expansion is shown in \fig{fig:BS_kernel_skeleton} up to the one-loop dressed level, where it comprises one-particle exchange diagrams, crossed ladders, and a triangle diagram containing the dressed four-gluon vertex.

At this stage, simple power counting following the rules in App.~\ref{sec:PCR}, 
in conjunction with assumption~\ref{cond2}, indicates that all loop diagrams 
in the skeleton decomposition of $K^{ab}_{\srm{BS},\mu\sigma}$, such as $(d_3)$, 
$(d_4)$, and $(d_5)$ in \fig{fig:BS_kernel_skeleton}, are convergent. In 
particular, the superficial degree of divergence, $\omega$, of any such graph 
is determined by the standard expression~\cite{Pascual:1984zb}
\begin{equation}
\omega = 4 - \frac{3}{2}E_q - E_g -E_c \,,
\label{sdofd}
\end{equation}
where $E_q$, $E_g$, and $E_c$ denote the number of external quark or antiquark, 
gluon, and ghost legs, respectively. Consequently, for $E_q = E_g = 2$ and 
$E_c = 0$, we find that $\omega = -1$, which corresponds to a convergent radial 
integral akin to 
$\int^{\Lambda_{\scalebox{0.65}{$\srm{UV}$}}}\!dx/x^2$.

Furthermore, all potentially divergent subdiagrams of $K^{ab}_{\srm{BS},\mu\sigma}$ have field content corresponding to primitively divergent Green's functions of QCD, namely, propagators, three-point functions, and the four-gluon vertex. Such contributions are already incorporated into the fully dressed propagators and vertices that constitute the skeleton diagrams. Thus, no primitively divergent subgraphs remain explicitly in the skeleton expansion.

Then, 
assumption~\ref{cond2} ensures that the dressings of the constituent components 
(propagators and vertices) give rise to an integral that is  
at least as convergent as 
\begin{equation}
\int^{\LambdaUV} \frac{dx}{x^2 \ln^{\gamma} \!x} \,,
\label{conint}
\end{equation}
where the exponent $\gamma$ represents the sum of the anomalous dimensions of all those components.  Since the integral in \1eq{conint} converges for any value of 
$\gamma$, so do all loop diagrams of $K^{ab}_{\srm{BS},\mu\sigma}$.

Moreover, because the kernel is 2PI, it does not generate subdivergences when inserted in the SDE of \fig{fig:vertex_BS}. Hence, the SDE in \fig{fig:vertex_BS} contains only the logarithmic divergence from the overall integral, which is eliminated by the subtraction in \1eq{SDEs_scalar}. Thus,  the key properties 
\ref{prop1} and 
\ref{prop3} are duly satisfied.

We also point out that the 2PI nature of $K^{ab}_{\srm{BS},\mu\sigma}$ avoids the overcounting that would otherwise appear if we were to dress all vertices in the original SDE of \fig{fig:SDEs}.

\begin{figure}[h!]
 \includegraphics[width=0.65\textwidth]{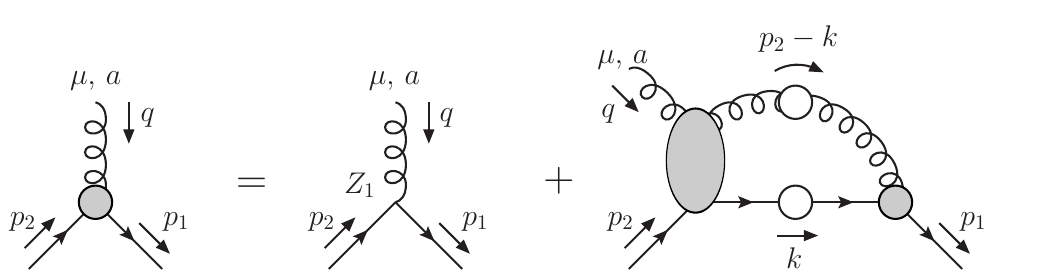}
  \vspace{-0.5cm}
 \caption{Equivalent form of the vertex SDE, written with the dressed quark-gluon vertex attached to the antiquark.}
\label{fig:vertex_BS_anti}
\end{figure}

To conclude, we can repeat the same analysis starting with the vertex SDE derived from the antiquark perspective, \ie \fig{fig:vertex_SDE_anti}. The multiplicative renormalization can then be carried out in the same way as before, leading to the SDE in BS form shown in \fig{fig:vertex_BS_anti}, whose kernel is exactly the same $K_{\srm{BS},\mu\sigma}^{ab}$ of \fig{fig:vertex_BS}.

\begin{figure}[h!]
  \centering
  $\vcenter{\hbox{\includegraphics[width=0.57\textwidth]{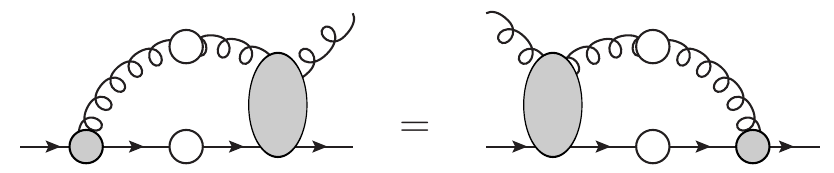}}}$
  \!\!\!\!$\Longrightarrow$\,  $\vcenter{\hbox{\includegraphics[width=0.38\textwidth]{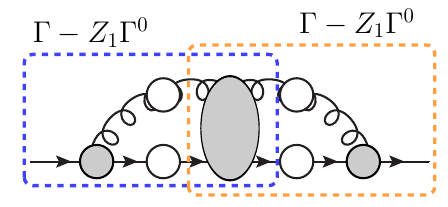}}}$
  \caption{The quark-antiquark symmetry of the BS kernel, $K_{\srm{BS},\mu\sigma}^{ab}$,
  depicted on the left, ensures that the two-loop self-energy diagram on the right can be reinterpreted as one-loop diagrams with vertex corrections of the vertex on either the quark or antiquark leg.}
  \label{fig:kernel_criterion}
\end{figure}

The fact that the vertex satisfies both SDEs in Figs.~\ref{fig:vertex_BS} and~\ref{fig:vertex_BS_anti} 
with the exact same BS kernel plays a key role in implementing MR at the level of the gap equation.  Indeed, the 
equivalence of these two forms ensures the equality of the two diagrams in the 
left panel of \fig{fig:kernel_criterion}, as well as of their tensor projections 
and derivatives. In turn, this geometric identity establishes that, within a 
two-loop self-energy diagram, the divergent subintegrations can be viewed as a 
correction to the vertex on either the quark or antiquark leg, as displayed in the right panel of \fig{fig:kernel_criterion}. In the following sections, we will 
exploit this duality to cancel all subdivergences of the quark self-energy through 
purely algebraic rearrangements.

\section{MR of the quark vector dressing function}\label{sec:MRAF}

We next consider the SDE for $A(p^2)$, given in \1eq{SDEs_scalar},
and focus on the 
quark self-energy 
$\Sigma(p)$ given in 
\1eq{quantum_parts}.
Clearly, as 
in the case of the quark-gluon vertex, 
the multiplication of 
the corresponding integral by the 
cutoff-dependent constant $Z_1$
requires the systematic 
implementation of 
the MR. 

It is advantageous 
to employ the following 
basic result, 
\be
\Tr\left[ \slashed{p}\, \Sigma(p) \right] = \frac{1}{3} \,p^2 P^{\mu\nu}(p)\Tr\left[ \gamma_\nu \frac{\partial \Sigma(p) }{\partial p^\mu} \right] \,,
\label{ident}
\ee
which can be easily 
demonstrated by using  simply that 
the general tensorial decomposition 
of $\Sigma(p)$ 
assumes the form 
$\Sigma(p) = a_1(p^2) \slashed{p} + a_2(p^2)$.

 Using  \1eq{ident} 
 into \2eqs{A_eq}{SigmaA}, we may 
 express $A(p^2)$ in terms of the derivative $\partial \Sigma(p)/\partial p^\mu$ as  
\be 
A(p^2) = Z_2 - \frac{i}{12}P^{\mu\nu}(p)\Tr\left[ \gamma_\nu \frac{\partial \Sigma(p) }{\partial p^\mu} \right] \,. \label{A_dSigma}
\ee
This alternative form of 
writing the equation for 
$A(p^2)$ is particularly useful,
because, due to the presence of the derivative, the  
degree of divergence of 
the terms involved is reduced. 

\begin{figure}[h!]
 \includegraphics[width=0.8\textwidth]{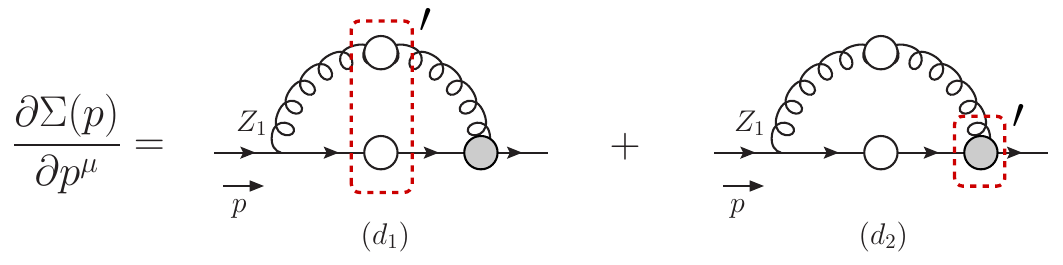}
 \vspace{-0.5cm}
 \caption{The SDE for $\partial \Sigma(p)/\partial p^\mu$. The 
 red-dashed rectangles with a prime symbol attached to their upper-right corner indicate that the quantities inside them are differentiated w.r.t. $p^\mu$.}
\label{fig:dSigma_trick1}
\end{figure}

The SDE for the derivative $\partial \Sigma(p)/\partial p^\mu$ is shown in \fig{fig:dSigma_trick1}, and is derived by differentiating the first line of \fig{fig:SDEs} w.r.t. $p^\mu$ and recalling that $Z_1\g^0_\mu$ does not depend on the momenta. 
In general, we denote the part of a diagram undergoing differentiation by 
enclosing it within a red-dashed box carrying a prime symbol at its 
upper-right corner.

On a purely operational level, note that  
while the derivative in diagram $(d_1)$ acts 
on both propagators, one may route the virtual momentum such that it acts on 
only one of them. For the purposes of this presentation, it is logistically 
advantageous to have the derivative act on the internal quark propagator; 
we have explicitly confirmed that the alternate routing through the 
gluon propagator furnishes precisely the same answer, albeit by means of 
more complicated algebraic operations.

Then, due to the derivatives of the quark propagator and the vertex, power counting 
implies that the superficial degree of divergence of the overall integration 
in $\partial \Sigma(p)/\partial p^\mu$ is logarithmic rather than linear. 

\begin{figure}[h!]
\includegraphics[width=0.85\textwidth]{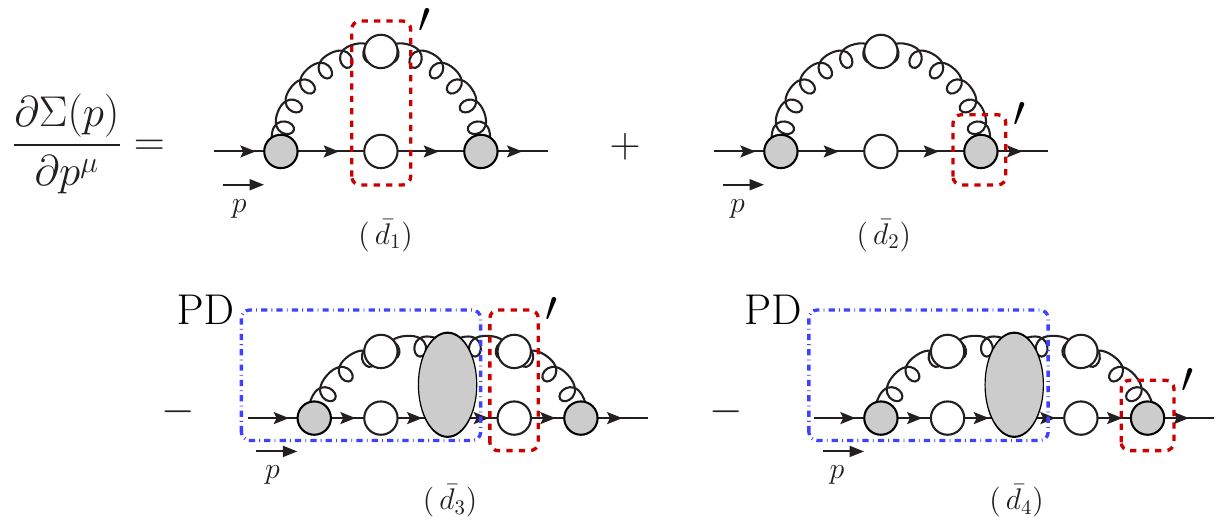}
 \vspace{-0.5cm}
 \caption{The SDE for $\partial \Sigma(p)/\partial p^\mu$ after using the second line of \fig{fig:vertex_BS}  to eliminate $Z_1\g^0_\mu$ in \fig{fig:dSigma_trick1}. The blue boxes highlight subdivergences.}
\label{fig:dSigma_trick2}
\end{figure}

It remains to carry out the multiplicative part of the renormalization, \ie the systematic cancellation of subdivergences. To that end, we begin by using the SDE in the first line of \fig{fig:vertex_BS} to eliminate $Z_1\g^0_\mu$, yielding the expression in \fig{fig:dSigma_trick2}.

\begin{figure}[h!]
 \includegraphics[width=1\textwidth]{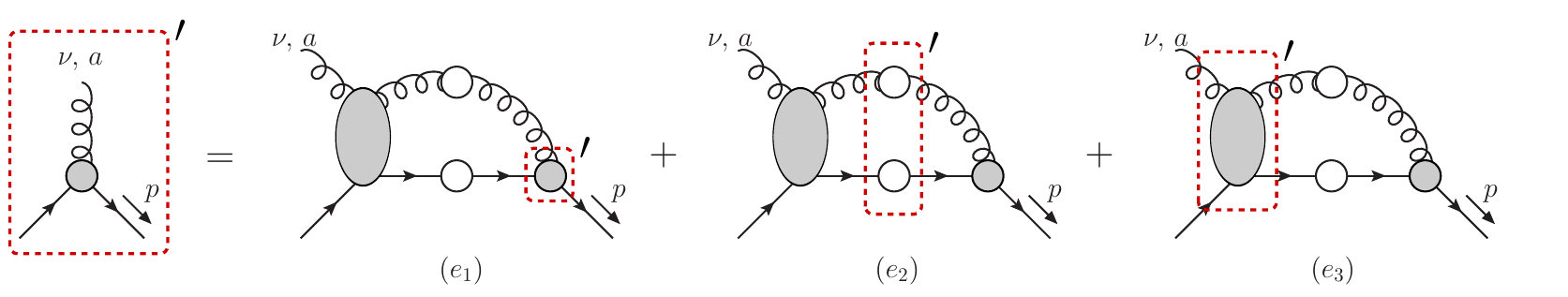}
 \vspace{-1cm} 
 \caption{The SDE for $\partial \Gamma_\nu(p-k,k,-p)/\partial p^\mu$. }
\label{fig:dVertex_SDE}
\end{figure}

At this point, \fig{fig:dSigma_trick2} no longer contains $Z_1$, and displays the subdivergences explicitly. To cancel them, we use the SDE for $\partial \Gamma_\nu(p-k,k,-p)/\partial p^\mu$ shown in \fig{fig:dVertex_SDE}, which is
obtained by differentiating \fig{fig:vertex_BS_anti} with respect to the antiquark leg. 
Crucially, since $Z_1 \g^0_\mu$ is momentum-independent, it drops out of the 
SDE for $\partial \Gamma_\nu(p-k,k,-p)/\partial p^\mu$. This property is 
precisely what allows us to eliminate the subdivergences of \fig{fig:dSigma_trick2} 
without reintroducing a factor of $Z_1$.

\begin{figure}[h!]
 \includegraphics[width=0.75\textwidth]{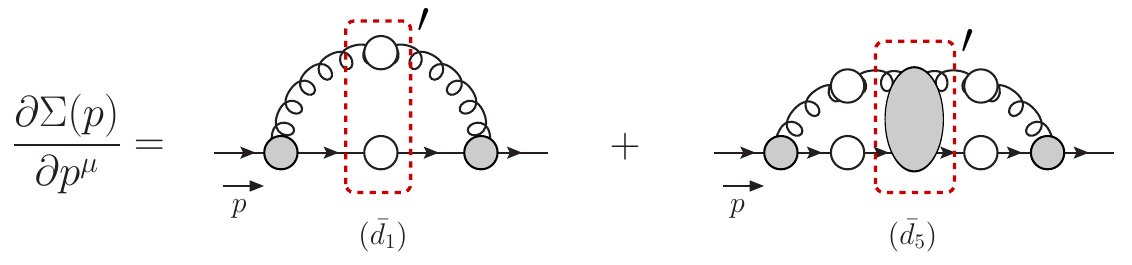}
 \vspace{-0.5cm}
 \caption{The final dynamical equation for $\partial \Sigma(p)/\partial p^\mu$. }
\label{fig:dSigma_trick3}
\end{figure}

Indeed, inserting \fig{fig:dVertex_SDE} into diagram $\bar{d}_2$ of 
\fig{fig:dSigma_trick2} generates two terms identical to $\bar{d}_3$ and 
$\bar{d}_4$ but with the opposite sign---causing them to cancel completely---together 
with a new diagram involving the derivative of the BS kernel.
Specifically, we obtain the result shown in \fig{fig:dSigma_trick3}, where, owing to the derivative of $K^{ab}_{\mu\sigma}$, the subintegrations in diagram $\bar{d_5}$ are all finite. Thus, properties \ref{prop1} and \ref{prop2} 
listed at the end of 
Sec.~\ref{sec:SDEs}
have been established.
We therefore focus next on property \ref{prop3}, showing 
that the overall integration 
of diagrams $\bar{d_1}$
and $\bar{d_5}$ in 
\fig{fig:dSigma_trick3} diverges at most logarithmically.

\subsection[Diagram (d1)]{Diagram \texorpdfstring{($\bar{d}_1$)}{(d1)}}
\label{d1_fin}

For diagram $(\bar{d_1}$), property \ref{prop3} follows from direct power counting. In fact, as we will demonstrate below, $(\bar{d_1}$) turns out to be completely finite. 

There is a general observation that hints from the outset at the possibility 
of a finite result, providing a qualitative shortcut for the reader wishing to bypass 
the detailed algebra.
Specifically, we note that when all ingredients inside 
$(\bar{d}_1)$ assume tree-level expressions, 
the derivative acting on the unique internal quark propagator is equivalent to 
the derivative acting on the entire diagram, 
which is  
precisely the one-loop quark self-energy, 
$\Sigma^{(1)}(p)$, in the Landau gauge, known to be ultraviolet finite\footnote{In 
fact, within strict dimensional regularization, $\Sigma^{(1)}(p)=0$. This is 
no longer true at two loops, where $\Sigma^{(2)}(p)$ exhibits an 
ultraviolet divergence~\cite{Fleischer:1998dw}.}. Our comprehensive demonstration, although not 
structured around this tree-level shortcut, reveals that this 
one-loop finiteness persists even after 
all quantum corrections have been supplied.

\subsubsection{General structure}

To see this in some detail, 
we consider diagram $(\bar{d_1})_{\mu}$, 
which, up to irrelevant prefactors, reads
\be
(\bar{d_1})_{\mu} = \int_k \Gamma^{\alpha}\,
\frac{\partial S(q)}{\partial p^\mu} \,
\,\Gamma^{\beta}
\, \Delta_{\alpha\beta}(k)
 \,,
\label{d_1}
\ee
with $\Gamma^{\alpha} = 
\Gamma^{\alpha}(-k,k+p,-p)$
and 
$\Gamma^{\beta} = 
\Gamma^{\beta}(k,p,-k-p)$,
and have set 
$q\coloneqq k+p$ in the argument of the quark propagator. 
Since
\mbox{$\partial f(q)/\partial p^\mu = \partial f(q)/ \partial q^\mu
$}, 
we have that 

\be
\frac{\partial S(q)}{\partial p^\mu}
 = -S(q) \frac{\partial S^{-1}(q)}{\partial p^\mu} S(q)
 = -
 S(q)\left[\gamma_{\mu} A(q^2) + 2 q_{\mu}\slashed{q} 
 \frac {\partial A(q^2)}{\partial q^2} 
 - 2 q_{\mu} \frac {\partial B(q^2)}{\partial q^2} \right] S(q) \,,
 \ee
and, changing the integration variable from $k$ to $k+p$, we obtain
\be
(\bar{d_1})_{\mu} = 
{\cal A}_{\mu}+
{\cal B}_{\mu}
+
{\cal C}_{\mu}
\,,
\ee
with
\begin{subequations}
\label{eq:threed}
\begin{align}
{\cal A}_{\mu} &=  -\int_k \Gamma^{\alpha}\, 
S(k) \gamma_{\mu} 
S(k)
\,\Gamma^{\beta} \,
\Delta_{\alpha\beta}(k-p) 
A(k^2)\,,
\label{eq:d1a}\\
{\cal B}_{\mu} &= -2 \int_k \Gamma^{\alpha}\, 
S(k) \,\slashed{k} \, S(k) \,\Gamma^{\beta}\,
\Delta_{\alpha\beta}(k-p)
\frac {\partial A(k^2)}{\partial k^2} k_{\mu}
\,,
\label{eq:d1b}\\
{\cal C}_{\mu} &= 2 
\int_k \Gamma^{\alpha}\, 
S(k) \, \, S(k)
\,\Gamma^{\beta} \,
\Delta_{\alpha\beta}(k-p)
\frac {\partial B(k^2)}{\partial k^2} k_{\mu}
 \,,
 \label{eq:d1c}
\end{align}
\end{subequations}
where now 
$\Gamma^{\alpha} = 
\Gamma^{\alpha}(p-k,k,-p)$, and  
$\Gamma^{\beta} = 
\Gamma^{\beta}(k-p,p,-k)$.

Furthermore, since we intend to explore the impact of these terms at the level of \1eq{A_dSigma}, 
where the Dirac trace appears, 
it is 
natural to introduce the 
following quantities 
\be
{\cal A}_{ \mu\nu} = \Tr\left[ \gamma_\nu \,{\cal A}_{\mu}\right] \,,\qquad
{\cal B}_{ \mu\nu}= \Tr\left[ \gamma_\nu \,{\cal B}_{\mu}\right] \,,\qquad
{\cal C}_{ \mu\nu} = \Tr\left[ \gamma_\nu \,{\cal C}_{\mu}\right] \,.
\label{TrABC}
\ee

\subsubsection{Asymptotics of the vertex form factors}
Since the fully-dressed 
quark-gluon vertices 
$\Gamma^{\alpha}$ and 
$\Gamma^{\beta}$ enter 
explicitly in the ${\cal A}_{\mu}$, 
${\cal B}_{\mu}$, and 
${\cal C}_{\mu}$
above,
we first 
establish the asymptotic behavior of the 
terms $\lambda_i \tau_i^\mu$,  
introduced in \2eqs{qg_basis}{Taus}, using general dimensional arguments. 

We focus on the vertex $\Gamma^{\alpha}(p-k,k,-p)$, which, at the level of 
\2eqs{qg_basis}{Taus}, implies that $p_1 \to p$ and $p_2 \to k$. Throughout this 
section, we denote by $d_{\srm{m}}(A)$ the engineering dimension of the quantity 
$A$ in units of mass; for example, $d_{\srm{m}}(\slashed{k}) = 1$. Since 
\mbox{$d_{\srm{m}}(\Gamma^{\alpha}(p-k,k,-p))=0$}, it follows that 
$d_{\srm{m}}(\lambda_i \tau_i^\alpha) = 0$.

We first consider the vertex components with an odd number of Dirac matrices, 
namely $\tau_1^\alpha = \gamma^\alpha$, \mbox{$\tau_5^\alpha=(\slashed{p}-\slashed{k})(p+k)^\alpha$}, 
$\tau_6^\alpha = (\slashed{p}+\slashed{k})(p+k)^\alpha$, and 
$\tau_7^\alpha = \frac{1}{2}[\slashed{k},\slashed{p}]\gamma^\alpha$. The corresponding 
form factors satisfy $d_{\srm{m}}(\lambda_{1}) = 0$ and $d_{\srm{m}}(\lambda_{5,6,7}) = -2$, 
implying that for large $k$, $\lambda_{1} \sim 1$ and $\lambda_{5,6,7} \sim k^{-2}$. 
Using the relation \mbox{$(p+k)^\alpha \Delta_{\alpha\beta}(k-p) = 2p^\alpha \Delta_{\alpha\beta}(k-p)$}, 
it follows that at leading order
\be
\lambda_{1} \tau_{1}^\alpha \sim 1 \,, \qquad 
\lambda_{5} \tau_{5}^\alpha \sim \slashed{k} \,p^\alpha / k^2 \,, \qquad 
\lambda_6 \tau_6^\alpha \sim \slashed{k} \,p^\alpha / k^2 \,, \qquad 
\lambda_7 \tau_7^\alpha \sim [\slashed{k},\slashed{p}]\gamma^\alpha / k^2 \,.
\label{lamdacsas}
\ee

We next turn to the vertex components with an even number of Dirac matrices, 
namely \mbox{$\tau_2^\alpha=(p+k)^\alpha$}, $\tau_3^\alpha =(\slashed{p}+\slashed{k})\gamma^\alpha$, 
$\tau_4^\alpha =(\slashed{p}-\slashed{k})\gamma^\alpha$, and 
$\tau_8^\alpha = \frac{1}{2}[\slashed{k},\slashed{p}](p+k)^\alpha$, with 
$d_{\srm{m}}(\lambda_{2,3,4}) =-1$ and $d_{\srm{m}}(\lambda_{8}) =-3$. Crucially, 
these even components are intimately associated with the explicit breaking of 
chiral symmetry, vanishing identically when this symmetry is exact. The form 
factors $\lambda_{2,3,4,8}$ are therefore proportional to the current quark mass 
$m$, a fact that forces them to decay faster than naive power counting would indicate; specifically, 
for large $k$, \mbox{$\lambda_{2,3,4} \sim m/k^2$} while \mbox{$\lambda_{8} \sim m/k^4$}. 
Consequently, after projecting onto $\Delta_{\alpha\beta}(k-p)$, the even components 
scale in the ultraviolet as
\be
\lambda_2 \tau_2^\alpha \sim m p^\alpha / k^2 \,, \qquad 
\lambda_3 \tau_3^\alpha \sim m \slashed{k} \gamma^\alpha / k^2 \,, \qquad 
\lambda_4 \tau_4^\alpha \sim m \slashed{k} \gamma^\alpha / k^2 \,, \qquad 
\lambda_8 \tau_8^\alpha \sim m [\slashed{k},\slashed{p}] p^\alpha / k^4 \,.
\label{lamdacsbas}
\ee
 
Thus, we conclude that, up to logarithms,  
the 
classical component $\lambda_{1} \tau_{1}^\alpha$ reaches asymptotically a constant, while 
all quantum components
are suppressed by at 
least one power of momentum.

Of course, 
the exact same conclusions hold for the vertex $\Gamma^{\beta}(k-p,p,-k)$.

\subsubsection{The term \texorpdfstring{${\cal A}_{ \mu\nu}$}{Amunu}}
We begin by substituting 
the expressions for $S(k)$ and 
$\Delta_{\alpha\beta}(k-p)$ given by \2eqs{quarkprop}{gluonprop}, respectively, while leaving the vertices 
$\Gamma^{\alpha}$ and $\Gamma^{\beta}$
unspecified. 
After 
standard algebraic manipulations, the 
${\cal A}_{ \mu\nu}$ is naturally separated into three distinct components,  
${\cal A}_{ \mu\nu}= 
{\widehat {\cal A}}_{ \mu\nu}
+ {\widetilde {\cal A}}_{ \mu\nu}
 + {\bar{\cal A}}_{ \mu\nu}
$, 
which take the explicit form
\bea
{\widehat {\cal A}}_{ \mu\nu} &=& -\int_k \Tr\left[ \gamma_\nu 
\Gamma^{\alpha} \slashed{k}\,\gamma_{\mu} 
\slashed{k} \Gamma^{\beta} \right]
P_{\alpha\beta}(k-p) {\cal K}_{\!{\cal A}}(k,p) \,,
\nonumber\\
{\widetilde {\cal A}}_{ \mu\nu} &=& -2\int_k 
\Tr\left[\gamma_\nu \Gamma^{\alpha} \Gamma^{\beta}\right]  k_{\mu} P_{\alpha\beta}(k-p) {\cal M}(k^2)
{\cal K}_{\!{\cal A}}(k,p) \,,
\nonumber\\
{\bar{\cal A}}_{ \mu\nu} &=& 
-\int_k  
\Tr\left[ \gamma_\nu \Gamma^{\alpha} \gamma_{\mu} \Gamma^{\beta}\right] P_{\alpha\beta}(k-p) {\cal M}^2(k^2)
{\cal K}_{\!{\cal A}}(k,p)\,,
\label{theAs}
\eea
where
\be
{\cal K}_{\!{\cal A}}(k,p) = \frac{{\cal Z}\left( (k-p)^2 \right)}
{A^2(k^2)\,[k^2-{\cal M}^2(k^2)]^2 \,(k-p)^{2}} \,.
\ee

Since, up to logarithms,  
${\cal K}_{\!{\cal A}}(k,p) \sim k^{-6}$,
direct power counting indicates   
that ${\widetilde {\cal A}}_{ \mu\nu}$ and ${\bar{\cal A}}_{ \mu\nu}$
are convergent. Indeed, as established above,
the vertices $\Gamma^{\alpha}$ and 
$\Gamma^{\beta}$ in the numerators of these components 
contribute asymptotically  
terms ${\cal O}(k^a)$, with $a\leq 0$; 
consequently, their explicit inclusion cannot increase the degree of divergence 
of either integral. 

We next turn to the component  
${\widehat {\cal A}}_{ \mu\nu}$. Since the worst case regarding convergence 
occurs when the vertices reduce to their classical tree-level 
forms, $\Gamma^{\alpha}, \Gamma^{\beta}\to 
\lambda_1 \gamma^{\alpha} , 
\lambda_1 \gamma^{\beta}$ , we isolate
this particular configuration. 
The resulting integral, denoted by 
${\widehat {\cal A}}_{ \mu\nu}
^{\,\lambda_1\lambda_1}$,  
takes the explicit form
\be
{\widehat {\cal A}}_{ \mu\nu}
^{\,\lambda_1\lambda_1} = -
\int_k 
\Tr\left[\gamma_\nu \gamma^{\alpha}\, \slashed{k}\,\gamma_{\mu} 
\slashed{k}
\gamma^{\beta} \right]
P_{\alpha\beta}(k-p) \, {\cal K}_{\!{\cal A}}(k,p) 
\lambda_1(p-k,k,-p)\lambda_1(k-p,p,-k)\,.
\ee

Due to the two powers of $\slashed{k}$ 
in the numerator, ${\widehat {\cal A}}_{ \mu\nu}^{\,\lambda_1\lambda_1}$
is superficially logarithmically divergent by naive power counting; however, 
by virtue of a key cancellation, 
the result is actually convergent.

To see this, we substitute the Dirac identity
\mbox{$\slashed{k}\,\gamma_{\mu} 
\slashed{k} = 2k_{\mu}\slashed{k}-k^2 \gamma_{\mu}$} and  evaluate the resulting trace via
$\text{Tr}\left[ \gamma_\mu \gamma_\nu \gamma_\rho \gamma_\sigma \right] = 4 \left( g_{\mu\nu} g_{\rho\sigma} - g_{\mu\rho} g_{\nu\sigma} + g_{\mu\sigma} g_{\nu\rho} \right)$.
Subleading terms 
arising from the relation \mbox{$k^{a}P_{\alpha\beta}(k-p)
= - p^{a}P_{\alpha\beta}(k-p)$} are omitted, as they are strictly finite by power counting.
Consequently, up
to overall numerical factors, 
the logarithmically divergent terms 
organize  
into the specific combination 
\be
{\widehat {\cal A}}_{ \mu\nu}
^{\,\lambda_1\lambda_1} \sim 
\int_k 
\left(g_{\mu\nu} - \frac{4k_{\mu}k_{\nu}}{k^2}\right) \, {\cal K}_{\!{\cal A}}(k,p) 
\lambda_1(p-k,k,-p)\lambda_1(k-p,p,-k)
\,,
\label{finsp}
\ee
which is  finite due to the symmetric integration identity 
$\int_k k_{\mu} k_{\nu} f(k^2) = 
\frac{1}{4} g_{\mu\nu} \int_k k^2 f(k^2)$.

Finally, returning to the quantum vertex corrections,  
$\lambda_i \tau_i^\mu$ with $i>1$,
their explicit inclusion alters the 
Dirac algebra, thereby distorting the 
numerical balance between the two terms 
in \1eq{finsp}. However,  owing 
to the asymptotic properties 
of the $\lambda_i \tau_i^\mu$ established previously,
the resulting integrals are {\it individually}
convergent; thus a finite 
result is obtained without relying on  
cancellations among terms.

\subsubsection{The terms \texorpdfstring{${\cal B}_{ \mu\nu}$\,}{B} and \texorpdfstring{\,${\cal C}_{ \mu\nu}$}{C}}

We next turn to the  
integral ${\cal B}_{ \mu\nu}$, evaluated 
by taking the trace $\Tr\left[ \gamma_\nu \,{\cal B}_{\mu}\right]$
according to \1eq{TrABC}, where ${\cal B}_{\mu}$ is defined in \1eq{eq:d1b}. 
Interestingly, 
unlike the preceding terms, 
whose ultraviolet safety is established entirely via naive power counting, the 
convergence of $\mathcal{B}_{\mu\nu}$  hinges crucially 
on the combined anomalous dimensions of its constituent components.

As before,
we substitute 
the expressions for $S(k)$ and 
$\Delta_{\alpha\beta}(k-p)$ in  \2eqs{quarkprop}{gluonprop}, respectively, 
while keeping the vertices 
$\Gamma^{\alpha}$ and $\Gamma^{\beta}$
general. Thus, 
${\cal B}_{ \mu\nu}$ reorganizes into 
two distinct terms,  
\mbox{${\cal B}_{ \mu\nu}= 
{\widehat {\cal B}}_{ \mu\nu}
+ {\widetilde {\cal B}}_{ \mu\nu}
$}, 
given by 
\bea
{\widehat {\cal B}}_{ \mu\nu} &=& -2\int_k \Tr\left[ \gamma_\nu 
\Gamma^{\alpha} \slashed{k} \Gamma^{\beta} \right] k_{\mu}
P_{\alpha\beta}(k-p) 
[k^2+\underbrace{{\cal M}^2(k^2)}_{\rm subleading}]\,{\cal K}_{\!{\cal A}}(k,p) \, \frac {\partial A(k^2)}{\partial k^2}\,,
\nonumber\\
{\widetilde {\cal B}}_{ \mu\nu} &=& -4\int_k 
\underbrace{\Tr\left[\gamma_\nu \Gamma^{\alpha} \Gamma^{\beta}\right]  k_{\mu} P_{\alpha\beta}(k-p) {\cal M}(k^2)
{\cal K}_{\!{\cal A}}(k,p)}_{\rm integrand \,of \,{\widetilde {\cal A}}_{ \mu\nu}} \, k^2 \frac {\partial A(k^2)}{\partial k^2}\,.
\label{theBs}
\eea

In the Landau gauge, 
$A(k^2)$ scales asymptotically as
$A(k^2) \sim 1 + c 
\ln^{-1}(k^2/\Lambda_{\srm{MOM}}^2)$, with $c$ a constant proportional to the two-loop anomalous dimension of the quark field [see \1eq{A_2loops}], 
yielding the derivative 
\be
\frac {\partial A(k^2)}{\partial k^2} 
\sim \frac{1}{k^2 \ln^2(k^2/\Lambda^2_{\srm{MOM}})} \,.
\label{Aasy}
\ee
Consequently, the component $\widetilde{\mathcal{B}}_{\mu\nu}$ is manifestly 
convergent, as its integrand differs from that of the convergent term 
$\widetilde{\mathcal{A}}_{\mu\nu}$ only by the factor $k^2 \partial A(k^2)/{\partial k^2} \sim \ln^{-2}(k^2/\Lambda^2_{\srm{MOM}})$, 
which further accelerates its ultraviolet convergence.

The convergence of the component  
${\widehat {\cal B}}_{ \mu\nu}$, on the other hand, hinges fundamentally on the  
inclusion of the RG logarithms, 
because, when $\Gamma^{\alpha}, \Gamma^{\beta}\to 
\lambda_1 \gamma^{\alpha} , 
\lambda_1 \gamma^{\beta}$,
naive power counting alone 
gives eight powers of $k$
in both numerator and denominator,
rendering the integral nominally logarithmically divergent.
At this point, the RG logarithms 
of the various ingredients 
composing the integrand of ${\widehat {\cal B}}_{ \mu\nu}$
must be taken into account. 
Specifically,   
for $k^2 \gg p^2$, we have 
$\Delta(k^2) \sim k^{-2} \ln^{-\widetilde{\gamma}_A}(k^2/\Lambda^2_{\text{MOM}})$ 
and $\lambda_1^2(k^2) \sim \ln^{-2\widetilde{\gamma}_1}(k^2/\Lambda^2_{\text{MOM}})$, 
where $\widetilde{\gamma}_{A,1}=|\gamma_{A,2}|$ are the absolute values of the gluon field and quark-gluon vertex anomalous dimensions in units of $b_0$, the first coefficient of the QCD $\beta$ function. 
Accounting for the extra contribution from the derivative in \1eq{Aasy}, the total RG logarithm in the 
denominator is given by 
 $\ln^\gamma(k^2/\Lambda^2_{\srm{MOM}})$ 
with $\gamma= 2+\widetilde{\gamma}_A+2 \widetilde{\gamma}_1$.
Then, by virtue of the Landau-gauge relation 
$\widetilde{\gamma}_A + 2 \widetilde{\gamma}_1 = 1$~\cite{Taylor:1971ff,Alkofer:2000wg}, this total exponent becomes $\gamma= 3$.
This extra logarithmic damping converts the previously divergent integral into a 
convergent one, 
\be
\int^{\LambdaUV^2} 
\frac{dx}{x \ln^3\!x}
\sim \frac{1}{\ln^2 \!\LambdaUV^2} \,,
\label{convlog}
\ee
corresponding to the 
upper case of \1eq{cases}, 
with $\gamma=3$. As before, the inclusion of further tensor structures from $\Gamma^{\alpha}$
and $\Gamma^{\beta}$ gives rise to 
contributions that further accelerate this ultraviolet convergence.

Finally, turning to  
the component ${\cal C}_{ \mu\nu}$, we may  separate it  into two distinct pieces,
\mbox{${\cal C}_{ \mu\nu}= 
{\widehat {\cal C}}_{ \mu\nu}
+ {\widetilde {\cal C}}_{ \mu\nu}
$}
given by 
\bea
{\widehat {\cal C}}_{ \mu\nu} 
&=& 2\int_k \Tr\left[\gamma_\nu 
\Gamma^{\alpha}  \Gamma^{\beta} \right] k_{\mu}
P_{\alpha\beta}(k-p) 
[k^2+ {\cal M}^2(k^2)]\,{\cal K}_{\!{\cal A}}(k,p) \, \frac {\partial B(k^2)}{\partial k^2}\,,
\nonumber\\
\widetilde {\cal C}_{ \mu\nu} &=&
4 \int_k \Tr\left[\gamma_\nu 
\Gamma^{\alpha}  \slashed{k}\Gamma^{\beta} \right] k_{\mu}
P_{\alpha\beta}(k-p) {\cal M}(k^2)\,{\cal K}_{\!{\cal A}}(k,p) \, \frac {\partial B(k^2)}{\partial k^2} \,.
\eea

Up to logarithms, the derivative scales as $\partial B(k^2)/\partial k^2 \sim k^{-4}$ 
in the chiral limit ($m=0$), whereas it behaves as $\partial B(k^2)/\partial k^2 \sim k^{-2}$ 
in the presence of a current quark mass ($m>0$)
Even in the latter, less favorable 
case for convergence, 
naive power counting indicates that both  
${\widehat {\cal C}}_{ \mu\nu}$ and 
$\widetilde {\cal C}_{ \mu\nu}$ are superficially convergent.
Specifically, while the common denominator supplies eight powers of momentum, the numerators 
of $\widehat{\mathcal{C}}_{\mu\nu}$ and $\widetilde{\mathcal{C}}_{\mu\nu}$ provide 
only seven and six powers, respectively.

This concludes the demonstration that diagram $(\bar{d}_1)$ is completely 
convergent. Thus, the subtraction prescribed by \1eq{A_dSigma} simply 
shifts its finite value by a $\mu$-dependent amount.

\subsection[Diagram (d5)]{Diagram \texorpdfstring{($\bar{d}_5$)}{(d5)}}
\label{d5_app}

The treatment of the two-loop diagram $(\bar{d}_5)$ is considerably more 
subtle. Due to its two-loop topology, $(\bar{d}_5)$ may contain divergent subintegrations, even if the overall superficial degree of divergence is finite. Furthermore, such subdivergences may depend on the external momentum and, as such, cannot generally be eliminated by a single subtraction at $\mu$. 

Instead, to prove the finiteness of the subtracted $(\bar{d}_5)$, it is necessary to show that every one of its subdiagrams is either finite or made finite by a single subtraction, and invoke Weinberg's theorem~\cite{Weinberg:1959nj}. The detailed analysis is presented in App.~\ref{sec:fin}, where we show that $(\bar{d}_5)$ contains only an overall logarithmic divergence, while its subintegrations are all finite.

From the discussion presented   
in subsections 
\ref{d1_fin} and \ref{d5_app} 
we conclude that, due to the diagram $(d_5$), the term 
$\Tr\left[ \gamma_\nu \,\partial \Sigma(p)/\partial p^\mu \right]$
in \1eq{A_dSigma} 
diverges 
logarithmically. 
The presence of the renormalization 
constant $Z_2$ in the same formula 
implements precisely the required 
subtractive renormalization, 
\be 
A(p^2) = 1 - \frac{i}{12} \left\lbrace P^{\mu\nu}(p)\Tr\left[ \gamma_\nu \frac{\partial \Sigma(p) }{\partial p^\mu} \right] 
-
\left( P^{\mu\nu}(p)\Tr\left[ \gamma_\nu \frac{\partial \Sigma(p) }{\partial p^\mu} \right] \right)_{p^2 = \mu^2}
\right\rbrace
\,, \label{A_dSigma_final}
\ee
which 
finally makes the vector dressing function 
$A(p^2)$ finite.

\section{MR of the scalar dressing function}\label{sec:MRMass}

Now we turn to the MR of the function $B(p^2)$. In principle, it is possible to repeat the procedure of the previous section, \ie differentiate the gap equation w.r.t. $p^\mu$ to derive a finite equation for $\partial B(p^2)/\partial p^\mu$, and then integrate the resulting expression to obtain $B(p^2)$, as discussed in detail in~\cite{Baker:1976vz} for QED. Evidently, this procedure introduces an undetermined integration constant, which, in the presence of a current mass, can be fixed by the mass renormalization condition, \eg the MOM prescription in \1eq{MOM_cond_2}. However, no obvious boundary condition exists in the chiral limit. Fortunately, the MR of $B(p^2)$ for both the chiral limit and the case with $m\neq 0$ can be treated in a unified way without taking derivatives, as we demonstrate below.

\begin{figure}[h!]
 \includegraphics[width=0.65\textwidth]{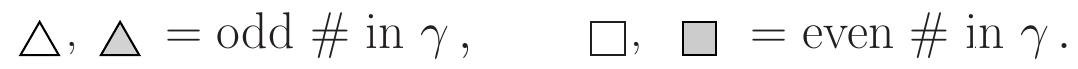}\\
 \vspace{0.5cm}
 \includegraphics[width=0.65\textwidth]{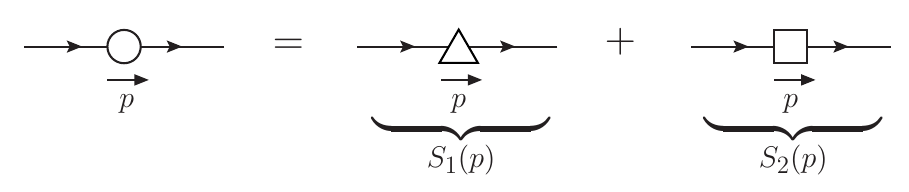}\\
 \includegraphics[width=0.65\textwidth]{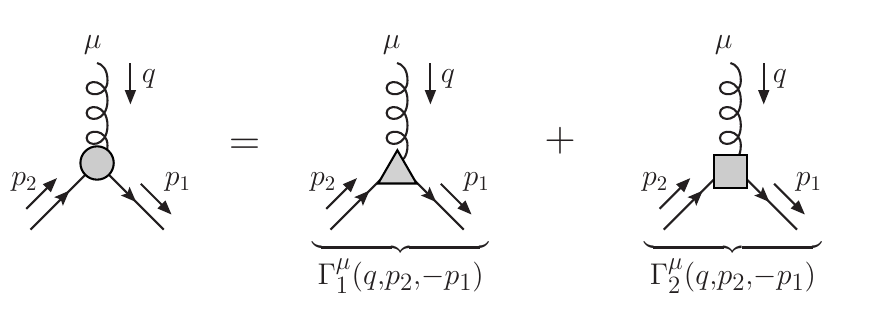}\\
 \includegraphics[width=0.65\textwidth]{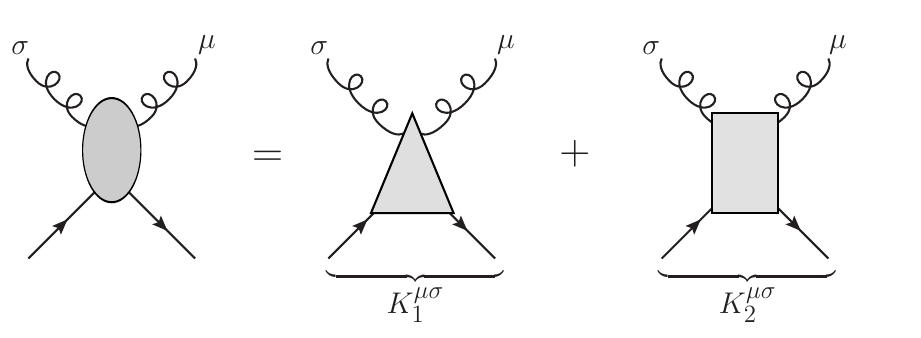} 
 \caption{Separation of the key Green's functions and of the BS kernel into CS (odd number of $\gamma$ matrices, triangles) and CSB (even number of $\gamma$ matrices, rectangles) components, corresponding to \3eqs{gamma_split_prop}{gamma_split_vert}{gamma_split_kernel}. }
\label{fig:gamma_split}
\end{figure}

We begin by separating all fermionic Green's functions and the BS kernel of the vertex SDE as shown in \fig{fig:gamma_split}, namely into ``chirally symmetric'' (CS) terms (triangles, odd number of $\gamma$ matrices) and ``chiral symmetry breaking'' (CSB) terms (rectangles, even number of $\gamma$ matrices). Specifically, for 
the quark propagator
we write
\be
S(p) = S_1(p) + S_2(p)  \,, \quad S_1(p) \coloneqq a(p^2) \pslash\,, \qquad  S_2(p) \coloneqq b(p^2)\,, \label{gamma_split_prop}
\ee
where 
\be
a(p^2) \coloneqq \frac{A(p^2)}{p^2 A^2(p^2) - B^2(p^2)} \,, \qquad   b(p^2) \coloneqq \frac{B(p^2)}{p^2 A^2(p^2) - B^2(p^2)} \,. \label{a_b_def}
\ee

In complete analogy, 
the self-energy is cast in the form 
\be
\Sigma(p) = \Sigma_1(p) + \Sigma_2(p) \,, \qquad \Sigma_1(p) = i\Sigma_A(p^2)\slashed{p}\,, \qquad \Sigma_2(p) = -i\Sigma_B(p^2) \,, \label{gamma_split_Sigma}
\ee
such that, using \2eqs{A_eq}{B_eq},  
\be
i \Sigma_1(p) = [Z_2 -A(p^2) ]\slashed{p} \,, \qquad
i \Sigma_2(p) = B(p^2) - Z_4 m \,.
\label{AB12}
\ee
Since the term $A(p^2)$ has been 
treated in the previous section, 
here we will only consider the MR of 
the component $\Sigma_2(p)$, which 
is directly related to the 
mass form factor
$B(p^2)$. 

Similarly, for the quark-gluon vertex we have 
\be
\gb^\mu(q,p_2,-p_1) = \underbrace{\gb_1^\mu(q,p_2,-p_1)}_{\text{odd }\#\text{ of }\gamma} + \underbrace{\gb_2^\mu(q,p_2,-p_1)}_{\text{even }\#\text{ of }\gamma} \,, \label{gamma_split_vert}
\ee
and for the BS kernel
\be 
{K}^{\mu\sigma}(q,p_2-k,k,-p_1) = \underbrace{{K}^{\mu\sigma}_1(q,p_2-k,k,-p_1)}_{\text{odd }\#\text{ of }\gamma} + \underbrace{{K}_2^{\mu\sigma}(q,p_2-k,k,-p_1)}_{\text{even }\#\text{ of }\gamma} \,. \label{gamma_split_kernel}
\ee
Note that with the basis of \1eq{qg_basis}, $\gb_1^\mu$ is composed by the tensor structures $\{\bar{\tau}_1^\mu,\bar{\tau}_5^\mu, \bar{\tau}_6^\mu, \bar{\tau}_7^\mu\}$, and $\gb_2^\mu$ by $\{\bar{\tau}_2^\mu,\bar{\tau}_3^\mu, \bar{\tau}_4^\mu, \bar{\tau}_8^\mu\}$.

\begin{figure}[h!]
 \includegraphics[width=0.7\textwidth]{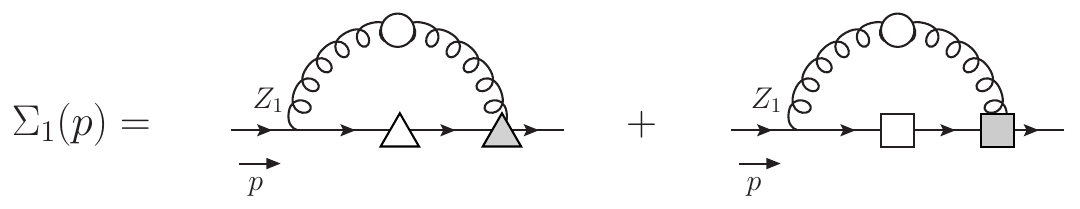}\\
 \includegraphics[width=0.7\textwidth]{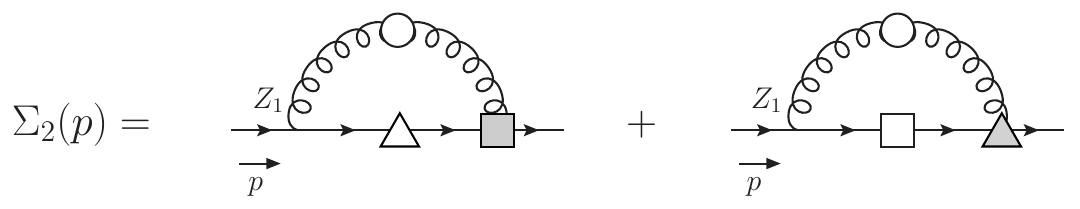}
 \vspace{-0.5cm}
 \caption{Equations for the CS and CSB parts of the quark self-energy. }
\label{fig:gap_split}
\end{figure}

Then, the SDEs for the quark propagator and quark-gluon vertex can be separated into equations governing the CS and CSB parts. Specifically, substituting the structures of  \fig{fig:gamma_split} into the first line of \fig{fig:SDEs}, and equating terms with an odd/even number of $\gamma$ matrices, we obtain  
for $\Sigma_1(p)$ and $\Sigma_2(p)$
the two equations of \fig{fig:gap_split}. In particular, up to the term $Z_4 m$,
the SDE of $B(p^2)$ is that of $\Sigma_2(p)$, which reads (suppressing arguments)
\begin{align}
\Sigma_2 =&\, - g^2 C_{\rm F} Z_1 \!\!\int_k \g_2^\mu S_1 \gamma^\nu \,\Delta_{\mu\nu} - g^2 C_{\rm F} Z_1 \!\!\int_k \g_1^\mu S_2 \gamma^\nu \,\Delta_{\mu\nu} \,.
\end{align}

\begin{figure}[h!]
 \includegraphics[scale=0.5]{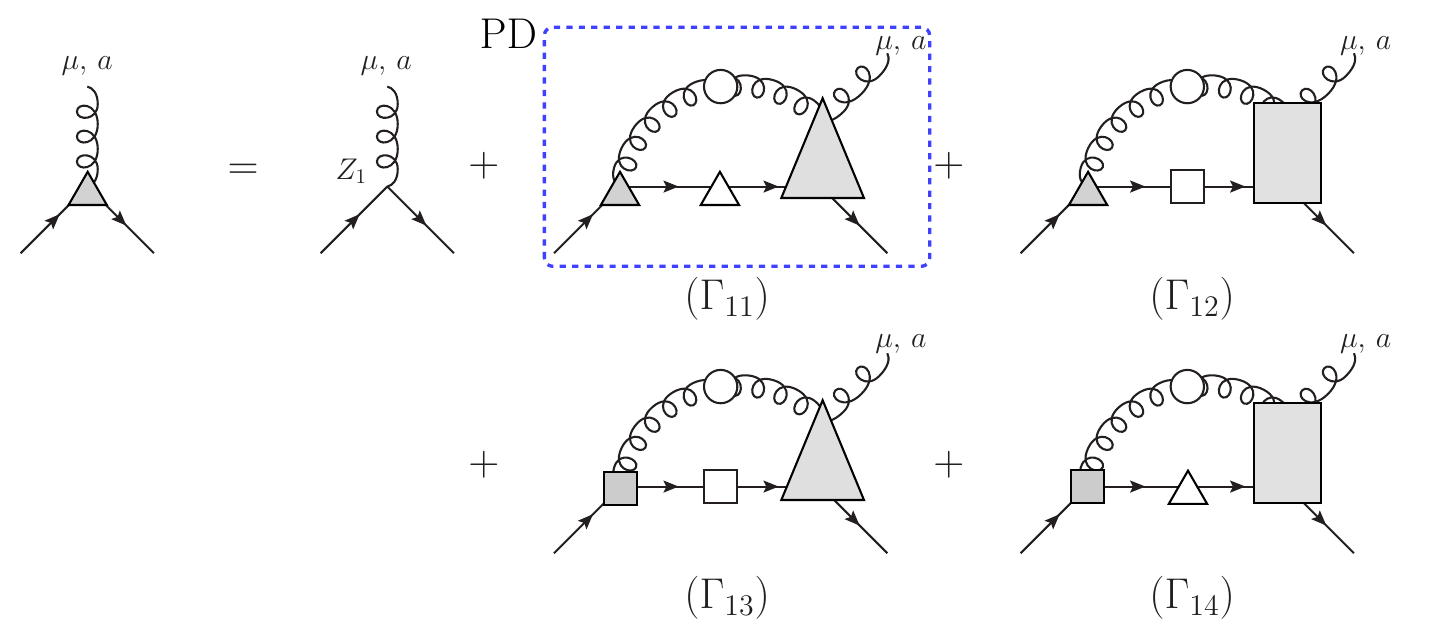}\\
 \includegraphics[scale=0.5]{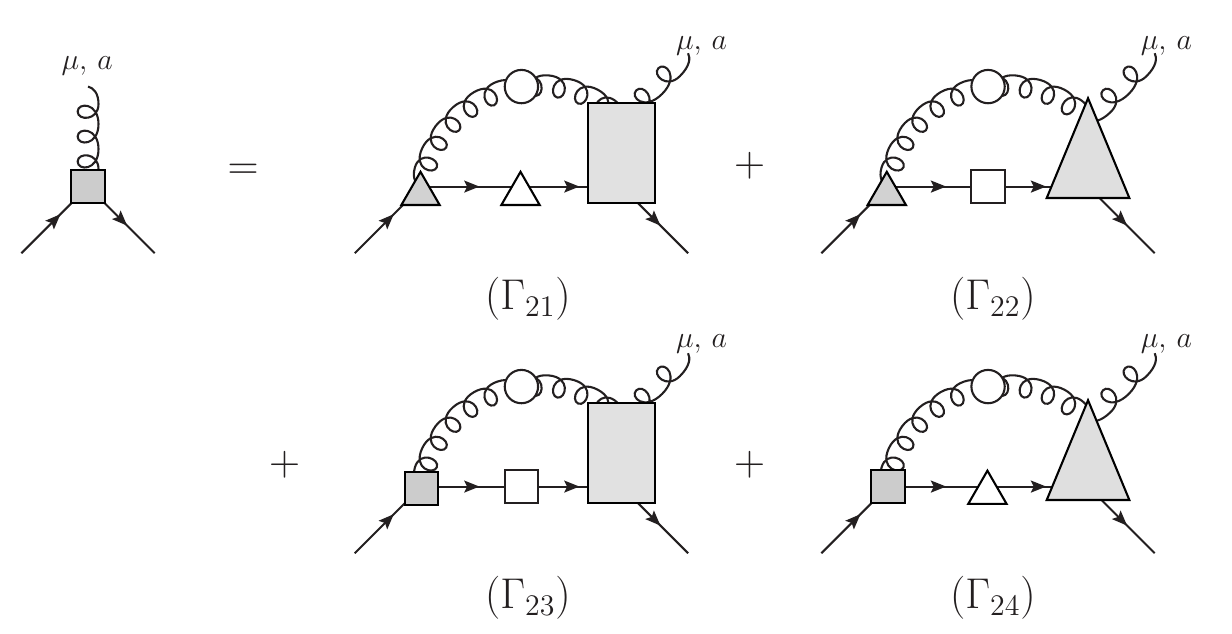}
 \vspace{-0.5cm}
 \caption{Equations for the CS and CSB parts of the quark-gluon vertex.}
\label{fig:vertex_split_SDE}
\end{figure}

Similarly, the vertex SDE in the second line of \fig{fig:vertex_BS} 
separates into the two SDEs shown in \fig{fig:vertex_split_SDE} for $\g_1^\mu$ and $\g_2^\mu$. Note that only $\g_1^\mu$ contains a superficially divergent diagram, namely the diagram $\g_{11}$ highlighted in \fig{fig:vertex_split_SDE}. Finally, the equivalent vertex SDE of \fig{fig:vertex_BS_anti} can be 
partitioned 
into two equations analogous to those in \fig{fig:vertex_split_SDE}, but with the changes 
$\Gamma_1 \longleftrightarrow K_1$, 
and $\Gamma_2 \longleftrightarrow K_2$.

The usefulness of this partitioning is twofold. First, since the quark--gluon 
vertex lacks a CSB component at tree level, the SDE for $\Gamma^\mu_2$ 
(see \fig{fig:vertex_split_SDE}) does not contain an explicit $Z_1$; this property 
allows the direct cancellation of subdivergences without reintroducing this 
renormalization constant. Second, in the ultraviolet, the CSB part of a Green's 
function decays faster than its CS counterpart by at least one power of 
momentum; this key property, in turn, ensures that the resulting expressions 
are manifestly finite in the strict chiral limit, and require only a single 
subtraction when $m \neq 0$.

\begin{figure}[h!]
 \includegraphics[scale=0.6]{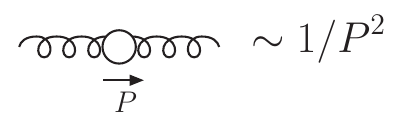}\hfil
 \includegraphics[scale=0.6]{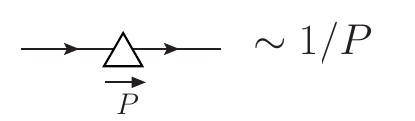}\hfil
 \includegraphics[scale=0.6]{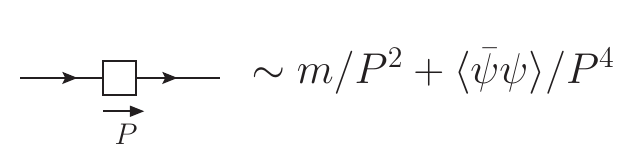}\\
 \includegraphics[scale=0.6]{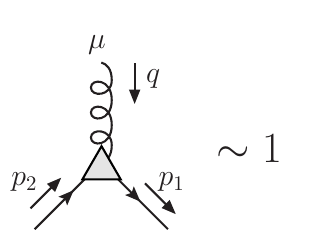}\hfil
 \includegraphics[scale=0.6]{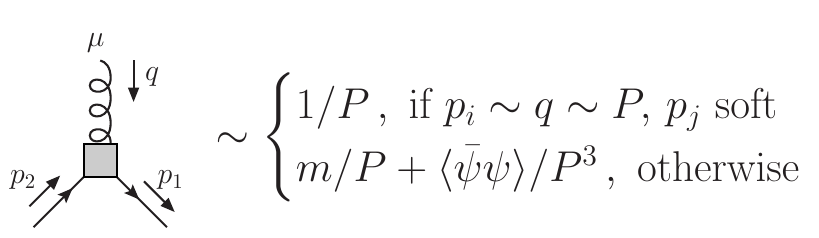}\\
 \includegraphics[scale=0.65]{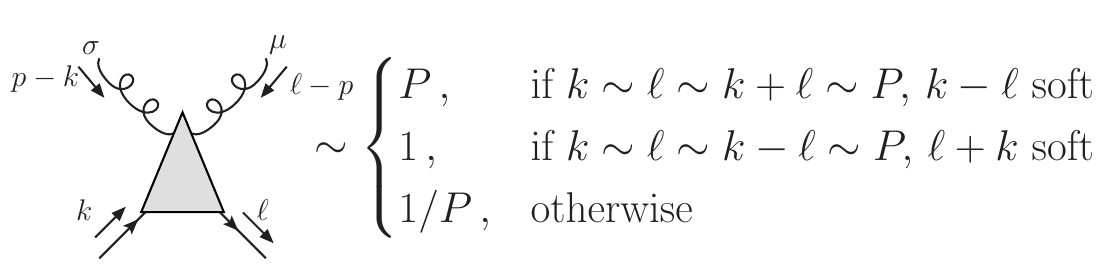}\hfil
 \includegraphics[scale=0.65]{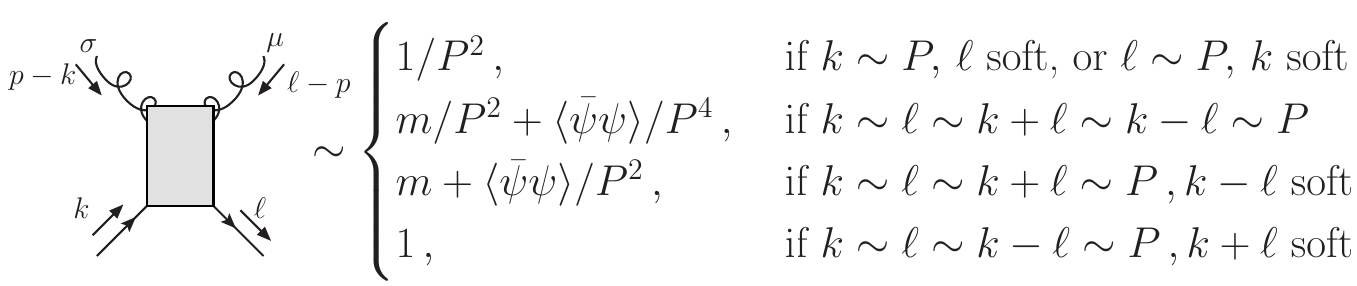} 
 \caption{Power-counting rules for the CS and CSB terms of \fig{fig:gamma_split}, in the kinematic regions relevant for convergence of the loop integrals discussed herein; in all cases, $P\to \infty$. We indicate only 
 the leading 
power-law falloff of each function at large $P$,
 omitting dimensionless constants, logarithms, as well as Lorentz and Dirac indices [see comment below~\1eq{S2_asympt}].}
\label{fig:PCR}
\end{figure}

Since the 
careful power counting of the CS and CSB structures will be crucial for demonstrating the finiteness of our equations, 
in \fig{fig:PCR} 
we present a summary of the relevant power counting rules,
whose derivation is given in 
App.~\ref{sec:PCR}.

\begin{figure}[h!]
 \includegraphics[width=1\textwidth]{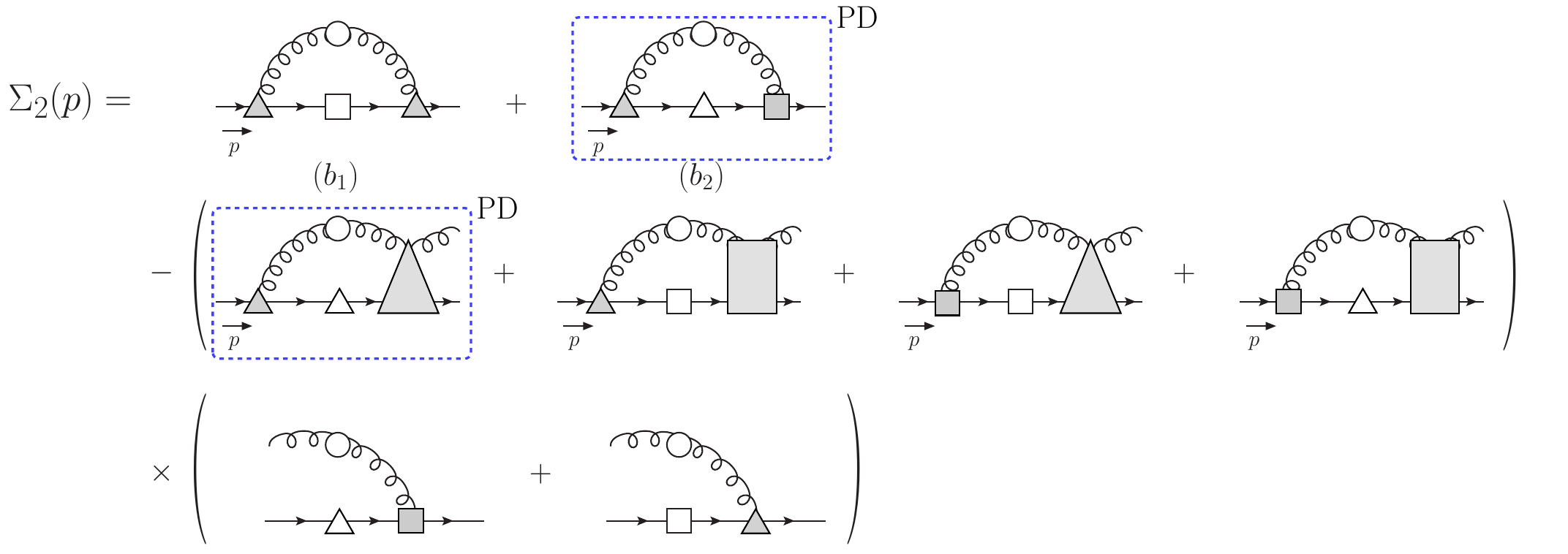}
 \vspace{-1cm}
 \caption{Equation for $\Sigma_2(p)$, after eliminating $Z_1\g^0_\mu$. }
\label{fig:trick_step1}
\end{figure}

By virtue of this partitioning, we eliminate the $Z_1 \Gamma_\mu^0$ term from 
$\Sigma_B$ by exploiting the relation in the first line of \fig{fig:vertex_split_SDE}. 
This step yields the modified gap equation shown in \fig{fig:trick_step1}, which 
contains no explicit factors of $Z_1$.
 Moreover, it follows from the power counting rules of \fig{fig:PCR} that the diagram $(b_1)$ in $\Sigma_2(p)$ already has all desirable properties, being finite in the chiral limit and logarithmically divergent for $m\neq 0$. 
However, diagram $(b_2)$ is superficially divergent even in the chiral limit, 
and is accordingly highlighted by the blue box in \fig{fig:trick_step1}. 
Similarly, the two-loop topology contains a single subdivergence, indicated by a similar frame in the same figure. Quite remarkably, the divergences of 
these two specific diagrams conspire to cancel exactly against each other.

\begin{figure}[h!]
 \includegraphics[width=1\textwidth]{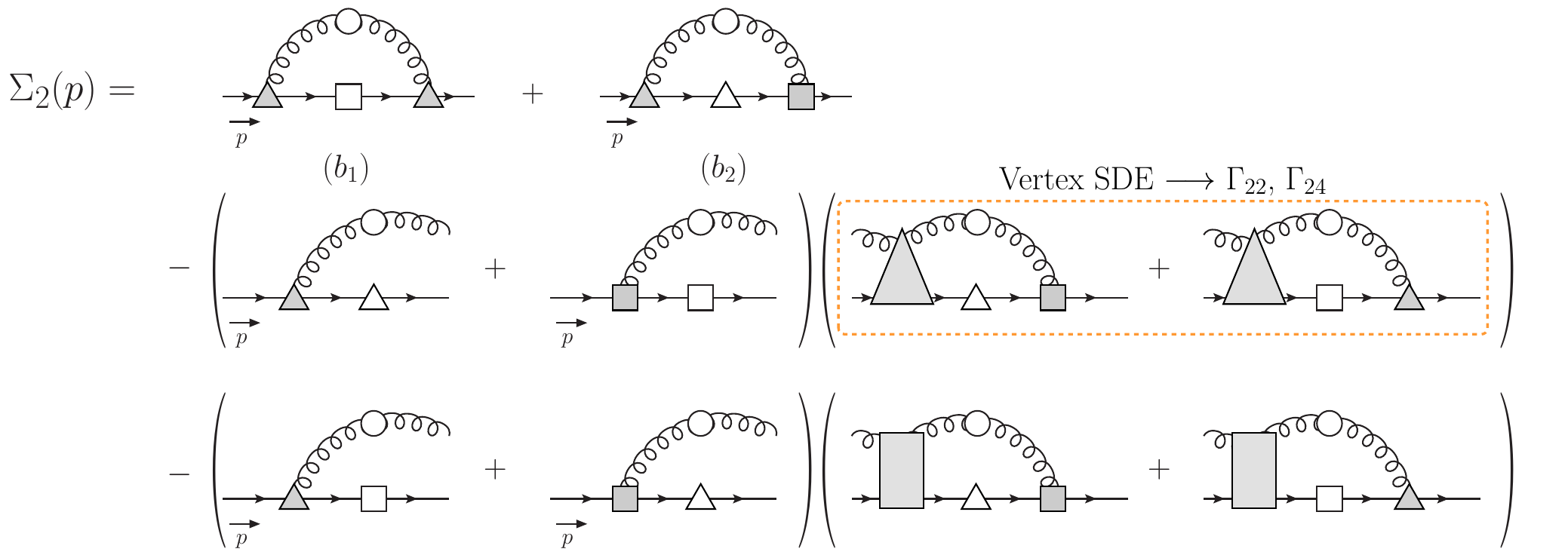}
  \vspace{-1cm}
 \caption{Rearrangement of \fig{fig:trick_step1}, with the loop integration on the right carried out first.}
\label{fig:trick_step2}
\end{figure}

To demonstrate this cancellation, we first reinterpret the two-loop diagrams by closing the kernel from the right, as shown in \fig{fig:trick_step2}, which amounts to changing the order of integration over the two virtual momenta.

\begin{figure}[h!]
 \includegraphics[width=1\textwidth]{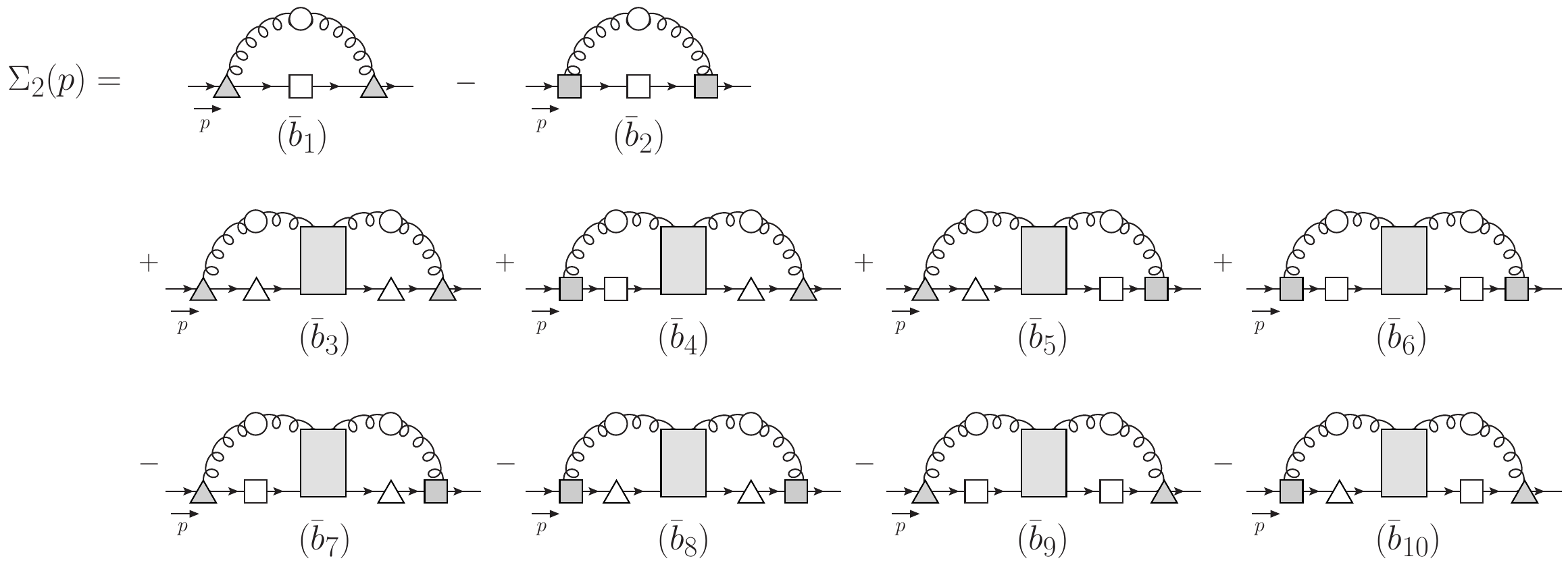}
 \vspace{-1cm}
 \caption{Final equation for $\Sigma_2(p)$. }
\label{fig:trick_step3}
\end{figure}

Then, in the second line of \fig{fig:trick_step2}, we recognize that the two subdiagrams surrounded by the orange box are none other than the diagrams $\g_{22}$ and $\g_{24}$ of the SDE for $\g_2^\mu$ in \fig{fig:vertex_split_SDE}. Hence, we can use the SDE for the CSB part of the vertex to eliminate these diagrams in favor of $\g_2^\mu$ and the diagrams $\g_{21}$ and $\g_{23}$. In carrying out this procedure, the $\g_2^\mu$ that is generated produces $-(b_2)$ when closed from the left, exactly canceling $(b_2)$, and a new diagram, namely the $(\bar{b}_2)$ of \fig{fig:trick_step3}.

Thus, the final expression depicted in \fig{fig:trick_step3} satisfies the first two 
key requirements by inspection: the explicit factor of $Z_1$ is eliminated, 
thereby fulfilling property~\ref{prop1}; and applying the power-counting rules 
of \fig{fig:PCR} demonstrates that every subdiagram is finite, in agreement with 
property~\ref{prop2}. Demonstrating the validity of property~\ref{prop3} is 
slightly more involved, requiring one to show that the overall integration 
for each diagram is finite in the chiral limit, and at most logarithmically 
divergent for a nonvanishing current mass.

For the one-loop dressed diagrams, $(\bar{b}_1)$ and $(\bar{b}_2)$, this is straightforwardly shown, again by appealing to the power counting rules of \fig{fig:PCR}. In fact, $(\bar{b}_2)$ is strictly finite, even with a current mass $m \neq 0$. 

We are left with the two-loop 
dressed terms. Out of these, diagram $(\bar{b}_3)$ exhibits the highest degree of divergence, whereas every other $(\bar{b}_i)$ for $i \geq 4$ drops off faster 
than $(\bar{b}_3)$
by at least one power of the integration momentum. Hence, if we demonstrate that $(\bar{b}_3)$ is at most logarithmically divergent for $m \neq 0$ and finite in the strict chiral limit, all 
subsequent 
$(\bar{b}_i)$ for $i>3$ are guaranteed to be finite in both cases. The demonstration of this fact is detailed in App.~\ref{sec:fin}, thereby establishing that the expression in  \fig{fig:trick_step3} satisfies all required properties.

\begin{figure}[h!]
 \includegraphics[width=0.9\textwidth]{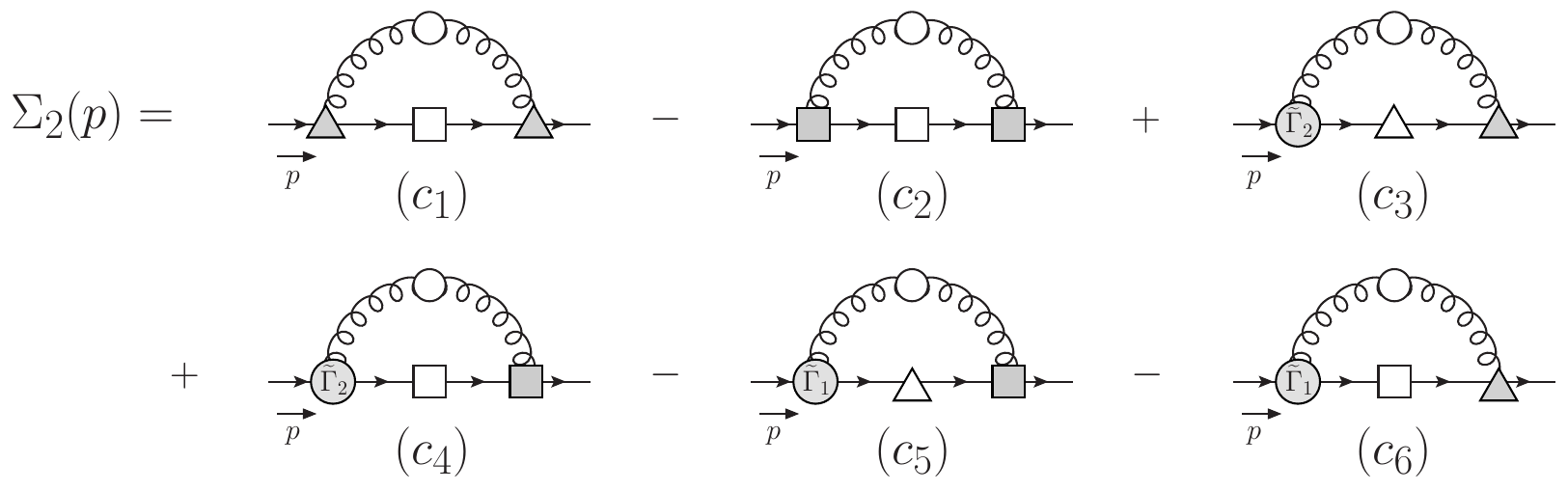}
 \caption{Compact form of the SDE for $\Sigma_2(p)$ in \fig{fig:trick_step3}. The vertices ${\widetilde \g}_i$ are defined in \1eq{vertex_effective} in terms of the diagrams $\g_{ij}$ of \fig{fig:vertex_split_SDE}. }
\label{fig:trick_compact}
\end{figure}

The manifestly finite equation for $\Sigma_2(p)$ in \fig{fig:trick_step3} can be 
recast in a more compact form for numerical evaluation. Specifically, the subdiagrams 
within the two-loop topologies $(\bar{b}_i)$ for $i = 3,\dots,10$ in \fig{fig:trick_step3} 
correspond precisely to the diagrams $\Gamma_{12}$, $\Gamma_{14}$, $\Gamma_{21}$, and 
$\Gamma_{23}$ of \fig{fig:vertex_split_SDE}. By combining diagrams that contain common 
terms, the expression for $\Sigma_2(p)$ simplifies to the form shown in \fig{fig:trick_compact}, 
which comprises six rather than ten diagrams. In this figure, we define the effective vertices
\begin{align}
\widetilde{\Gamma}_1 = \Gamma_{12} + \Gamma_{14} \,,  \qquad \widetilde{\Gamma}_2 = \Gamma_{21} + \Gamma_{23} \,, \label{vertex_effective}
\end{align}
where all Lorentz, color, and momentum arguments are suppressed.

In a numerical solution of the coupled system, the terms $\Gamma_{ij}$ must 
be evaluated anyway. Consequently, the numerical algorithm can be structured 
to store these individual vertex contributions, recycling them directly within 
the expression for $\Sigma_2(p)$ with negligible additional cost relative 
to the standard gap equation of \fig{fig:SDEs}.

To conclude this discussion, we emphasize some key aspects of the manifestly finite equations, enumerated below by ($F_i$):

\begin{enumerate}[label=({\itshape F}\textsubscript{\arabic*\,})]
\item\label{fin1}
Despite the fact that all vertices are fully dressed, the intricate 
diagrammatic content of \fig{fig:dSigma_trick3} and \fig{fig:trick_step3} 
enforces the total absence of overcounting redundancies. For instance, the 
overcounting that would otherwise be generated by inserting a one-loop correction 
into the vertices of the one-loop dressed topologies, $(\bar{b}_1)$ and $(\bar{b}_2)$, 
is precisely canceled when tree-level configurations are assigned to the 
vertices within the two-loop dressed diagrams.

\item 
\label{fin2}
Because all vertices appear dressed in Figs.~\ref{fig:dSigma_trick3} and \ref{fig:trick_step3}, it might seem that they introduce a spurious momentum dependence absent from the original gap equation. However, any unwarranted dependence cancels exactly among the various diagrams, since they are nothing but the \emph{exact} result of eliminating the momentum-independent $Z_1\gamma_\mu$ from the original gap equation.

\item 
\label{fin3}
Although our calculations are carried out in the Landau gauge for simplicity, 
the algebraic rearrangements leading to Figs.~\ref{fig:vertex_BS}, \ref{fig:dSigma_trick3}, 
and \ref{fig:trick_step3} are independent of any properties specific to $\xi = 0$, 
such as the transversality of the gluon propagator $\Delta_{\mu\nu}(q)$. Consequently, 
these structural expressions remain valid for an arbitrary gauge parameter~$\xi$.

\item 
\label{fin4}
Moreover, this framework does not rely on the explicit use of the STIs to 
enforce the necessary loop cancellations, as already pointed out in the early 
work of~\cite{Baker:1976vz}. Of course, the use of these key identities remains 
instrumental for the renormalization of the gauge sector of the theory, which 
is assumed to have been carried out thoroughly.

\item  
\label{fin5}
Finally, while the equations for $A(p^2)$ and $B(p^2)$ depicted in 
Figs.~\ref{fig:dSigma_trick3} and \ref{fig:trick_step3} are considerably more 
intricate than the original gap equation shown in \fig{fig:SDEs}, their primary 
utility resides in explicitly demonstrating the ultraviolet finiteness of the 
system, constraining its truncation (see Sec.~\ref{sec:truncation}), and 
analytically deriving its asymptotic behavior (see Sec.~\ref{sec:uv_behavior}). 
To be sure, because these rearranged expressions were obtained by algebraically 
eliminating $Z_1$ via the vertex SDE, this definitive finiteness holds equally 
for the original equations; it requires only that the regularized numerical 
value for $Z_1$ be determined self-consistently from the corresponding vertex 
equation. In fact, this far more economical formulation will be explicitly 
employed in most of the numerical analysis of Sec.~\ref{sec:num}.

\end{enumerate}
%

\section{Consistency of the Three-Loop 3PI Framework}\label{sec:truncation}

The key condition for the validity of the relations depicted in Figs.~\ref{fig:dSigma_trick3} 
and~\ref{fig:trick_step3} is that the quark--gluon vertex simultaneously satisfies 
the two equivalent forms of the SDE shown in Fig.~\ref{fig:vertex_BS} and \ref{fig:vertex_BS_anti}, utilizing the 
exact same BS kernel $K^{ab}_{\mu\sigma}$, as expressed in \fig{fig:kernel_criterion}. Specifically, the 
topological configuration with the kernel on the external antiquark leg 
(bottom panel of \fig{fig:vertex_BS}) is employed to eliminate $Z_1$, whereas the 
version with the kernel on the external quark leg (\fig{fig:vertex_BS_anti}) serves to cancel 
the subdivergences. 
 Ultimately, this simultaneous requirement constitutes the 
indispensable prerequisite that any approximation of the vertex SDE must fulfill 
to guarantee manifestly finite results for the coupled system.

\begin{figure}[h!]
 \includegraphics[width=1\textwidth]{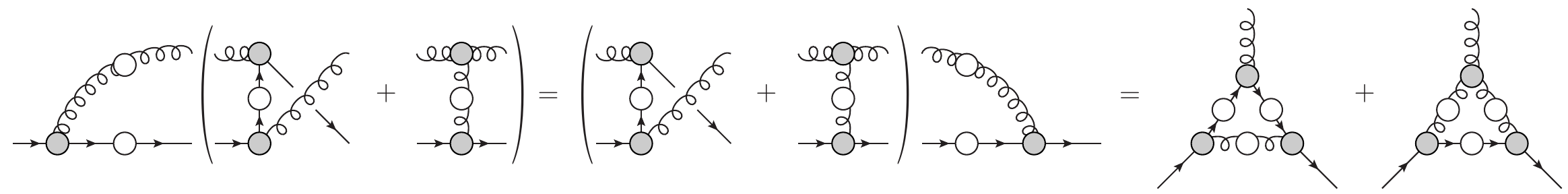}
 \vspace{-1.5cm}
 \caption{Quark-antiquark symmetry of the BS kernel truncated at the one-particle-exchange level, \ie retaining only diagrams  $(d_1)$ and $(d_2)$ in the skeleton expansion of $K_{\srm{BS},\mu\sigma}^{ab}$ in \fig{fig:BS_kernel_skeleton}.}
\label{fig:criterion_3PI}
\end{figure}

\begin{figure}[h!]
 \includegraphics[width=0.9\textwidth]{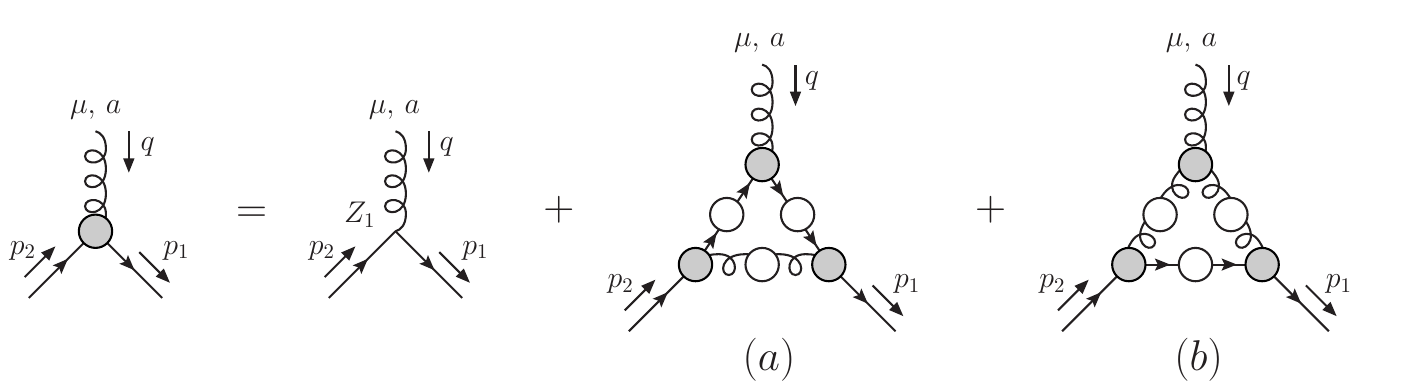}
 \vspace{-0.75cm}
 \caption{Truncated SDE for the quark-gluon vertex obtained equivalently by retaining only the one-particle-exchange diagrams in the BS kernel of \fig{fig:vertex_BS} or the 3PI effective action at three loops. The diagrams $(a)$ and $(b)$ are referred to as ``Abelian'' and ``non-Abelian'', respectively. }
\label{fig:vertex_trunc}
\end{figure}

One truncation that 
manifestly 
satisfies this prerequisite is obtained by retaining the 
single-particle exchange diagrams, $(d_1)$ and $(d_2)$, of the BS kernel in \fig{fig:BS_kernel_skeleton}. 
Indeed, as shown in \fig{fig:criterion_3PI}, closing the kernel composed by these two graphs from either the quark or antiquark side yields exactly the same expression for the quantum correction, $\g^Q_\mu(q,p_2,-p_1)$. Hence, the solution of the truncated vertex SDE depicted in \fig{fig:vertex_trunc} automatically satisfies the SDEs 
of both 
\fig{fig:vertex_BS} and \fig{fig:vertex_BS_anti}.

In terms of the transversely projected vertex, $\gb_\mu(q,p_2,-p_1)$, the truncated SDE reads explicitly
\be 
\gb_\mu(q,p_2,-p_1) = Z_1 \gb^0_\mu + \bar{a}_\mu + \bar{b}_\mu \,, \label{vertex_3PI}
\ee
with $\bar{a}_\mu$ and $\bar{b}_\mu$ denoting the contributions of the diagrams $(a)$ and $(b)$ of \fig{fig:vertex_trunc}, respectively, and given by
\begin{align}
\bar{a}_\mu =&\, \kappa_a \int_k \gb^\rho(-k_2,k+q,-p_1)S(k+q)\gb_\mu(q,k,-k-q)S(k)\gb_\rho(k_2,p_2,-k)\Delta(k_2^2) \,, \nonumber\\
\bar{b}_\mu =&\,\kappa_b \int_k \gb^\nu(-k_1,k,-p_1)S(k)\gb^\rho(k_2,p_2,-k)\gb_{\mu\nu\rho}(q,k_1,-k_2)\Delta(k_1^2)\Delta(k_2^2) \,,
\end{align}
where $\kappa_a \coloneqq ig^2(C_A/2 - C_F)$ and $\kappa_b \coloneqq ig^2C_A/2$, $C_A$ is the Casimir eigenvalue in the adjoint representation [$C_A = 3$ for SU(3)], and $k_{1,2} \coloneqq k - p_{1,2}$.

\begin{figure}[h!]
 \includegraphics[width=0.8\textwidth]{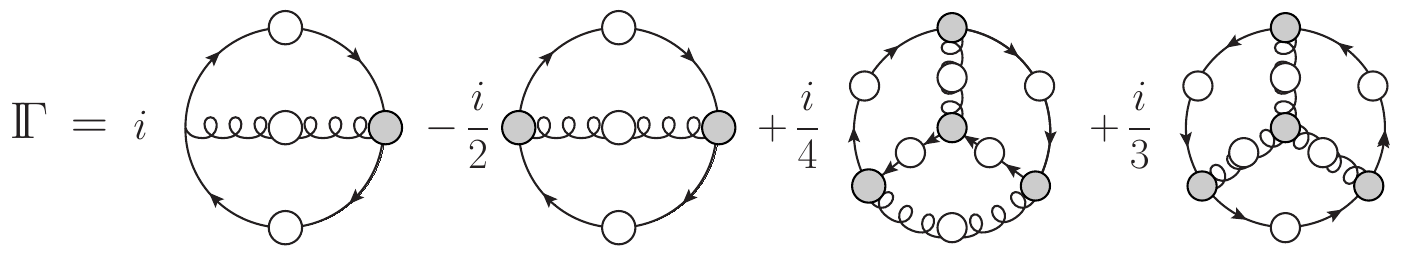}
 \vspace{-0.5cm}
 \caption{Loop diagrams, $\fatg$, of the 3PI effective action truncated at three-loop order. We omit diagrams that do not contain quarks, because they are not relevant to the present discussion. }
\label{fig:3PI_eff_act}
\end{figure}

Crucially, this 
result coincides with the structure derived from the 3PI effective action~\cite{Cornwall:1974vz,Cornwall:1973ts} 
at the three-loop level~\cite{Berges:2004pu,Berges:2004yj,Carrington:2010qq,York:2012ib}, 
which has been previously applied to the study of the quark--gluon vertex ~\cite{Alkofer:2008tt,Williams:2015cvx,Aguilar:2024ciu,Wieland:2026iml}. 

Specifically, the 3PI effective action,  
$\Gamma_{\!\!\srm{3PI}}$, is given by~\cite{Berges:2004pu,Berges:2004yj,Carrington:2010qq,York:2012ib,Williams:2015cvx,Sanchis-Alepuz:2015tha}
\be 
\Gamma_{\!\!\srm{3PI}} = \Gamma_{\!\srm{c\ell}} - i \Tr \left[ \ln S^{-1} \right]  - i \Tr \left[ S_0^{-1} S \right] + \fatg\,, \label{eff_act}
\ee
where $\Gamma_{\!\srm{c\ell}} $ is the classical action, while $\fatg$ contains the 
quantum corrections up to three loops, shown in \fig{fig:3PI_eff_act}. In the above equation, the traces are over all continuous and discrete indices, and we omit terms that do not involve quark propagators or quark-gluon vertices, since they are not relevant for the present analysis. The SDEs for the quark propagator, $S$, and quark-gluon vertex, $\Gamma_\mu$, can then be obtained by extremizing $\Gamma_{\!\!\srm{3PI}}$, \ie
\be 
\frac{\delta\Gamma_{\!\!\srm{3PI}}}{\delta S} = 0
\,, \qquad \frac{\delta\Gamma_{\!\!\srm{3PI}}}{\delta \Gamma_{\mu}} = 0 \,. \label{3PI_EOM}
\ee

\begin{figure}[h!]
 \includegraphics[width=1\textwidth]{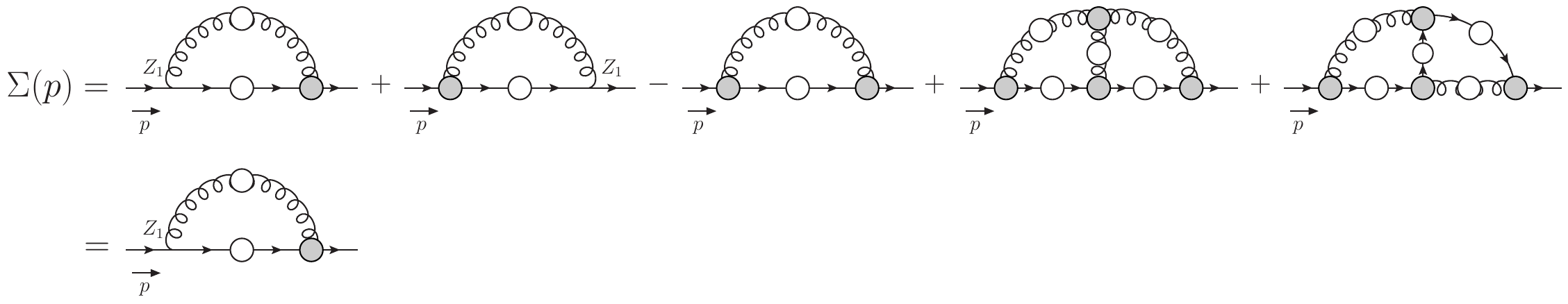}
 \vspace{-1.cm}
 \caption{Quark self energy obtained from the 3PI effective action at three loops, shown in \fig{fig:3PI_eff_act}. Using the vertex SDE derived from the same effective action, \ie \fig{fig:vertex_trunc}, the first line can be simplified into the standard form of \1eq{quantum_parts}, shown in the second line. }
\label{fig:gap_3PI}
\end{figure}

With this procedure, one obtains the SDE for the quark-gluon vertex shown in \fig{fig:vertex_trunc}, whose quantum diagrams correspond exactly with those of \fig{fig:criterion_3PI}, derived from the one-particle exchange truncation of the BS kernel shown. Then, for the quark self-energy, \1eq{3PI_EOM}  yields
\be 
S^{-1} = S^{-1}_0 - i\Sigma\,, \qquad \Sigma = - i \frac{\delta \fatg}{\delta S} \,,
\ee
with the self-energy, $\Sigma$, given by the expression in \fig{fig:gap_3PI}. Note that using the corresponding 3PI vertex SDE of \fig{fig:vertex_trunc}, most diagrams in the first line of \fig{fig:gap_3PI} cancel, such that the gap equation reduces to the standard form of \1eq{quark_gap}~\cite{Berges:2004pu,Berges:2004yj,Williams:2015cvx,Sanchis-Alepuz:2015tha,Wieland:2026iml}.

In the Landau gauge, a further approximation can be made for the three-gluon vertex appearing in diagram ($b_\mu$) of \fig{fig:vertex_trunc}. Specifically, we capitalize on the ``planar degeneracy'' of the transversely projected three-gluon vertex, $\gb^{\mu\nu\rho}(q,r,p)$, which can be accurately described~\cite{Blum:2014gna,Eichmann:2014xya,Huber:2016tvc,Pinto-Gomez:2022brg,Ferreira:2023fva,Aguilar:2023qqd,Pinto-Gomez:2024mrk,Azevedo:2026dzc} by its tree-level tensor 
structure and the corresponding soft-gluon form factor, $\Ls$, through
\be
\overline{\g}^{\mu\nu\rho}(q,r,p)= \Ls(s^2)\overline{\g}_0^{\mu\nu\rho}(q,r,p)\,,\qquad s^2=\frac{1}{2}(q^2+r^2+p^2)\,, \label{planar}
\ee
where
\be
\g_0^{\mu\nu\rho}(q,r,p)=g^{\nu\rho}(r-p)^\mu+g^{\mu\rho}(p-q)^\nu+g^{\mu\nu}(q-r)^\rho\,.
\ee
This approximation preserves the Bose symmetry of $\overline{\g}^{\mu\nu\rho}(q,r,p)$, its leading perturbative behavior, and is exact in the soft-gluon limit. Moreover, it has been shown in numerous works to be accurate in the infrared~\cite{Blum:2014gna,Eichmann:2014xya,Huber:2016tvc,Ferreira:2023fva,Aguilar:2023qqd, Pinto-Gomez:2022brg,Pinto-Gomez:2024mrk,Azevedo:2026dzc}.

In the asymptotic and numerical analysis carried out in the following two sections, we will use explicitly the three-loop 3PI truncation given by \2eqs{vertex_3PI}{quark_gap}, with the planar degeneracy approximation of \1eq{planar}. 

We close this section by pointing out that the one-loop dressed 
graphs $(d_3)$, $(d_4)$, 
and $(d_5)$
of the BS kernel in \fig{fig:BS_kernel_skeleton}
also satisfy the quark-antiquark requirement, as a pictorial demonstration similar to that
of \fig{fig:criterion_3PI}
may show. 
It would be interesting to explore a possible connection of this extended truncation with higher-order nPI effective actions.

\section{Asymptotic analysis}\label{sec:uv_behavior}

In this section, we show that the constituent mass function ${\cal M}(p^2)$ 
and the classical form factor $\lambda_1(q^2,p_2^2,p_1^2)$, obtained from the truncated system shown in 
Figs.~\ref{fig:trick_compact} and \ref{fig:vertex_trunc}, display 
the correct one-loop resummed ultraviolet behavior detailed in \2eqs{lambda_asympt}{eq:M_OPE_unified} below. 
 Moreover, our asymptotic analysis of the key SDEs establishes that, while $Z_1$ and $Z_m$ diverge in 
perturbation theory, they turn out to be finite non-perturbatively; in fact, 
interestingly, they vanish identically as the ultraviolet cutoff is removed.
This result is entirely consistent with the non-perturbative structure of the quark-gluon vertex STI. Indeed, in Sec.~\ref{subsec:STI}, we show that this fundamental identity is 
precisely 
satisfied by our truncation scheme at leading asymptotic order in the deep 
ultraviolet regime. 

All calculations are performed using space-like (Euclidean) momenta, 
$p_{\srm{E}}^2 = - p^2 > 0$, where the subscript ``E'' is henceforth omitted 
for compactness. Within this metric convention, the vertex form factors are 
parametrized as $\lambda_i(q^2,p_2^2,p_1^2) \equiv \lambda_i(p_1^2,p_2^2,\varphi)$, 
where $\varphi$ denotes the angle between the incoming momenta $p_1$ and $p_2$.

Because our focus is restricted to the leading ultraviolet behavior of the 
solution, several key simplifications occur within the SDE system,
enumerated below by $(S_i)$:

\begin{enumerate}
[label=({\itshape S}\textsubscript{\arabic*\,})]

\item\label{sim1}
Since in the Landau gauge the anomalous dimension of the quark dressing function vanishes at one-loop, we do not consider the dynamical equation of $A(p^2)$ 
in \1eq{A_dSigma_final}.

\item\label{sim2}
Similarly, at one-loop, the abelian diagram, $(a)$, of the SDE in \fig{fig:vertex_trunc} is finite in the Landau gauge~\cite{Davydychev:2000rt}, and its contribution to the asymptotic behavior of the vertex is subleading. Hence, 
for the purposes of this analysis 
we omit this diagram entirely.

\item\label{sim3}
Moreover, we retain only the classical form factor, $\lambda_1$, of the vertex, and the diagram $(c_1)$ in the expression for $\Sigma_B(p^2)$ in \fig{fig:trick_compact}. All other terms contribute to the anomalous dimensions only at two loops or higher.

\item\label{sim4}
Since the leading asymptotic behavior of $\lambda_1(p_1^2,p_2^2,\varphi)$ is the same when any one of the external momenta tends to infinity [see \1eq{lambda_asympt}], we can treat it as a function of a single variable, $\lambda_i(p_1^2,p_2^2,\varphi)\to \lambda_1(\bar{p}^2)$, where $\bar{p}$ can be chosen to be any of the momenta, $p_1$, $p_2$, or $q$, that is tending to infinity. Moreover, we can analyze the SDE for $\lambda_1(p_1^2,p_2^2,\varphi)$ in the soft-gluon limit ($q = 0$, equivalently $p_1^2 = p_2^2 = p^2$, with $\varphi = 0$), where the SDE simplifies considerably. In this case, for the $\lambda_1(p^2,p^2,0)$ appearing on the l.h.s. of the vertex equation, we take $\bar{p}^2 = p^2$, whereas for those form factors appearing inside the loops, we take $\bar{p}$ to be the virtual gluon momentum of the corresponding diagram.
\end{enumerate}

With the above simplifications, the equations for $\lambda_1(p^2)$ and ${\cal M}(p^2)$ reduce to 
\begin{subequations}\label{asympt}
\begin{align}
\lambda_1(x) =&\, Z_1 + \frac{\alpha_s C_\mathrm{A} }{6 \pi^2} \int_{y,\theta} {\cal Z}^2(y)
   \Ls(y)\lambda_1^2(y) \frac{ s_\theta^2 (3 y + 2 c_\theta \sqrt{x y})  }{ y^2 A(z)\left[ z+{\cal M}^2(z)\right] } \,, \label{lambda_1_simp} \\
 {\cal M}(x) =&\, \frac{Z_4 m(\mu^2)}{A(x)} + \frac{3\alpha_s C_F}{2\pi^2A(x)} \int_{y,\theta} \frac{{\cal M}(y) {\cal Z}(u) \lambda_1^2(u)}{u A(y)\left[ y + {\cal M}^2(y) \right] } \,,\label{M_simp}
\end{align}
\end{subequations}
where we define the variables $x\coloneqq p^2$, $y\coloneqq k^2$, $z \coloneqq y + x + 2 \sqrt{x y} c_\theta$, \mbox{$u \coloneqq y + x - 2 \sqrt{x y} c_\theta$}, $c_\theta \coloneqq \cos\theta$ and $s_\theta \coloneqq \sin\theta$, and the integral measure reduces to
\be
\frac{1}{2\pi}\int d^4k_{\s E} = \int_{y,\theta} \coloneqq\int_{0}^{\LambdaUV^2} \!\! dy \, y \! \int_0^\pi\!\! d\theta \, s^2_\theta \,, \label{ang_msr}
\ee
where we introduce an ultraviolet cutoff ${\LambdaUV^2}$ as regulator.

When both $p^2$ and $\mu^2$ tend to infinity, the RG-resummed perturbation theory at one loop dictates that
\be
\label{lambda_asympt}
\lambda_1(\bar{p}^2) \sim\, \LUV^{\gamma_{1}/b_0}(\bar{p}^2,\mu^2) \,,
\ee
with
\be
\LUV(p^2,\mu^2)\coloneqq c_\srm{UV}\ln(p^2/\Lambda_{\srm{MOM}}^2) \,, \qquad c_\srm{UV} \coloneqq 1/\ln(\mu^2/\Lambda_\srm{MOM}^2) \,, \label{LUV}
\ee
where $\Lambda_{\srm{MOM}}$ is the $\Lambda_{\srm{QCD}}$ scale in the MOM renormalization scheme employed. 

Similarly, in the deep ultraviolet regime,  the total mass function ${\cal M}(p^2)$  takes the unified form~\cite{Lane:1974he,Politzer:1976tv,Miransky:1985wzx}
\begin{equation}
{\cal M}(p^2) \sim \hat{m}\ln^{\gamma_m/b_0}\left(\frac{p^2}{\Lambda_{\srm{MOM}}^2}\right) \!+ \,\,\frac{c_\chi}{p^2}\,\ln^{-\gamma_m/b_0 - 1}\left(\frac{p^2}{\Lambda_{\srm{MOM}}^2}\right) \,,
\label{eq:M_OPE_unified}
\end{equation}
where $\hat{m}$ is the $\mu$-independent (but scheme-dependent)  
current quark mass, 
\be 
\hat{m} \coloneqq m(\mu^2)\ln^{-\gamma_m/b_0}(\mu^2/\Lambda_{\srm{MOM}}^2) \,, \label{mhat_def}
\ee
and $c_\chi$ is an RGI constant, related to the $\mu$-independent chiral condensate, $\chicond$, by~\cite{Lane:1974he,Politzer:1976tv,Miransky:1985wzx}
\be 
c_\chi = \frac{4\pi^2\gamma_m}{3b_0}\langle \bar{\psi} \psi\rangle\,.
\ee
We recall that, at one loop, the $\mu$-dependent chiral condensate, $\langle \bar{\psi} \psi\rangle_\mu$, is related to $\chicond$ by
\be 
\chicond = \langle \bar{\psi} \psi\rangle_\mu\ln^{\gamma_m/b_0}\left(\mu^2/\Lambda_{\srm{MOM}}^2\right) \,.
\ee

The physical behavior of  ${\cal M}(p^2)$ in \1eq{eq:M_OPE_unified} reduces to two distinct regimes:
($\it a$) the strict chiral limit ($m = 0$), 
where the first term vanishes identically, leaving only the power-law component driven by spontaneous chiral symmetry breaking, and ($\it b$) the non-chiral case ($m > 0$), where both terms are actively present;     however, because the dynamical power-law component decays as $1/p^2$, it is rapidly suppressed at high momenta, leaving the logarithmic tail to dominate the asymptotic running.

Finally, the exponents of the logarithms involve the first coefficient of the QCD $\beta$ function, $b_0 \coloneqq (11C_A - 4 N_f T_R)/3$, with $T_R = 1/2$, and the anomalous dimensions, $\gamma_i$, with \mbox{$i = 1,2,3,4,A,m,c$}, defined by
\be \label{beta_gammaa_def}
\beta(\alpha_s) = \frac{\partial \alpha_s}{\partial \ln \mu^2} = - \frac{b_0}{4\pi} \alpha_s^2 + {\cal O}(\alpha_s^3) \,, \qquad \gamma_i(\alpha_s) = \frac{1}{Z_i}\frac{\partial Z_i}{\partial \ln \mu^2} = -\frac{\gamma_i}{4\pi} \alpha_s + {\cal O}(\alpha_s^2) \,.
\ee
For the quark-gluon vertex, we have 
$\gamma_{1} \coloneqq -3C_A/4$,  
and for the current mass, $\gamma_m = -3C_F$.

\subsection{Anomalous dimension of the quark-gluon vertex}\label{subsec:asympt_lambda_1}

Let us first consider \1eq{lambda_1_simp} for $\lambda_1(x)$. In the deep ultraviolet regime (large $x$ and $y$), the mass function ${\cal M}(y)$ in the denominators of the integrands may be safely neglected. To extract the asymptotic limit, we assume that all ingredients except $\lambda_1(x)$ itself adhere to their respective one-loop  resummed forms
\be 
A(p^2) \sim 1\,, \qquad {\cal Z}(p^2) \sim \LUV^{-\gamma_{A}/b_0}(p^2,\mu^2) \,,  \qquad \Ls(p^2) \sim \LUV^{\gamma_{3}/b_0}(p^2,\mu^2) \,, \label{A_Delta_Lsg_asympt}
\ee
where the corresponding anomalous dimensions are given by $\gamma_A = (13 C_A - 8 N_f T_R )/6$ and $\gamma_{3} = (17 C_A - 16 N_f T_R )/12$. Consequently, by executing the standard angular integrations,
\begin{align}
\int_0^\pi \frac{s_\theta^4}{z} =&\, \frac{\pi}{8}\left[ \frac{1}{x}\left(3 - \frac{y}{x}\right)\Theta( x - y ) + \frac{1}{y}\left(3 - \frac{x}{y}\right) \Theta( y - x ) \right]  \,, \nonumber\\
\int_0^\pi \frac{s_\theta^4 c_\theta}{z} = &\, \frac{\pi}{16\sqrt{xy}}\left[ \frac{y}{x^2}(y-2x)\Theta( x - y ) + \frac{x}{y^2}(x - 2 y )\Theta( y - x ) \right] \,,
\end{align}
with $\Theta(x)$ denoting the Heaviside step function, \1eq{lambda_1_simp} reduces to
\begin{align} 
\lambda_1(x) =&\, Z_1 + \frac{C}{x^2}\! \int_0^x \!\! dy \, {\cal R}(y) \lambda_1^2(y)  ( 7 x-2 y )  + C\! \int_x^{\LambdaUV^2} \!\! \frac{dy}{y^2} \, {\cal R}(y) \lambda_1^2(y) \left(\frac{x^2}{y} - 5 x + 9 y \right)  \,, \label{lambda_1_sg_uv}
\end{align}
where $C \coloneqq \alpha_s C_A /( 48 \pi )$ and we define
\be 
{\cal R}(x)\coloneqq {\cal Z}^2(y) \Ls(y)\sim c_{\cal R}\ln^{d_{\cal R}}(x/\Lambda_\srm{MOM}^2) \,, \label{K_asympt}
\ee
with $d_{\cal R} \coloneqq (\gamma_{3}-2\gamma_A)/b_0$ and $c_{\cal R} \coloneqq \ln^{-d_{\cal R}}(\mu^2/\Lambda_\srm{MOM}^2)$.

Now, \1eq{lambda_1_sg_uv} can be converted into a nonlinear differential equation by multiplying it by $x^2$ and differentiating five times with respect to $x$. This systematic procedure yields
\be 
x^3\frac{d^5}{dx^5}\left[x^2\lambda_1(x)\right] - 6 x C \frac{d}{dx}\left[\lambda_1^2(x){\cal R}(x) \right] + 36 C\lambda_1^2(x) {\cal R}(x) = 0 \,. \label{lambda_1_sg_uv_diff}
\ee

We seek an asymptotic solution for \1eq{lambda_1_sg_uv_diff} of the form\footnote{The Ansatz may be generalized to include powers of $x$, furnishing additional solutions. However, from \1eq{lambda_1_sg_uv_diff} follows that 
only negative powers are allowed, 
which for large $x$
are subleading 
and will be neglected.}
\be 
\lambda_1(x) = a \ln^{\delta}(x/\Lambda_\srm{MOM}^2) \,, \label{lambda1_ansatz}
\ee
where $a$ and $\delta$ are constants. Substituting into \1eq{lambda_1_sg_uv_diff} the above Ansatz, together with \1eq{K_asympt}, and expanding at large $x$, yields to leading order in $\ln(x/\Lambda_{\srm{MOM}}^2)$,
\be 
\delta\ln^{-1+\delta}(x/\Lambda_\srm{MOM}^2) = - 9 a c_{\cal R} C \ln^{d_{\cal R}+2\delta}(x/\Lambda_{\srm{MOM}}^2) \,. \label{lambda_1_asympt_eq}
\ee

At this point, since \1eq{lambda_1_asympt_eq} must hold for arbitrary (asymptotically large) $x$, the powers of the logarithms must be equal, \ie
\be 
\delta = - 1 - d_{\cal R} = - 1 - (\gamma_{3} - 2 \gamma_A )/b_0 = - 3C_A/(4b_0) = \gamma_{1}/b_0 \,, \label{delta_sol}
\ee
which is precisely the anomalous dimension of the quark-gluon vertex. Then, solving for the constant $a$, using \1eq{delta_sol}, furnishes
\be 
a = \frac{3C_A}{4b_0 c_{\cal R} C} = \frac{4\pi}{\alpha_s b_0}\ln^{d_{\cal R}}(\mu^2/\Lambda_\srm{MOM}^2) \,.
\ee
Note that,
due to the nonlinearity of \1eq{lambda_1_sg_uv_diff},
both $\delta$ and $a$ were determined from the differential equation, without invoking a boundary condition. 

To complete, for $\mu\to \infty$, we can use the one-loop form of the running coupling,
\be
\alpha_s(\mu^2) = \frac{4\pi}{b_0\ln(\mu^2/\Lambda_\srm{MOM}^2)} \,, \label{alpha_UV}
\ee
which implies
\be 
a = \ln^{1 + d_{\cal R}}(\mu^2/\Lambda_\srm{MOM}^2) = \ln^{-\gamma_{1}/b_0}(\mu^2/\Lambda_\srm{MOM}^2) \,. \label{a_sol}
\ee
Then, combining \2eqs{delta_sol}{a_sol} into \1eq{lambda1_ansatz} yields precisely \1eq{lambda_asympt}.

\subsection{Anomalous dimension of the constituent quark mass}\label{subsec:asympt_M}

We next substitute the asymptotic result for $\lambda_1(x)$ derived above 
into \1eq{M_simp} to determine the behavior of the mass function ${\cal M}(x)$.
To handle the angular integral therein, we employ the standard angular approximation~\cite{Fischer:2002eq,Fischer:2003rp}, 
\be
\int_0^\pi d\theta \frac{s^2_\theta f(u)}{u} \approx f(\max[x,y])\int_0^\pi d\theta \frac{s^2_\theta }{u} \,, \label{ang_approx}
\ee
which holds to good accuracy when
$f(u)$ is a slowly (\eg logarithmically) varying function, as is the case for ${\cal Z}(u)$ and $\lambda_1(u)$ in the ultraviolet. Then, using
\be 
\int_0^\pi \!\! d\theta \frac{s_\theta^2}{u} = \frac{\pi}{2}\left[ \frac{1}{x}\Theta(x-y) + \frac{1}{y}\Theta(y-x) \right] \,,
\ee
we obtain
\be 
{\cal M}(x) = \frac{Z_4 m(\mu^2)}{A(x)} + \frac{C_m\alpha_s}{ A(x)}\!\left\lbrace  \frac{\lambda_1^2(x) {\cal Z}(x)}{x}\!\int_0^x \!\! dy \, \frac{ y {\cal M}(y) }{A(y)[ y  + {\cal M}^2(y) ] } + \!\int_x^{\LambdaUV^2}\!\!\!\!\!  dy \, \frac{ {\cal M}(y) {\cal Z}(y)\lambda_1^2(y) }{A(y)[ y  + {\cal M}^2(y) ] }  \right\rbrace , \label{M_UV_step1}
\ee
where $C_m \coloneqq 3C_F/(4\pi)$.

At this point, let us note that the running coupling can be defined from the quark-gluon vertex as
\be 
\alpha_s(x) = \alpha_s \lambda_1^2(x) {\cal Z}(x) A^{-2}(x) \,. \label{alpha_qg}
\ee
Then, setting the remaining $A(x)=1$, and $Z_2 = 1$ for consistency, and neglecting the ${\cal M}(y)$ terms in the denominators of \1eq{M_UV_step1}, we obtain [recalling $Z_4 \coloneqq Z_2 Z_m$, see \1eq{Z4}]
\be 
{\cal M}(x) = Z_m m(\mu^2) + C_m\left\lbrace  \frac{\alpha_s(x)}{x}\int_{0}^x \!\! dy \, {\cal M}(y)  + \int_x^{\LambdaUV^2} \!\!  dy \, \frac{ \alpha_s(y)  {\cal M}(y) }{ y }  \right\rbrace \,, \label{M_UV_step5}
\ee
which is a well-known equation for ${\cal M}(p^2)$ in the ultraviolet~\cite{Miransky:1985wzx}.  Importantly, \1eq{M_UV_step5} is linear, in contrast to the vertex equation which remains nonlinear even in the ultraviolet limit [cf. \1eq{lambda_1_sg_uv}]. 

 Next, we convert \1eq{M_UV_step5}  to a differential equation. Differentiating \1eq{M_UV_step5} with respect to $x$ we obtain
\be 
\frac{d {\cal M}(x) }{d x} = C_m \left[ \frac{d}{d x}\left( \frac{\alpha_s (x) }{x}\right) \right] \int_0^x  \!\! dy \,  {\cal M}(y)  \,,\label{M_1der}
\ee
and a second differentiation yields ~\cite{Pagels:1978ba,Miransky:1985wzx}
\be 
\frac{d}{d x}\left[\frac{d {\cal M}(x) }{d x}\middle/\frac{d}{d x}\left( \frac{\alpha_s (x) }{x}\right) \right] = C_m {\cal M}(y) \,. \label{M_ODE}
\ee

In contrast to the quark-gluon vertex in \1eq{lambda_1_sg_uv_diff}, the linear 
differential equation for ${\cal M}(x)$ admits two distinct asymptotic behaviors, 
even in the chiral limit.
Specifically, the general solution of \1eq{M_ODE} has the asymptotic form~\cite{Pagels:1978ba,Miransky:1985wzx}, consistent with 
\1eq{eq:M_OPE_unified}, 
\be 
{\cal M}(x) \sim c_1 x^{-1}\ln^{-\delta_m-1}(x/\Lambda_\srm{MOM}^2) + c_2 \ln^{\delta_m}(x/\Lambda_\srm{MOM}^2) \,,\label{M_UV_ansatz}
\ee
for constants $c_1$, $c_2$, and $\delta_m$; the first and second terms in \1eq{M_UV_ansatz} are respectively called the ``regular'' and ``irregular'' asymptotics~\cite{Pagels:1978ba,Miransky:1985wzx,Fischer:2003rp}. 

Indeed, substituting \1eq{M_UV_ansatz} into \1eq{M_ODE}, together with \1eq{alpha_UV} for the asymptotic behavior of $\alpha_s(x)$, furnishes at leading order in an asymptotic expansion
\be 
(4\pi C_m + b_0 \delta_m )\left[ c_1 x^{-1} \ln^{-\delta_m - 1}(x/\Lambda_\srm{MOM}^2) + c_2  \ln^{ \delta_m}(x/\Lambda_\srm{MOM}^2) \right] = 0 \,,
\ee
which is satisfied for general asymptotic $x$ if
\be 
\delta_m = -\frac{4\pi C_m}{b_0} = \frac{\gamma_m}{b_0} \,, \label{deltam_sol}
\ee
regardless of the value of $m(\mu^2)$. Note that the $\delta_m$ above is precisely the mass anomalous dimension in \1eq{eq:M_OPE_unified}.

To determine which of the two asymptotics in \1eq{M_UV_ansatz} is realized, it is necessary to impose on \1eq{M_ODE} a boundary condition that 
is compatible with the original integral equation in \1eq{M_UV_step5}. Evaluating the latter at $x = \LambdaUV^2$ yields
\be 
{\cal M}(\LambdaUV^2) = Z_m m(\mu^2) + \frac{C_m\alpha_s(\LambdaUV^2)}{\LambdaUV^2} \int_0^{\LambdaUV^2} \!\! dy \, {\cal M}(y) \,. \label{M_boundary}
\ee
Similarly, evaluating \1eq{M_1der} at $x = \LambdaUV^2$ and using \1eq{M_boundary}, gives after some algebra
\be 
\left.\left\lbrace x\frac{ d{\cal M}(x) }{dx} + \left( 1 - \frac{d\alpha_s(x)}{d\ln(x/\Lambda_\srm{MOM}^2)}\right)\left[ {\cal M}(x) - Z_m m(\mu^2) \right] \right\rbrace \right\vert_{x = \LambdaUV^2} = 0 \,. \label{dM_boundary}
\ee
Then, substituting the general solution of \1eq{M_UV_ansatz} in the above expression determines $c_2$, namely
\be 
c_2 = \frac{c_1(1 + \gamma_m/b_0)}{\LambdaUV^2 \ln^{2(1+\gamma_m/b_0)}(\LambdaUV^2/\Lambda_\srm{MOM}^2)} + Z_m m(\mu^2) \ln^{-\gamma_m/b_0}(\LambdaUV^2/\Lambda_\srm{MOM}^2) \,. \label{c2_sol}
\ee

Importantly, the $\LambdaUV\to\infty$ behavior of \1eq{c2_sol} is fundamentally different 
depending on whether $m=0$ or $m>0$,
namely 
\be 
\lim_{\LambdaUV\to\infty} c_2 = \begin{cases}
0\,, &\text{if }m=0 \,, \\
Z_m m(\mu^2)\ln^{-\gamma_m/b_0}(\LambdaUV^2/\Lambda_\srm{MOM}^2) \,, & \text{if }m>0 \,. \label{c2_asympt}
\end{cases}
\ee

Thus, in the chiral limit, substituting \2eqs{deltam_sol}{c2_asympt} into \1eq{M_UV_ansatz} imediately yields the corresponding ${\cal M}(x)$ given in \1eq{eq:M_OPE_unified}, with the identification of $c_1 = c_\chi$.

On the other hand, for $m>0$, \1eq{c2_asympt} contains a divergent factor of $\ln^{-\gamma_m/b_0}(\LambdaUV^2/\Lambda_\srm{MOM}^2)$ (recalling $\gamma_m/b_0<0$ for $N_f \leq 16$). Hence, the only way for $c_2$ to be finite and nonzero as $\LambdaUV\to \infty$, so as to reproduce \1eq{eq:M_OPE_unified}, is if $Z_m\to 0$ precisely as
\be 
Z_m = \LUV^{\gamma_m/b_0}(\LambdaUV^2,\mu^2) \,. \label{Z_m_rate}
\ee
Indeed, \1eq{Z_m_rate} is a well-known result in the exact theory, implied by the RG and the conservation of the axial current~\cite{Lane:1974he,Miransky:1985wzx,Maris:1997hd,Maris:1997tm}.

However, although the condition of \1eq{Z_m_rate} holds in the exact theory, it 
remains to be shown that it is also satisfied at the level of the \textit{truncated} SDE. 
This is demonstrated in the next subsection, where we also establish that $Z_1$ 
displays a similar behavior.

\subsection{non-perturbative vanishing of \texorpdfstring{$Z_1$}{Z1} and \texorpdfstring{$Z_m$}{Zm}}\label{sec:Z1_Zm_0}

A renormalization constant can be finite non-perturbatively, even if the individual 
terms of its perturbative series diverge. For example, suppose 
that the exact non-perturbative form of a given renormalization constant, $Z$, is 
given by~\cite{Collins:1984xc}
\be 
Z = \left[ 1 - g^2(a/b)\ln(\LambdaUV^2/M^2) \right]^{-b} \,,
\ee
for some ultraviolet regulator $\LambdaUV$, a mass scale $M$, and a parameter $b > 0$. 
Then, evidently, $Z \to 0$ in the asymptotic limit $\LambdaUV \to \infty$. Nevertheless, 
at one-loop order---\ie at first order in a power series expansion in $g^2$---one finds
\be 
Z = 1 + a g^2 \ln(\LambdaUV^2/M^2) \,,
\ee
which is clearly divergent. 
Importantly, our truncation scheme explicitly realizes this behavior for both 
the quark--gluon vertex and mass renormalization constants, $Z_1$ and $Z_m$.

To see this, we use the asymptotic forms of $\lambda_1(x)$ and ${\cal M}(x)$ from Secs.~\ref{subsec:asympt_lambda_1} and~\ref{subsec:asympt_M}, which were derived 
without any particular assumptions regarding $Z_1$ and $Z_m$.

Consider first the vertex renormalization constant, $Z_1(\mu^2,\LambdaUV^2)$, where we 
explicitly restore the dependence on the renormalization point and the cutoff. 
Evaluating \1eq{lambda_1_sg_uv} at $x = \LambdaUV^2$ and isolating $Z_1(\mu^2,\LambdaUV^2)$ 
yields
\be
Z_1(\mu^2,\LambdaUV^2) = \lambda_1(\LambdaUV^2) - I_1(\mu^2,\LambdaUV^2) \,, \label{Z_uv_step1}
\ee
with
\be 
I_1(\mu^2,\LambdaUV^2) \coloneqq \frac{C}{\LambdaUV^4}\! \int_0^{\LambdaUV^2} \!\! dy \, {\cal R}(y) \lambda_1^2(y)  ( 7 \LambdaUV^2 -2 y ) \,. \label{I1_def}
\ee
To determine the scaling behavior of $Z_1(\mu^2,\LambdaUV^2)$, we must evaluate the 
large-$\LambdaUV^2$ limit of $I_1(\mu^2,\LambdaUV^2)$. To this end, we partition the 
domain of integration in \1eq{I1_def} into an infrared region, $y\in[0,\bar{y}]$, for a 
large and finite threshold $\bar{y}$, and an ultraviolet interval, $y\in[\bar{y},\LambdaUV^2]$:
\begin{align}
I_1(\mu^2,\LambdaUV^2) =&\, - \frac{C}{\LambdaUV^4}\! \int_0^{\bar{y}} \!\! dy \, {\cal R}(y) \lambda_1^2(y)  ( 7 \LambdaUV^2 -2 y )  \nonumber\\
&\, - \frac{C}{\LambdaUV^4}\! \int_{\bar{y}}^{\LambdaUV^2} \!\! dy \, {\cal R}(y) \lambda_1^2(y)  ( 7 \LambdaUV^2 -2 y ) \,. \label{Z_uv_step3}
\end{align}
Evidently, the infrared contribution falls off as $\sim\LambdaUV^{-2}$, which is 
subleading and can be safely neglected. 

For the remaining ultraviolet integral in \1eq{Z_uv_step3}, we insert the asymptotic 
forms for $\lambda_1(y)$ and ${\cal R}(y)$ given in \2eqs{lambda_asympt}{K_asympt}. 
After some algebraic simplification, this substitution yields
\be 
I_1(\mu^2,\LambdaUV^2) = \frac{\tilde{c}_1}{\LambdaUV^4}\! \int_{\bar{y}}^{\LambdaUV^2}  \!\! dy\frac{ ( 7 \LambdaUV^2 - 2 y ) }{\ln^{1 - \gamma_1/b_0}(y/\Lambda_\srm{MOM}^2)} \,, \qquad \tilde{c}_1 \coloneqq  \frac{C_A}{12b_0}\ln^{-\gamma_1/b_0}(\mu^2/\Lambda_\srm{MOM}^2)\,.\label{I1_asympt}
\ee
The integral in \1eq{I1_asympt} can be evaluated exactly by exploiting the general relation
\begin{align}
\int \!\!dy \, \frac{y^n}{\ln^{1 - s}(y/\Lambda_\srm{MOM}^2)} =&\, - ( - n - 1 )^{-s}(\Lambda_\srm{MOM}^{2})^{n+1}\Gamma\left( s,-(n+1)\ln(y/\Lambda_\srm{MOM}^2) \right) \nonumber\\
\sim &\, \frac{y^{n+1}}{(n+1)\ln^{1-s}(y/\Lambda_\srm{MOM}^2)} \,, \qquad \text{for } n\neq -1\,, \label{upper_gamma}
\end{align}
where $\Gamma(s,x)$ is the upper incomplete gamma function. Expanding this result to lowest 
order for $y\to \infty$ yields the asymptotic behavior in the second line~\cite{Temme:10713}, 
valid for $n\neq-1$ [the case $n = -1$ is detailed in \1eq{int_n_minus_1}]. 

Applying this expansion (with $s = \gamma_1/b_0$) to \1eq{I1_asympt} leads directly to the asymptotic behavior 
\be 
I_1(\mu^2,\LambdaUV^2) \sim \frac{\tilde{c}_1^{\,\prime}}{\ln(\LambdaUV^2/\Lambda_\srm{MOM}^2)}\LUV^{\gamma_1/b_0}(\LambdaUV^2,\mu^2) \,, \qquad \tilde{c}_1^{\,\prime} \coloneqq \frac{C_A}{2b_0}\,. \label{I1_final_scaling}
\ee
Crucially, comparing \1eq{I1_final_scaling} with the known asymptotic behavior of 
the vertex function, $\lambda_1(\LambdaUV^2) \sim \LUV^{\gamma_1/b_0}(\LambdaUV^2,\mu^2)$, 
reveals that $I_1(\mu^2,\LambdaUV^2)$ is suppressed by an additional logarithmic factor 
of $1/\ln(\LambdaUV^2/\Lambda_\srm{MOM}^2)$ as $\LambdaUV\to\infty$. 

Consequently, the asymptotic scaling of the renormalization constant is entirely dictated 
by the first term on the r.h.s. of \1eq{Z_uv_step1}:
\be
Z_1(\mu^2,\LambdaUV^2) \sim \lambda_1(\LambdaUV^2) \sim \LUV^{\gamma_1/b_0}(\LambdaUV^2,\mu^2)\,. \label{Z_1_sg_uv}
\ee
Since $\gamma_1/b_0 < 0$ for $N_f \leq 16$, the 
logarithmic tail forces the constant to collapse completely at the ultraviolet boundary, 
yielding the central analytical result
\be 
\lim_{\LambdaUV\to\infty} Z_1(\mu^2,\LambdaUV^2) = 0 \,. \label{Z_1_0}
\ee

Likewise, we establish that the mass renormalization constant, $Z_m$, vanishes in the limit $\LambdaUV\to\infty$, precisely as dictated by \1eq{Z_m_rate}. The main difference between the present case and the $Z_1$ above is that we cannot invoke \1eq{eq:M_OPE_unified} to evaluate integrals, since that relation has not yet been proved for the truncated SDE for $m>0$. Instead, we must use the more general \2eqs{M_UV_ansatz}{c2_asympt}, which hold for arbitrary (asymptotic) $\LambdaUV$.

We begin by imposing the MOM condition on \1eq{M_UV_step5}, to find
\begin{align}
Z_m(\mu^2,\LambdaUV^2) =&\,c_\mu^\prime + \frac{C_m}{m(\mu^2)}\int_{\mu^2}^{\LambdaUV^2} \!\!  dy \, \frac{ \alpha_s(y)  {\cal M}(y) }{ y }  \,,  \label{Zm_fin_step1}
\end{align}
where
\be 
c_\mu^\prime \coloneqq 1 - \frac{C_m\alpha_s(\mu^2)}{ \mu^2m(\mu^2)} \int_{0}^{\mu^2} \!\! dy \, {\cal M}(y)  \,,
\ee
is clearly finite.

Upon substituting the asymptotic behaviors from \2eqs{alpha_UV}{M_UV_ansatz},
and using that $C_m = -\gamma_m/(4\pi)$,
one finds
\be 
Z_m(\mu^2,\LambdaUV^2) = c_\mu^\prime + \frac{c_2}{m(\mu^2)}\left[ \ln^{\gamma_m/b_0}(\LambdaUV^2/\Lambda_\srm{MOM}^2) - \ln^{\gamma_m/b_0}(\mu^2/\Lambda_\srm{MOM}^2) \right]  \,,
\ee
where the term in square brackets is finite since $\gamma_m/b_0<0$ for $N_f \leq 16$. At this point, we invoke the boundary condition of \1eq{c2_asympt} for $m>0$ to eliminate $c_2$. Noting that the latter is itself proportional to $Z_m$, we have
\be 
Z_m(\mu^2,\LambdaUV^2) = c_\mu^\prime + Z_m(\mu^2,\LambdaUV^2) \ln^{-\gamma_m/b_0}\left(\frac{\LambdaUV^2}{\Lambda_\srm{MOM}^2}\right)\left[ \ln^{\gamma_m/b_0}\left(\frac{\LambdaUV^2}{\Lambda_\srm{MOM}^2}\right) - \ln^{\gamma_m/b_0}\left(\frac{\mu^2}{\Lambda_\srm{MOM}^2}\right) \right]  \,,
\ee
which can be solved for $Z_m$ to obtain
\be 
Z_m(\mu^2,\LambdaUV^2)  = c_\mu^\prime \LUV^{\gamma_m/b_0}(\LambdaUV^2,\mu^2) \,. \label{Zm_asympt}
\ee

The above result has precisely the form of \1eq{Z_m_rate}, with $c_\mu^\prime = 1$, and implies, in analogy to \1eq{Z_1_0}, that $Z_m$ vanishes in the limit when the cutoff is removed, \ie
\be 
\lim_{\LambdaUV\to\infty} Z_m(\mu^2,\LambdaUV^2) =  0\,. \label{Z_m_0}
\ee
Furthermore, combining  \3eqs{M_UV_ansatz}{c2_asympt}{Zm_asympt} completes the proof that ${\cal M}(x)$ has the correct asymptotic behavior given by \1eq{eq:M_OPE_unified} also for $m> 0$ in the truncated SDE.

In agreement with the general observations outlined at the beginning of this section, 
this non-perturbative vanishing behavior is perfectly compatible with the standard 
order-by-order divergence encountered in perturbation theory. Indeed, expanding the 
non-perturbative result of \1eq{Z_1_sg_uv} in powers of $\alpha_s$, and employing 
\1eq{alpha_UV} to express the running coupling factor as
\be 
\LUV(x,\mu^2) = 1 + \frac{\alpha_s b_0}{4\pi}\ln(x/\mu^2) \,,
\ee
yields the first-order perturbative expression
\be 
Z_1(\mu^2,\LambdaUV^2) = - \frac{3C_A\alpha_s}{16\pi}\ln(\LambdaUV^2/\mu^2) + \text{finite} \,, \label{Z1_one_loop}
\ee
which precisely reproduces the standard one-loop divergence of $Z_1$ evaluated with an 
explicit ultraviolet cutoff $\LambdaUV$. Similarly, expanding the asymptotic mass function 
relation of \1eq{Zm_asympt} in powers of $\alpha_s$ yields
\be 
Z_m(\mu^2,\LambdaUV^2) = - \frac{3 C_F \, \alpha_s}{4\pi}\ln(\LambdaUV^2/\mu^2) + \text{finite}\,,
\ee
which correctly matches the known one-loop divergent structure.

\subsection{Asymptotic STI consistency}\label{subsec:STI}

Although finite loop truncations of the $n$PI effective action generally violate 
gauge symmetry~\cite{Arrizabalaga:2002hn,Carrington:2003ut,Berges:2004pu,Reinosa:2006cm,Reinosa:2007vi,Carrington:2010qq,Pilaftsis:2013xna,Brown:2015xma,Carrington:2026vlo}, 
this violation remains strictly controlled within a weak-coupling expansion~\cite{Arrizabalaga:2002hn,Carrington:2003ut,Carrington:2010qq}. 
In particular, expanding an $m$-loop $n$PI effective action in powers of the coupling 
reproduces the exact perturbative effective action up to $m$ loops~\cite{Carrington:2010qq}. 
Consequently, 
an $N$-point function, $\langle 0 | \mathcal{T} [ \phi(x_1) \cdots \phi(x_N) ] | 0 \rangle$ 
with $N \le n$, derived from the corresponding equations of motion, is formally exact up to 
$m - N + 1$ loops in the perturbative series~\cite{Carrington:2010qq}, namely to order 
$\alpha_s^{m-N+1}$. Given that perturbation theory preserves gauge invariance 
order-by-order, the STIs for such an $N$-point function are 
formally accurate up to $\mathcal{O}(\alpha_s^{m-N+1})$.

In particular, the 3PI effective action truncated at three loops formally reproduces the perturbative expansion of the quark-gluon vertex and quark propagator up to one-loop, ${\cal O}(\alpha_s)$, and two-loops, ${\cal O}(\alpha_s^2)$, respectively. Hence, 
at this level of truncation, the well-known STI satisfied by the quark-gluon vertex, 
\be
q^\mu\g_\mu(q,p_2,-p_1) = F(q^2)\left[ S^{-1}(p_1)H(q,p_2,-p_1)-\overline{H}(-q,p_1,-p_2)S^{-1}(p_2)\right] \,, \label{STI}
\ee
should be formally preserved to order $\alpha_s$; here 
$F(p^2) \coloneqq p^2D(p^2)$ is the ghost dressing function, and $\overline{H}\coloneqq \gamma^0 H^\dagger \gamma^0$ is the conjugate of the quark-ghost scattering kernel, $H(q,p_2,-p_1)$.

Because asymptotic freedom dictates that $\alpha_s(p^2) \sim 1/\ln(p^2/\Lambda_\srm{MOM}^2)$ 
at large momenta, it is natural to expect that the two-loop deviations from the 
STI are asymptotically suppressed in the ultraviolet. In fact, 
if the violation is quantified as a relative error, $R$, between the left- and 
right-hand sides of \1eq{STI}, this mismatch must be of order $\mathcal{O}(\alpha_s^2)$, 
thereby behaving as $\mathcal{O}(1/\ln^2(p^2))$ in the deep ultraviolet.

However, this reasoning is, in principle, subject to two apparent caveats: 
(\textit{i}) the fact that we do not solve the full three-loop 3PI equations for 
the gauge sector Green's functions, but instead employ them as external inputs; 
and (\textit{ii}) the implicit assumption that the running coupling vanishes in the 
ultraviolet for the truncated equations, as happens in the full theory. Nevertheless, 
as will be demonstrated below, the truncated system self-consistently overcomes 
both limitations, rendering these potential caveats entirely moot.
In fact, the analytical constraints established in the previous subsections for 
the asymptotic behavior of $\lambda_1$ and $Z_1$ imply that the STI of \1eq{STI} is precisely satisfied by our truncation scheme at leading 
asymptotic order in the ultraviolet—at least for the classical tensor structure, $\lambda_1$.

To see this in some detail, first note that the STI of \1eq{STI}, taken  together with \1eq{renconst}, implies that the renormalization constants are related by
\be
Z_1 = Z_H Z_c^{-1} Z_2^{-1} \,. \label{Z1_STI}
\ee
Given that $Z_H$ is finite to all orders in the Landau gauge~\cite{Taylor:1971ff}, and $Z_2 = 1$ at one loop, the one-loop anomalous dimension of the quark-gluon vertex is the inverse of that associated with the ghost propagator, \ie $\gamma_1 = - \gamma_c = -3C_A/4$. Consequently, $\lambda_1(p^2)$ must have the same ultraviolet scaling as $F(p^2)$, namely
\be 
\lambda_1(p^2) \sim F(p^2) \sim \LUV^{-\gamma_{c}/b_0}(p^2,\mu^2) \,, \label{ghost_asympt}
\ee
which precisely reproduces the ultraviolet behavior given by \1eq{lambda_asympt} and proven in Sec.~\ref{subsec:asympt_lambda_1} for the truncated SDE.

Similarly, the scaling of $Z_1(\mu^2,\LambdaUV^2)$ with $\LambdaUV$ given in \1eq{Z_1_sg_uv} coincides precisely with the STI requirement of \1eq{Z1_STI}. To demonstrate this, we explicitly calculate the 
cutoff-dependence of the ghost renormalization constant, $Z_c$. 

Consider the SDE for $F(p^2)$, which in the Landau gauge reads
\be 
F^{-1}(x) = Z_c(\mu^2,\LambdaUV^2) - \frac{\alpha_s C_A}{2\pi^2}\int_{y,\theta} \!\! y\, s_\theta^2 \, F(y) \frac{ {\cal Z}(z)}{z^2}B_1(x,y,\theta) \,, \label{ghost_SDE}
\ee
where we recall that $z \coloneqq y + x + 2 \sqrt{x y} c_\theta$, and $B_1(r^2,p^2,\varphi)$ denotes the classical form factor of the ghost-gluon vertex in the notation of~\cite{Aguilar:2021okw}; here 
$r$ and $p$ represent the momenta of the incoming antighost and ghost legs, 
respectively, and $\varphi$ denotes the angle between them.

Given that the anomalous dimension of the ghost-gluon vertex vanishes in the Landau gauge~\cite{Taylor:1971ff}, \ie 
$B_1(x,y,\theta) \sim 1$ at large momenta, the SDE simplifies considerably. By invoking the standard angular approximation of \1eq{ang_approx} alongside the elementary integration
\be 
\int_0^\pi \!\! d\theta \frac{s_\theta^4}{z^2} = \frac{3\pi}{8}\left[ \frac{1}{x^2}\Theta( x - y ) + \frac{1}{y^2} \Theta( y - x ) \right] \,,
\ee
we obtain 
\be 
F^{-1}(x) = Z_c(\mu^2,\LambdaUV^2) - \frac{3\alpha_s C_A}{16\pi}\left\lbrace \frac{{\cal Z}(x)}{x^2}\int_{0}^x \!\! dy \, y\, F(y) + \int_{x}^{\LambdaUV^2} \!\! dy \frac{ F(y) {\cal Z}(y) }{y} \right\rbrace \,, \label{ghost_SDE_asympt}
\ee
which is known to yield the correct ultraviolet 
behavior for the ghost dressing function~\cite{Bloch:2001wz}, namely \1eq{ghost_asympt}.

Next, we determine the scaling behavior of $Z_c(\mu^2,\LambdaUV^2)$ by following  a procedure similar to that used for $Z_1(\mu^2,\LambdaUV^2)$ in Sec.~\ref{sec:Z1_Zm_0}. Evaluating \1eq{ghost_SDE_asympt} at $x = \LambdaUV^2$ yields 
\be 
Z_c(\mu^2,\LambdaUV^2) = F^{-1}(\LambdaUV^2) + I_F(\mu^2,\LambdaUV^2) \,, \qquad I_F(\mu^2,\LambdaUV^2) \coloneqq \frac{3\alpha_s C_A}{16\pi}\frac{{\cal Z}(\LambdaUV^2)}{\LambdaUV^4}\int_{0}^{\LambdaUV^2} \!\! dy \, y\, F(y) \,. \label{Zc_int} 
\ee
We then partition the integral  $I_F$ into an infrared and an ultraviolet part, inserting into the latter the asymptotic behaviors of  ${\cal Z}(x)$ and $F(x)$
from 
\2eqs{A_Delta_Lsg_asympt}{ghost_asympt}.
Evaluating this ultraviolet piece 
by means of the identity in \1eq{upper_gamma} with $s = 1 - \gamma_c/b_0$ 
and $n = 1$ leads directly to the scaling law
\be 
I_F(\mu^2,\LambdaUV^2) \sim \frac{c_F}{\ln(\LambdaUV^2/\Lambda_\srm{MOM}^2)} \LUV^{\gamma_c/b_0}(\LambdaUV^2,\mu^2) \,,  \qquad c_F \coloneqq \frac{3 C_A}{8b_0} \,, \label{Zc_asympt_almost}
\ee
which is suppressed relative to $F^{-1}(\LambdaUV^2)$ by an additional  factor of $1/\ln(\LambdaUV^2/\Lambda_\srm{MOM}^2)$.

Hence, the scaling of $Z_c$ at large $\LambdaUV$ is determined by that of $F^{-1}(\LambdaUV^2)$, \ie
\be 
Z_c(\mu^2,\LambdaUV^2) = F^{-1}(\LambdaUV^2) \sim \LUV^{-\gamma_1/b_0}(\LambdaUV^2,\mu^2)\,, \label{Zc_asympt}
\ee
where we used that $\gamma_c = - \gamma_1$.

Crucially, comparing the above expression with \1eq{Z_1_sg_uv}, derived for $Z_1$ in the truncated SDE, we find
\be 
Z_c(\mu^2,\LambdaUV^2) \sim Z_1^{-1}(\mu^2,\LambdaUV^2) \,.
\ee
Therefore, $Z_c$ and $Z_1$  asymptotically satisfy the STI of \1eq{Z1_STI} (with $Z_H = Z_2 = 1$). In particular, while $Z_1\to 0$ for large $\LambdaUV$, the $Z_c$ expressed in \1eq{Zc_asympt} diverges in the same limit.


\section{Numerical analysis}\label{sec:num}

In this section, we present a detailed numerical investigation that fully 
corroborates the first-principles analytical predictions established thus far. 
In particular, we focus on the coupled system of SDEs derived within the 
three-loop 3PI formalism and determine the profiles of both the quark 
propagator and the vertex form factors.

\subsection{Setup and external inputs}\label{subsec:setup}

The SDE of the quark--gluon vertex employed in our analysis is depicted 
diagrammatically in \fig{fig:vertex_trunc}. Notably, since all vertices 
appearing in the defining diagrams are fully dressed, the renormalization 
of this equation is purely subtractive.
On the other hand, the 
gap equation has been cast into two structurally different but physically completely equivalent 
forms: 

($1$) The standard version 
shown diagrammatically in the top panel of \fig{fig:SDEs}, 
where the 
renormalization $Z_1$ multiplies the 
quark self-energy, and must be dynamically 
eliminated.

($2$) The alternative version depicted in \fig{fig:trick_compact}, which possesses a 
more extended diagrammatic structure but is completely free of 
multiplicative renormalization constants.

The bulk of our numerical investigation proceeds by employing formulation ($1$), 
due to its reduced computational load. However, version ($2$) 
is explicitly deployed to evaluate the quark mass dressing function  $B(p^2)$, using as input for $A(p^2)$ the solution obtained from the formulation of ($1$).
Interestingly, as can be seen in \fig{B_manif_fin}, both approaches 
yield identical results for the resulting constituent quark mass within our 
established numerical precision of $10^{-4}$.

The system of SDEs requires as inputs the gluon propagator, $\Delta(q^2)$, the three-gluon vertex form factor, $\Ls(q^2)$, the strong coupling, $\alpha_s$, and the current mass $m$. While it is possible in principle to determine $\Delta(q^2)$ and $\Ls(q^2)$ self-consistently from their own SDEs, for the purposes of this work we treat these functions as external inputs. Specifically, we consider $N_f = 2 +1$ flavor QCD, where $\Delta(q^2)$ and $\Ls(q^2)$ have been  determined in the lattice studies of~\cite{Zafeiropoulos:2019flq,Aguilar:2019uob}.Moreover, the quark propagators of~\cite{Virgili:2022wfx}, which were 
simulated near the physical point for various values of the current mass, serve as benchmarks for the SDE solutions. In the above study, the chiral limit was not provided; here, we obtain it via a linear extrapolation in $m$, which is common practice for the quark propagator~\cite{Bowman:2002bm,Zhang:2003faa,Bowman:2005vx,Wang:2016lsv}. 

Below we discuss these inputs in more detail, enumerating them by ($I_i$): 
\begin{enumerate}[label=({\itshape I}\textsubscript{\arabic*\,})]
\item\label{inp1} 
For the functions $\Delta(q^2)$ and $\Ls(q^2)$, we employ the fits to the 
lattice data of~\cite{Zafeiropoulos:2019flq,Aguilar:2019uob}, originally renormalized at $4.3$~GeV, detailed in App.~\ref{sec:fits}; the 
corresponding curves are displayed in \fig{input_fits}. The functional 
forms of these fits reproduce the one-loop resummed ultraviolet behaviors 
given in \1eq{A_Delta_Lsg_asympt}, while simultaneously capturing the known 
infrared features of both quantities.
In particular, $\Delta(q^2)$ remains finite at the origin, in accordance with 
the generation of a gluon mass gap via the Schwinger mechanism~\cite{Schwinger:1962tp,Cornwall:1981zr,Aguilar:2011xe,Ferreira:2025anh,Comitini:2026wmz}. Conversely, 
both $\Ls(q^2)$ and the derivative $d\Delta(q^2)/dq^2$ diverge logarithmically 
at low momenta~\cite{Athenodorou:2016oyh,Duarte:2016ieu,Boucaud:2017obn,Sternbeck:2017ntv,Aguilar:2019uob,Aguilar:2021lke,Pinto-Gomez:2024mrk}, 
a well-known property driven by the non-perturbative masslessness of the 
ghost~\cite{Aguilar:2013vaa}.

\item 
\label{inp2}
To test the asymptotic results of Sec.~\ref{sec:uv_behavior}, particularly the ultraviolet scaling of $Z_1$ and $Z_m$ in \2eqs{Z_1_sg_uv}{Zm_asympt}, a quantitatively consistent determination of $\Lambda_{\srm{MOM}}$ is essential. In particular, the latter must be compatible with the value of the coupling, $\alpha_s(\mu^2)$, employed in the SDEs [see item~\ref{inp7} below] and remain stable across multiple orders of magnitude of $p^2$. Although the one-loop expression in \1eq{alpha_UV} correctly captures the leading ultraviolet behavior, using it to extract $\Lambda_{\srm{MOM}}$ at scales $\mu\gtrapprox 10$~GeV leads to a substantial underestimate and a residual $\mu$-dependence when matched with the SDE results~\cite{Gao:2021wun}. These discrepancies arise from higher-order corrections incorporated in the SDE analysis but absent in \1eq{alpha_UV}. As discussed in App.~A2 of~\cite{Gao:2021wun}, both can be markedly reduced by employing the two-loop running coupling, which reproduces the correct one-loop asymptotic behavior at sufficiently large $\mu$. Accordingly, we determine $\Lambda_{\srm{MOM}}$ using the asymptotic form of the two-loop running coupling~\cite{Prosperi:2006hx,Deur:2016tte}, which accurately matches the exact two-loop result to better than $2\%$ for $\mu\gtrapprox 10$~GeV,
\be
\alpha_s^{(2)}(\mu^2) = \frac{4\pi}{b_0\ln(\mu^2/\Lambda_{\srm{MOM}})}\left[ 1 - \frac{b_1}{b_0^2}\frac{\ln\ln(\mu^2/\Lambda_{\srm{MOM}})}{\ln(\mu^2/\Lambda_{\srm{MOM}})}\right] \,, \label{alpha_2loop}
\ee
where
\be
b_1 = \frac{34C_A^2}{3} - \frac{20}{3}C_AT_RN_f-4C_FT_RN_f \,, \label{beta_1}
\ee
is the two-loop coefficient of the $\beta$-function.

\item 
\label{inp3}
The fits detailed in App.~\ref{sec:fits} treat $\Lambda_{\srm{MOM}}$ as an adjustable 
parameter, which is determined via the two--loop relation in \1eq{alpha_2loop} from 
the specific value of $\alpha_s(\mu^2)$ employed in the SDEs (see item \ref{inp7} below). In this way, the 
ultraviolet tails of the input fits remain quantitatively consistent with the 
running coupling used throughout the dynamic system.

\item 
\label{inp4}
In \cite{Aguilar:2019uob}, the lattice data for $\Ls(q^2)$ are renormalized 
in the asymmetric MOM scheme, where $\Ls(\mu^2) = 1$, rather than the convention 
employed in the present work. The expression for $\Ls(q^2)$ detailed in 
App.~\ref{sec:fits} includes a finite rescaling, estimated at one loop, which 
converts $\Ls(q^2)$ to the standard MOM scheme defined in \1eq{MOM_cond}.

\item 
\label{inp5}
To ensure the validity of these one-loop relations, we select a renormalization 
scale sufficiently deep in the ultraviolet regime, where perturbation theory 
is highly accurate; specifically, we set $\mu = \mu_{\srm{SDE}} = 10$~GeV.

\item 
\label{inp6}
With the exception of the RGI constituent mass function 
${\cal M}(p^2)$, the lattice inputs $\Delta(q^2)$ and $\Ls(q^2)$, as well as the 
SDE solutions $A(p^2)$, $B(p^2)$, and $\lambda_i(p_1^2,p_2^2,\varphi)$, explicitly 
depend on the choice of the renormalization scale $\mu$. Because these scales vary 
across the literature, employing these inputs and comparing the resulting curves 
requires systematic calibration. Specifically, the lattice data for $\Delta(q^2)$ 
and $\Ls(q^2)$ are defined at $\mu_{\star} = 4.3$~GeV, a choice corresponding to the 
maximum momentum available in the simulations of~\cite{Bogolubsky:2007ud,Bogolubsky:2009dc}. 
Conversely, as motivated in item \ref{inp5} above, the renormalization of the 
SDE system is implemented at the deep ultraviolet scale $\mu_{\srm{SDE}} = 10$~GeV. 
Consistency therefore requires converting the inputs from $\mu_{\star}$ to 
$\mu_{\srm{SDE}}$ via  standard RG evolution relations discussed in App.~\ref{sec:RG}, see, in particular, item \ref{s1} therein.

Similarly, the lattice 
simulations of~\cite{Virgili:2022wfx} employ a renormalization point at 
\mbox{$\mu_{\srm{L}} = 6.8$~GeV}. To facilitate a meaningful comparison, we map both the 
lattice and SDE results for the quark sector to a common reference scale, 
namely $\mu_{\star} = 4.3$~GeV, using the rescaling relations in \1eq{RG}, 
with appropriate configurations for $\mu$ and $\nu$. Specifically, converting the SDE 
solutions requires setting $\nu = \mu_{\star}$ and $\mu = \mu_{\srm{SDE}}$, whereas the 
lattice data map via $\nu = \mu_{\star}$ and $\mu = \mu_{\srm{L}}$.

\item 
\label{inp7}
Ideally, the external parameters $\alpha_s(\mu_{\srm{SDE}}^2)$ and $m(\mu_{\srm{SDE}}^2)$ should be determined by adjusting physical observables, such as the pion mass and decay constants, to experimental values~\cite{Maris:1997hd,Maris:1999nt,Gao:2021wun,Ferreira:2026gbe}. However, that would require solving the pion BS equation in a truncation consistent with our 3PI-based SDEs, which is beyond the scope of the present work. Instead, we tune our parameters by fitting the SDE solution to the near-physical point lattice results of~\cite{Virgili:2022wfx} (originally renormalized at $6.8$~GeV), whose pion mass is $m_\pi = 156$~MeV.

Specifically, we first determine the coupling $\alpha_s(\mu_{\srm{SDE}}^2)$ by matching the chiral-limit 
solution for ${\cal M}(q^2)$ to the $N_f = 2 + 1$ lattice data of~\cite{Virgili:2022wfx}, extrapolated linearly in the bare quark mass to the chiral limit~\cite{Bowman:2002bm,Zhang:2003faa,Bowman:2005vx,Wang:2016lsv}. Then, using the same value of $\alpha_s(\mu_{\srm{SDE}}^2)$, we also compute a solution with nonzero quark mass, which we again match to the lattice data of~\cite{Virgili:2022wfx} to determine $m(\mu_{\srm{SDE}}^2)$. Given that the propagator of~\cite{Virgili:2022wfx} with the lightest current mass is rather noisy, we choose as benchmark the data set with the second smallest value of current mass, corresponding to a \emph{bare} current mass of $9$~MeV.

With the above procedure, we fix our external parameters to $\alpha_s(\mu_{\srm{SDE}}^2)=0.24$ and, for the explicit chiral symmetry breaking case, $m(\mu_{\srm{SDE}}^2)=7.4$~MeV. Then, solving \1eq{alpha_2loop} numerically with the above value of $\alpha_s(\mu_{\srm{SDE}}^2)$ yields $\Lambda_\srm{MOM} = 1.19$~GeV.  
The comparison of the lattice data and their best-fit SDE solutions of ${\cal M}(p^2)$ is shown in the right panel of \fig{A_M_lat}.

Finally, once the SDE solution has been obtained, the above results for $\alpha_s(\mu_\srm{SDE}^2)$ and $m(\mu_\srm{SDE}^2)$ can be evolved to other renormalization points using \2eqs{RG}{full-running-coupling}. In particular, for $\mu = \mu_\star$, which we employ in presenting most of our results, $\alpha_s(\mu_\star^2) = 0.38$ and $m(\mu_\star^2) = 15$~MeV.

\end{enumerate}

\begin{figure}[h!]
\includegraphics[width=0.475\textwidth]{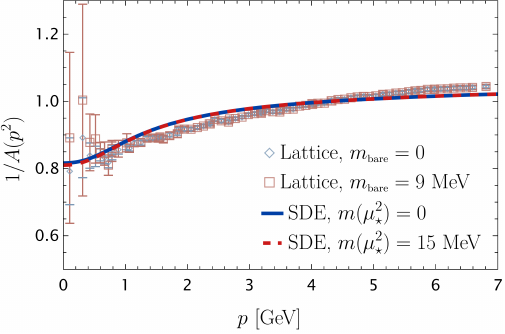}\hfil\includegraphics[width=0.475\textwidth]{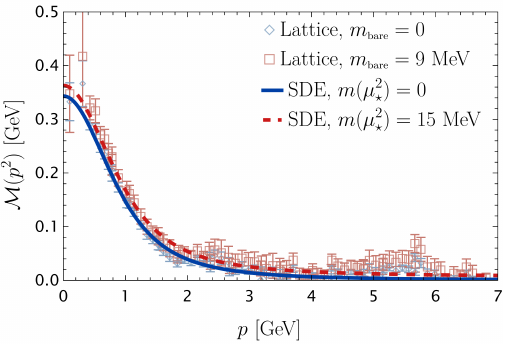}
\caption{SDE solution for $1/A(p^2)$ (left) and ${\cal M}(p^2)$ (right) compared to the lattice data of~\cite{Virgili:2022wfx} at $m\neq 0$ and in the chiral limit; the latter was obtained by extrapolating the data of~\cite{Virgili:2022wfx} linearly in the bare quark mass~\cite{Bowman:2002bm,Zhang:2003faa,Bowman:2005vx,Wang:2016lsv}.}
\label{A_M_lat}
\end{figure}

\subsection{Results and plots}\label{res}

The results of the numerical analysis, enumerated by  ($R_i$),
may be summarized as follows: 

\begin{enumerate}[label=({\itshape R}\textsubscript{\arabic*\,})]
\item\label{res1} 
The numerical solution of the coupled SDE system yields the quark dressing functions 
$A^{-1}(p^2)$ and ${\cal M}(p^2)$, as well as the vertex form factors 
$\lambda_i(p_1^2,p_2^2,\varphi)$ for $i=1,\dots,8$. The resulting curves 
for $A^{-1}(p^2)$ and ${\cal M}(p^2)$
are displayed in \fig{A_M_lat}; both quantities 
exhibit excellent agreement with the lattice data of~\cite{Virgili:2022wfx}. Most importantly, $A^{-1}(p^2)$ exhibits the monotonically increasing behavior found in numerous lattice studies~\cite{Bowman:2002bm,Bonnet:2002ih,Zhang:2003faa,Boucaud:2003dx,Zhang:2004gv,Bowman:2005vx,Parappilly:2005ei,Furui:2005mp,Oliveira:2018lln,Virgili:2022wfx}.

The three-dimensional profiles of the CS form factors $\lambda_{1,5,6,7}(p_1^2,p_2^2,\pi/3)$  
are displayed in the four panels of \fig{lambda_i_3D_CS}. Similarly, the corresponding surfaces for the 
CSB components $\lambda_{2,3,4,8}(p_1^2,p_2^2,\pi/3)$ are shown in the four 
panels of \fig{lambda_i_3D_CSB}. We show the form factors for $m\neq 0$; their chiral limit counterparts are nearly identical.
All quantities are renormalized at the 
common subtraction point $\mu = \mu_\star \coloneqq 4.3 \,\rm{GeV}$, as explained in item ($I_6$) of the previous subsection. 

\begin{figure}[h!]
\includegraphics[width=0.45\textwidth]{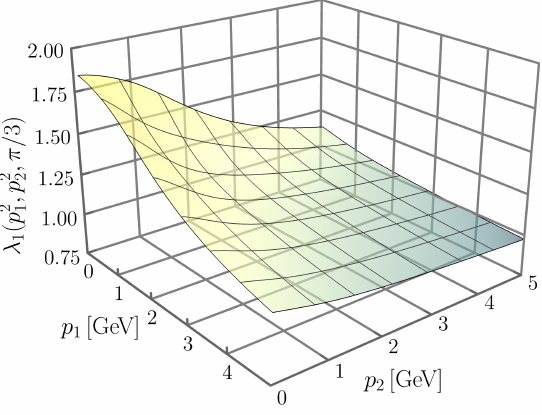}\hfil\includegraphics[width=0.45\textwidth]{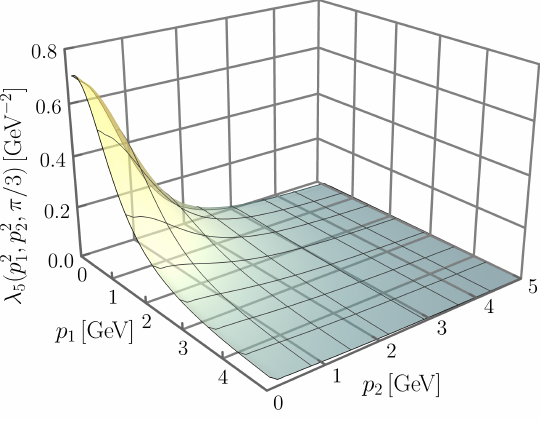}\\
\includegraphics[width=0.45\textwidth]{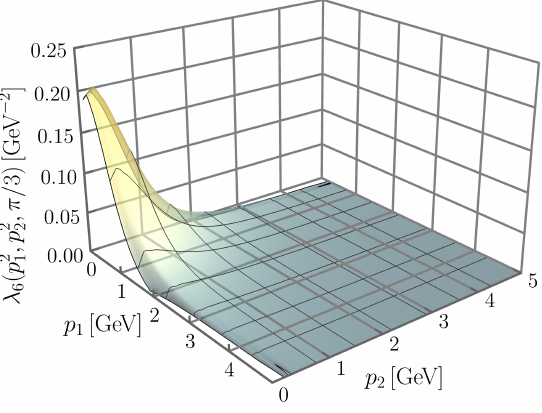}\hfil\includegraphics[width=0.45\textwidth]{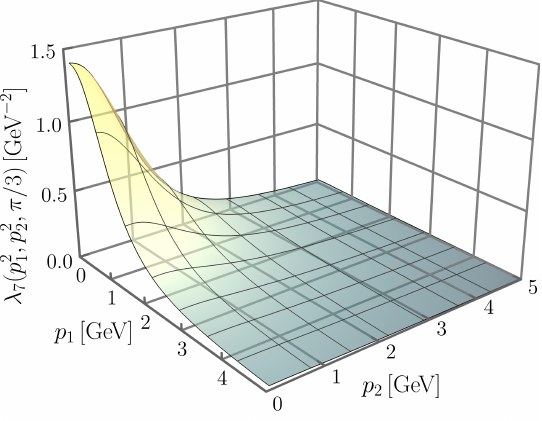}
\caption{CS form factors $\lambda_i(p_1^2,p_2^2, \varphi)$, $i = 1,\,5,\,6,\,7$, for the angle fixed to $\varphi = \pi/3$ and \mbox{$m(\mu_\star^2) = 15$~MeV}. }
\label{lambda_i_3D_CS}
\end{figure}

\item\label{res2} Most form factors $\lambda_i$ agree qualitatively with previous studies using the tensor basis of 
\1eq{qg_basis}~\cite{Mitter:2014wpa,Cyrol:2017ewj,Gao:2021wun,Aguilar:2024ciu,Ferreira:2025wpu,Ferreira:2026gbe,Alkofer:2026zhf},  
with quantitative differences 
that depend on the specific truncation employed. The sole exception is $\lambda_8$, which undergoes a sign reversal, being negative in the infrared and positive in the ultraviolet, a feature not observed in previous works (cf. \fig{lambda_i_vs_pert}). The fact that our SDE solution for $\lambda_8$ reproduces the correct one-loop result in the ultraviolet (see App.~\ref{sec:pertrel}), 
together with a series of 
targeted stability checks, rules out the possibility of a numerical error. Instead, the sign change stems, most
likely, from the small magnitude and high dimensionality of $\lambda_8$, which enhance its sensitivity to delicate cancellations among non-classical form factors in general kinematics; such effects are captured by our 3PI-based kernel but are absent in the earlier works cited above. 
Nevertheless, its suppressed magnitude, combined with the fact that the associated tensor $\tau_8$ is cubic in the external momenta, renders $\lambda_8$ negligible in the infrared~\cite{Mitter:2014wpa,Cyrol:2017ewj,Gao:2021wun,Alkofer:2026zhf}, where its sign becomes truncation-dependent.

\begin{figure}[h!]
\includegraphics[width=0.45\textwidth]{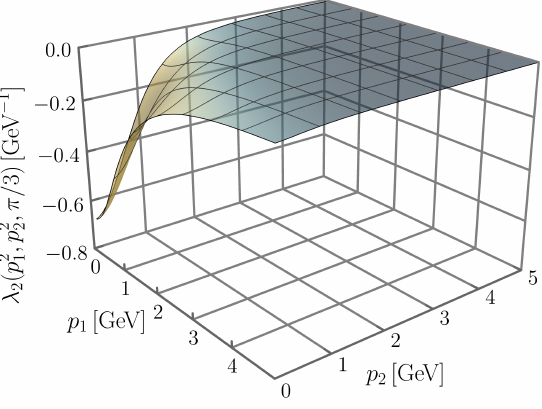}\hfil\includegraphics[width=0.45\textwidth]{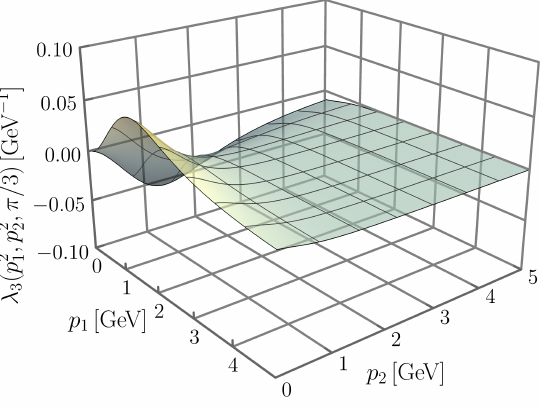}\\
\includegraphics[width=0.45\textwidth]{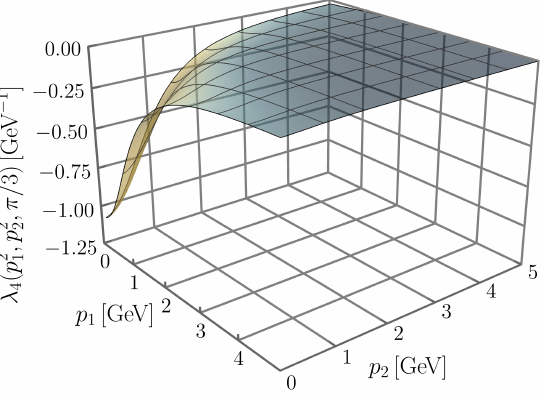}\hfil\includegraphics[width=0.45\textwidth]{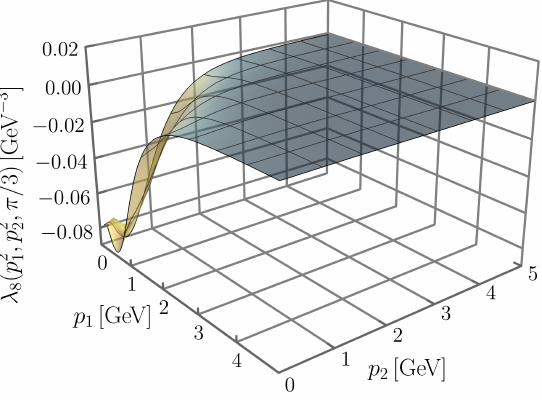}
\caption{CSB form factors $\lambda_i(p_1^2,p_2^2, \varphi)$, $i = 2,\,3,\,4,\,8$, for the angle fixed to $\varphi = \pi/3$ and \mbox{$m(\mu_\star^2) = 15$~MeV}. }
\label{lambda_i_3D_CSB}
\end{figure}

\begin{figure}[h!]
\includegraphics[width=0.475\textwidth]{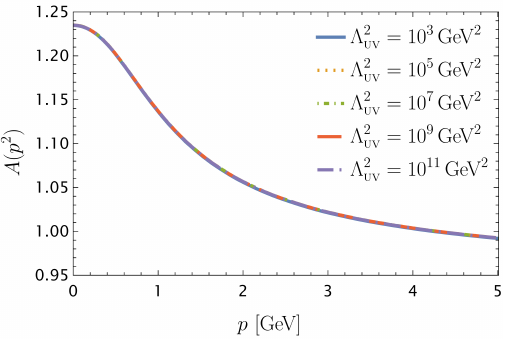}\hfil
\includegraphics[width=0.475\textwidth]{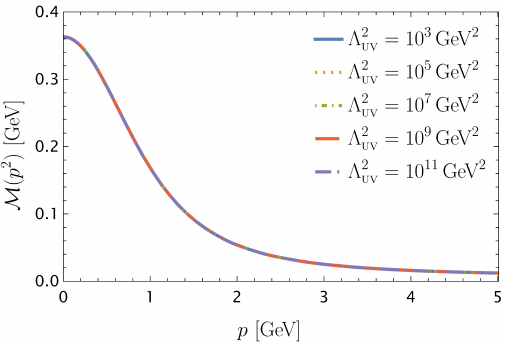}
\caption{SDE solution for $A(p^2)$ (left) and ${\cal M} (p^2)$ (right), for various values of the cutoff \mbox{$\LambdaUV^2\in[10^3,10^{11}]$~GeV}.}
\label{AM_cutoff}
\end{figure}

\begin{figure}[h!]
\includegraphics[width=0.33\textwidth]{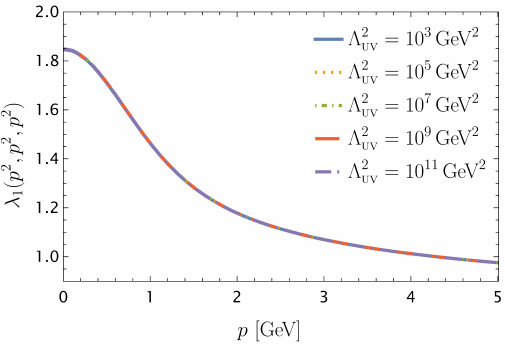}\hfil
\includegraphics[width=0.33\textwidth]{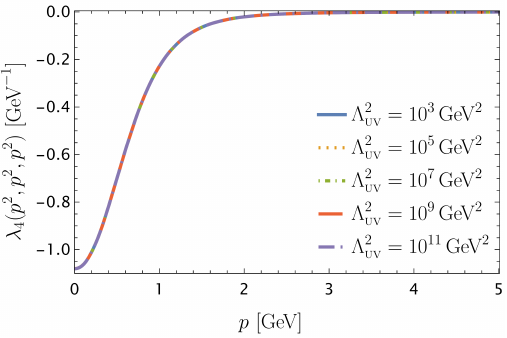}\hfil
\includegraphics[width=0.33\textwidth]{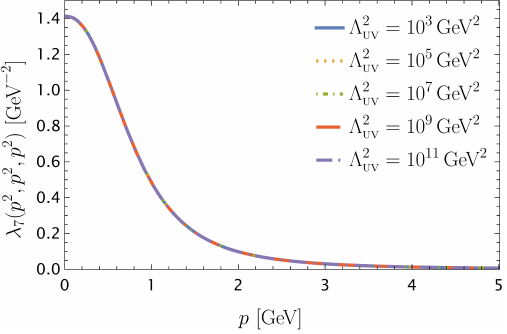}
\caption{SDE solution for the form factors $\lambda_1(p^2,p^2,p^2)$ (left), $\lambda_4(p^2,p^2,p^2)$ (center), and $\lambda_7(p^2,p^2,p^2)$ (right), in the totally symmetric configuration, for various values of the cutoff \mbox{$\LambdaUV^2\in[10^3,10^{11}]$~GeV$^2$}.}
\label{lambdai_cutoff}
\end{figure}

\item\label{res3}
The quantities $A(p^2)$ and ${\cal M}(p^2)$, alongside the dominant vertex form 
factors $\lambda_{1,4,7}(p^2,p^2,p^2)$ evaluated at the symmetric point, exhibit 
exceptional stability as the ultraviolet cutoff is varied between $\Lambda_{\srm{UV}}^2 = 10^3 \,{\rm GeV}^2$ 
and $10^{11} \,{\rm GeV}^2$ (see \fig{AM_cutoff} and \fig{lambdai_cutoff}). 

Similarly, for cutoff values 
exceeding $\LambdaUV^2\sim 10^4 \,{\rm GeV}^2$, 
the three panels of \fig{Lambda_dep} reveal no perceptible cutoff 
dependence for ${\cal M}(0)$, $A(0)$, and $\lambda_{1}(0)$.

For smaller values of $\LambdaUV^2\in[10^2,10^3]$, the above quantities follow, up to logarithms, the characteristic power-law behavior [see \1eq{typical}]
\be 
f_i(\LambdaUV^2) = f_i(\LambdaUV^2 = \infty) + \frac{a_i}{\LambdaUV^2} \,, \label{cutoff_powerlaw}
\ee
with $f_i \in \{{\cal M}(0), A(0), \lambda_1(0,0,0)\}$, 
 and the coefficients $a_i$ denote constants. As demonstrated by the solid black curves in \fig{Lambda_dep}, the numerical SDE data for ${\cal M}(0)$, $A(0)$, and $\lambda_{1}(0)$ are accurately parametrized by \1eq{cutoff_powerlaw}. The
 corresponding insets in these 
figures resolve the low-$\LambdaUV$ transition region, clearly 
illustrating how this power-law running gradually disappears in favor 
of the flat plateau behavior (indicated by red dashed lines) established at large ultraviolet cutoff scales.

\begin{figure}[h!]
\includegraphics[width=0.33\textwidth]{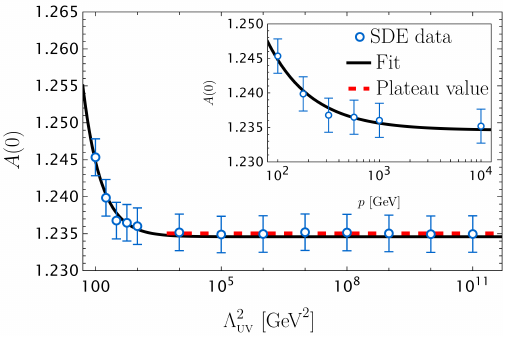}\hfil\includegraphics[width=0.33\textwidth]{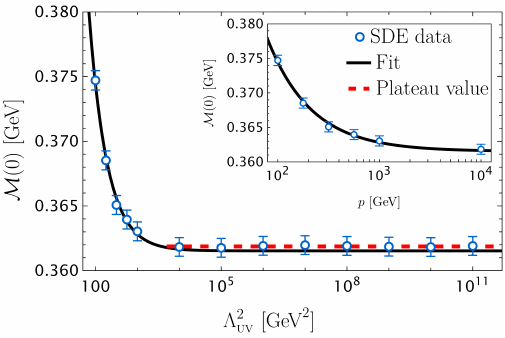}\hfill
\includegraphics[width=0.33\textwidth]{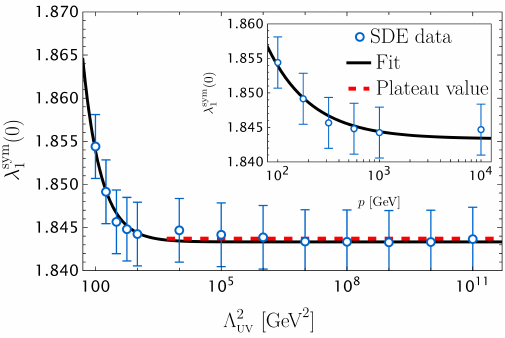}
\caption{SDE results for $A(0)$ (left), ${\cal M}(0)$ (center), and $\lambda_1^{sym}(0)$ (right), for various values of the ultraviolet cutoff \mbox{$\LambdaUV^2\in[10^2,10^{11}]$~GeV$^2$}. The black solid lines are fits employing \1eq{cutoff_powerlaw}, showing the  $1/\LambdaUV^2$ scaling expected for these quantities, while the red-dashed lines are independent estimates of the large $\LambdaUV$ plateau, obtained as the average of the points for $\LambdaUV^2\geq10^4$~GeV$^2$ .}
\label{Lambda_dep}
\end{figure}

\vspace{0.5cm}

\item\label{res4} Next, we verify numerically the asymptotic predictions of \2eqs{Z_1_sg_uv}{Zm_asympt} 
for the explicit dependence of $Z_1(\mu^2,\Lambda_{\srm{UV}}^2)$ and $Z_m(\mu^2,\Lambda_{\srm{UV}}^2)$ 
on the ultraviolet cutoff. In particular, we confirm that both renormalization 
constants vanish identically in the limit $\Lambda_{\srm{UV}}\to\infty$.

Before proceeding, 
however, note that these predictions 
were derived under the assumption of 
an asymptotically large renormalization scale, while the values of $\mu$ employed in our SDE analysis are of the order of a few GeV. Given that, in general, a change in the renormalization point amounts to a multiplicative rescaling, the relations in \2eqs{Z_1_sg_uv}{Zm_asympt} acquire constant multiplicative factors derived in App.~\ref{sec:RG}. 

Specifically, denoting the asymptotically large renormalization scale by 
$\mu_{\rm{as}}$, with 
\mbox{$\mu_{\rm{as}} \gg 
\,\mu_{\star},\,\mu_{\srm{SDE}}$},
and setting in \1eq{RG_Zs}
$\nu =\mu_{\star}$ and 
$\mu = \mu_{\rm{as}}$, \2eqs{Z_1_sg_uv}{Zm_asympt} are recast as
\be 
Z_1(\mu_{\star}^2,\LambdaUV^2) = b_1\LUV^{\gamma_1/b_0}(\LambdaUV^2,\mu^2_{\rm{as}}) \,, \qquad Z_m(\mu_{\star}^2,\LambdaUV^2) = b_m\LUV^{\gamma_m/b_0}(\LambdaUV^2,\mu_{\rm{as}}^2) \,, \label{Zs_asympt_nu}
\ee
where
\be 
b_1 = \frac{1}{\lambda_1^\srm{sym}(\mu_{\star}^2,\mu^2_{\rm{as}})} \,, \qquad b_m = \frac{m(\mu^2_{\rm{as}})}{m(\mu^2_{\star})} \,. \label{bi_def}
\ee
Since both $\lambda_1^\srm{sym}(p^2)$ and $m(p^2)$ are monotonically decreasing functions of $p^2$, it follows that $b_{1,m}<1$.

In \fig{Z_UV} we show the values of $Z_1(\mu_{\star}^2,\LambdaUV^2)$ and $Z_m(\mu_{\star}^2,\LambdaUV^2)$, obtained directly from the SDEs (blue circles), as functions of the variables $w_1 \coloneqq \LUV^{\gamma_1/b_0}(\LambdaUV^2,\mu_{\star}^2)$ and \mbox{$w_m \coloneqq \LUV^{\gamma_m/b_0}(\LambdaUV^2,\mu_{\star}^2)$}, respectively; both renormalization constants have been computed at the same values of \mbox{$\LambdaUV^2 \in [10^3,10^{11}]$}~GeV.
Note that the points of $Z_m$ appear to be 
more spread out than those of $Z_1$; 
this is due to the fact that the nonlinear mapping between $\LambdaUV$ and $w_{1,m}$ depends on different anomalous dimensions ($|\gamma_m| > |\gamma_1|$).

\begin{figure}[h!]
\includegraphics[width=0.475\textwidth]{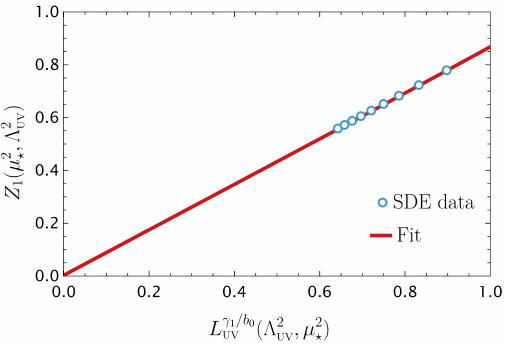}\hfil\includegraphics[width=0.475\textwidth]{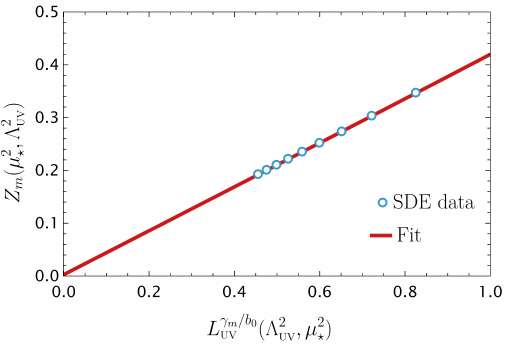}
\caption{SDE results (blue circles) for $Z_1(\mu_{\star}^2,\LambdaUV^2)$ (left) and $Z_m(\mu_{\star}^2,\LambdaUV^2)$ (right), shown as functions of $\LUV^{\gamma_1/b_0}(\LambdaUV^2,\mu_{\star}^2)$ and $\LUV^{\gamma_m/b_0}(\LambdaUV^2,\mu_{\star}^2)$, respectively, where $\LUV(\LambdaUV^2,\nu^2)$ is defined in \1eq{LUV}. The red lines are the corresponding linear fits given by \1eq{Z_fits}.   }
\label{Z_UV}
\end{figure}
 
Clearly, the data points in \fig{Z_UV} for both renormalization constants are distributed along straight lines passing close to the origin, already indicating agreement with \1eq{Zs_asympt_nu}. To extrapolate the SDE results to $\LambdaUV\to\infty$ ($w_{1,m} = 0$), we fit the points with
\be 
Z_1(\mu_{\star}^2,\LambdaUV^2) = a_1 + b_1 \LUV^{\gamma_1/b_0}(\LambdaUV^2,\mu_{\star}^2) \,, \qquad Z_m(\mu_{\star}^2,\LambdaUV^2) = a_m + b_m \LUV^{\gamma_m/b_0}(\LambdaUV^2,\mu_{\star}^2) \,, \label{Z_fits}
\ee
where $a_{1,m}$ and $b_{1,m}$ are free fitting parameters. Then, from the intercepts we obtain $Z_1(\mu_{\star}^2,\infty) = a_1 = (0.3 \pm 2.0)\times 10^{-3}$ and $Z_m(\mu_{\star}^2,\infty) = a_m = (1.5\pm0.8)\times10^{-3}$; the uncertainties are taken as the standard errors of the fits and are dominated by the small numerical noise. Note that $Z_1$ is completely compatible with zero, whereas $Z_m$ is compatible with zero within $2\sigma$. 
Most likely, 
this small deviation between $Z_m(\mu_{\star}^2,\infty)$ and the theoretical prediction originates from the subleading terms of the asymptotic expansion and error in the value of $\Lambda_\srm{MOM}^2$.

Lastly, for the slopes in \1eq{Z_fits} we obtain  $b_1 = 0.865 \pm 0.003$, and $b_m = 0.417 \pm 0.001$, which are both $<1$, as expected. The resulting fits are shown as red lines in \fig{Z_UV}.


\item\label{res5}
We finally compare the 
results for $B(p^2)$ obtained 
using the two SDE versions 
marked as 
($1$) and ($2$) at the beginning of the previous subsection. 
In order to expedite the numerical 
effort, the SDE ($2$) is not treated 
as a coupled system; rather, only the 
equation for $B(p^2)$ is dynamically solved, 
using as inputs for all other quantities appearing in it 
(such as $A(p^2)$ and $\lambda_i$)
the corresponding results obtained from ($1$). The results of this comparison are shown in 
\fig{B_manif_fin}; the left panel corresponds to the chiral limit, while the right panel displays the case with 
a nonvanishing current quark mass. 
In both cases the two curves for $B(p^2)$ show 
perfect coincidence; the relative error is of order $5\times10^{-4}$, and its origin is purely numerical.
We consider these results as a nontrivial corroboration of the entire approach. 

\begin{figure}[h!]
\includegraphics[width=0.475\textwidth]{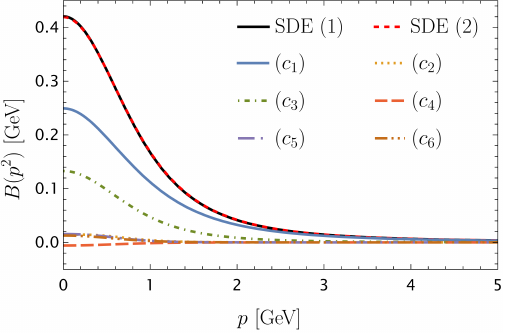}\hfil
\includegraphics[width=0.475\textwidth]{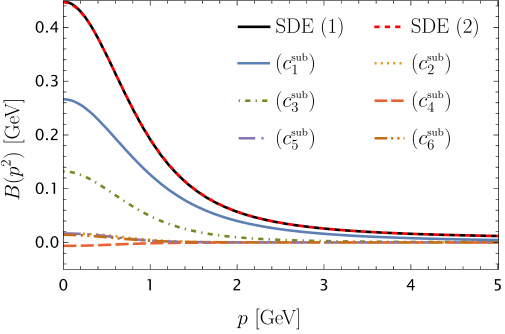}
\caption{Comparison of the $B(p^2)$ obtained from the standard [(1), black solid] and manifestly finite [(2), red-dashed] versions of the quark SDE in the chiral limit (left) and for $m\neq 0$ (right). Also shown are the individual contributions of the diagrams $(c_i)$ of \fig{fig:trick_compact}. For $m\neq 0$, we plot the subtracted values, $(c_i^{\srm{sub}}) := (c_i) - (c_i)_{p^2=\mu^2}$.}
\label{B_manif_fin}
\end{figure}

\item\label{res6}
In addition, we report the individual contributions of the diagrams ($c_i$) shown in \fig{fig:trick_compact}. Since the quark self-energy is logarithmically divergent for $m\neq 0$, in this case we plot the subtracted values, $(c_i^{\srm{sub}}) := (c_i) - (c_i)_{p^2=\mu^2}$, which are strictly finite. 

In both cases, we find that diagram $(c_1)$ (blue solid curves) provides 
the leading contribution across the entire momentum range; this is 
readily understood, since $(c_1)$ is the only diagram that does not vanish 
when the vertices are replaced by their tree-level expressions.
 In fact, all remaining diagrams decay faster than $(c_1)$ in the ultraviolet; this observation, in turn,  corroborates the validity of the simplification implemented in the asymptotic analysis of Sec.~\ref{sec:uv_behavior} [see item \ref{sim3}], where only this contribution to the quark self-energy was retained. Nevertheless, diagram $(c_3)$ (green, dot-dashed) becomes important in the infrared, where it supplies about $1/3$ of the value of $B(0)$. Since $(c_3)$ contains CSB terms of the vertex, this result confirms the findings of previous studies~\cite{Gao:2021wun,Wieland:2026iml,Alkofer:2026zhf}, showing 
 a nontrivial interplay between the propagator and vertex, which is not captured by simplified truncations such as the rainbow ladder approximation.

\end{enumerate}

\section{Conclusions and Outlook}\label{sec:conc}
In this work, we have developed a novel non-perturbative framework for the 
systematic implementation of multiplicative renormalization at the level of the 
SDEs that govern the dynamics of the quark sector of QCD. At the operational 
level, the method trades the multiplicative renormalization constants for exact 
diagrammatic expressions obtained from the defining SDEs. These diagrammatic 
representations are then substituted back into the original SDEs, acting as 
effective counterterms that enforce the complete finiteness of the system. The 
application of this procedure to the gap equation and vertex SDE successfully 
bypasses the ambiguities traditionally associated with multi-loop subdivergences. 
Crucially, far from distorting the underlying non-perturbative physics, the 
resulting framework exposes the subtle algebraic rearrangements and cancellations 
concealed within the loops, rendering them fully transparent and operationally tractable. 

We emphasize that the procedure put forth in this work is mathematically exact, 
involving neither truncations nor approximations within the quark sector. The 
sole underlying assumption is that the gauge sector of the theory has been 
duly renormalized, thereby providing finite SDE inputs, 
such as the dressed gluon propagator and the three-gluon vertex.

The feasibility of the approach hinges on a fundamental symmetry requirement 
to be fulfilled by the kernel appearing in the SDE of the quark--gluon vertex. 
Specifically, this kernel must be common to the SDEs formulated from the 
perspective of either the quark or the antiquark field. 
This crucial criterion, 
in turn, severely restricts the types of truncations that may be consistently 
implemented within the SDE framework.
Importantly, the vertex SDE obtained from the three-loop 3PI effective action 
manifestly satisfies this requirement, thereby guaranteeing the unconditional 
finiteness of the system of dynamical equations derived within this formalism.
In fact, an asymptotic analysis within this framework reveals that, strikingly, 
the renormalization constants associated with the quark--gluon vertex and the 
current quark mass vanish identically as the ultraviolet cutoff $\Lambda_{\srm{UV}}$ 
is taken to infinity.

The robustness of the theoretical framework presented in this work  
has been validated at the numerical level across several key sectors. 

First, the self-consistent solution of the coupled system of SDEs yields a 
phenomenologically sound constituent quark mass of $\mathcal{M}(0) = 350~\text{MeV}$, 
entirely bypassing the need for any artificial enhancements of the gap--equation 
kernel. Moreover, as shown in \fig{A_M_lat}, the solutions for both $A(p^2)$ and 
$\mathcal{M}(p^2)$ display excellent agreement with the most recent lattice data 
over the entire range of momenta.

Second, the resulting solutions, including the form factors $\lambda_i$ of 
the quark--gluon vertex, exhibit exceptional numerical stability, remaining strictly 
invariant under vast variations of the ultraviolet cutoff $\Lambda_{\srm{UV}}$. This 
invariance furnishes compelling evidence that all multi-loop divergences 
have been systematically eliminated by the subtraction procedure.

Third, our computations provide  definitive numerical confirmation of the non-perturbative asymptotic vanishing of the vertex and 
mass renormalization constants, $Z_1 \to 0$ and $Z_m \to 0$, as analytically 
predicted.

Finally, as shown in App.~\ref{sec:fits}, the ultraviolet tails of our full 
numerical solutions -- covering the dressing functions $A(p^2)$ and $M(p^2)$, the 
vertex form factors $\lambda_i(p^2,p^2,p^2)$, and the non-perturbative effective charge 
$\alpha_s(p^2)$ -- match precisely the scaling profiles dictated by standard 
perturbative QCD.

The evident success of the SDEs
obtained from the three--loop 3PI effective action firmly establishes the 
intrinsic self-consistency of this powerful approach, enhancing its capacity 
for broader applications. In fact, in view of this unfolding potential, it 
remains of the utmost importance to determine whether the kernel continues to 
satisfy the quark-antiquark symmetry criterion beyond the present order of the expansion, and, in particular, 
when the effective action is extended to yield two-loop-dressed 
contributions at the level of the vertex SDE.

A natural extension of the present framework is its application to the gauge 
sector of QCD, which here has been 
assumed to be consistently renormalized. 
Within the gauge sector, a technical -- though not conceptual -- complication arises 
from the presence of three distinct vertices: the three-gluon, four-gluon, and 
ghost-gluon vertices, each possessing an associated renormalization constant. 
Crucially, by virtue of Taylor's theorem ~\cite{Taylor:1971ff}, the renormalization constant of the 
ghost-gluon vertex is finite in the Landau gauge, thereby reducing the problem 
to two remaining constants. Implementing the identity subtraction procedure then 
requires employing the coupled SDE system involving the three- and four-gluon 
vertices; this introduces an additional layer of complexity, albeit one that 
remains conceptually transparent. Furthermore, while the  
STIs have played a minor role in the quark sector, they are expected 
to exert a far more prominent influence in the gauge sector. 
 The 
successful completion of this general renormalization program in the near future 
will provide a unified framework for the self-consistent treatment of the 
entire SDE content of QCD.

\section*{Acknowledgments}
\label{sec:acknowledgments}

The work of M.N.F. is supported by the Fundação de Amparo à Pesquisa do Estado do Rio Grande do Sul (FAPERGS) under grant 26/2551-9000097-1, and the INCT-FNA (process 408419/2024-5). J.P. is funded by the Spanish MICINN grants PID2020-113334GB-I00 and PID2023-151418NB-I00, the Generalitat Valenciana grant CIPROM/2022/66, and CEX2023-001292-S by MCIU/AEI.

\appendix

\section{Power counting rules}\label{sec:PCR}

In this Appendix, we present the ultraviolet power-counting rules that govern the 
asymptotic behavior of the non-perturbative diagrams examined in the main text.

We begin by considering the quark propagator. Neglecting subleading logarithmic 
corrections, the functions $A(p^2)$ and $B(p^2)$ exhibit the well-known asymptotic 
behaviors $A(p^2) \sim 1$ and $B(p^2)\sim m$ for $m\neq 0$, whereas 
$B(p^2)\sim \chicond/p^2$ in the chiral limit, where $\chicond$ denotes the chiral 
condensate with mass dimension three. Substituting these behaviors into 
\2eqs{gamma_split_prop}{a_b_def} yields 
\be\label{S2_asympt}
S_1(p) \sim 1/p\,, \qquad  S_2(p) \sim m/p^2 + \chicond/p^4\,.
\ee

For notational simplicity, throughout this Appendix and within \fig{fig:PCR}, 
we indicate exclusively the deep-ultraviolet power-law decay of each quantity. 
Consequently, we omit dimensionless multiplicative constants, logarithmic dressings, 
and explicit tensor structures to suppress the rapid proliferation of algebraic 
indices in the vertices and BS kernel configurations examined below. For example, 
in \1eq{S2_asympt} above, while a mathematically rigorous expression requires 
$S_1(p) \sim 1/\slashed{p}$, it is indicated simply as $1/p$; similarly, $S_2(p)$ 
omits the explicit coefficient $4\pi^2\gamma_m/(3b_0)$ that multiplies the 
condensate factor $\chicond$ [see \1eq{eq:M_OPE_unified}].

\vspace{0.25cm}

We next focus on the quark-gluon vertex, $\g^\mu(q,p_2,-p_1)$.

For the CS component, $\g_1^\mu$, the RG evolution implies simply that $\g_1^\mu(q,p_2,-p_1)\sim 1$, up to logarithms. 

For 
non-exceptional configurations, \ie when all external momenta tend to infinity 
simultaneously, the asymptotic scaling is dictated entirely by dimensional 
analysis and the RG equations. To parametrize such 
configurations, we introduce a common momentum scale $P$ taken to infinity, 
and write $\Gamma^\mu(P\hat{q},P\hat{p}_2, -P\hat{p}_1)$, where $\hat{q}$, 
$\hat{p}_1$, and $\hat{p}_2$ are non-vanishing unit vectors specifying the 
kinematic directions, subject to the momentum conservation condition 
$\hat{q}+\hat{p}_2=\hat{p}_1$.

For the CS component, $\g_1^\mu$, the RG evolution implies simply that $\g_1^\mu(q,p_2,-p_1)\sim 1$, up to logarithms. 

Conversely, since $\g_2^\mu(q,p_2,-p_1)$ vanishes when  the chiral symmetry is exact, it must be proportional to a combination of CSB scales; 
of those available in the 
ultraviolet, the ones with the lowest dimension are $m$ and $\chicond$.
Dimensional 
analysis then dictates the leading asymptotic behavior
\be\label{Gamma_2_asympt}
\Gamma^\mu_2(P\hat{q},P\hat{p}_2, - P\hat{p}_1) \sim m/P + \chicond/P^3 \,.
\ee

However, in our analysis, $\g^\mu$ often appears with either the quark or the antiquark momentum external, and thus kept fixed, while the other two momenta tend to infinity inside the integral. For example, the quark-gluon vertex attached to the antiquark leg in the $\Sigma(p)$ of \1eq{quantum_parts} reads $\g^\mu(p-k,k,-p)$ and has the antiquark momentum fixed, while the gluon and quark momenta tend to infinity with $k$. Had the vertex been attached to the quark leg, it would read $\g^\mu(k-p,p,-k)$, where the quark momentum $p$ is fixed, and the other two tend to infinity. 

In such situations, \1eq{Gamma_2_asympt} does not hold, since $\g_2^\mu$ can also depend on soft CSB scales, such as ${\cal M}(0)$, associated with the soft external (anti)quark momentum. 
In this case, regardless of whether $m = 0$ or not, dimensional analysis implies
\be
\g_2^\mu(p-k,k,-p)\sim \g_2^\mu(k-p,p,-k)\sim 1/k \,, \label{Gamma_2_asympt_k}
\ee
which constitutes the appropriate power counting rule for integrals involving the quark-gluon vertex with an external quark or antiquark leg. 

We also consider the limit where the gluon momentum is kept finite while the other two momenta go to infinity,
a configuration 
relevant for determining the asymptotic behavior of the BS kernel below. In this case, since both quark and antiquark momenta are asymptotic, ${\cal M}(0)$ is not an available CSB scale to saturate the dimensions, such that
\be \label{Gamma_2_asympt_sgluon}
\g_2^\mu(q,k,-q-k)\sim m/k + \chicond/k^3\,,
\ee
reproducing the standard non-exceptional scaling behavior given by \1eq{Gamma_2_asympt}.

We point out that \2eqs{Gamma_2_asympt_k}{Gamma_2_asympt_sgluon} can be justified rigorously through an asymptotic analysis based on Weinberg's theorem~\cite{Weinberg:1959nj,Bjorken:1965zz}, which we do not present here.

Let us now study the BS kernel, $K^{\mu\nu}$. Since it appears in two-loop diagrams, with two integration momenta, say $k$ and $\ell$, as in \fig{fig:PCR}, we need to consider five different kinematic regions, which determine the finiteness or not of a given two loop diagram~\cite{Weinberg:1959nj,Bjorken:1965zz}: ({\itshape i}) $k$ is large, with $\ell$ small; ({\itshape ii}) the opposite case, $\ell$ large with $k$ small;  ({\itshape iii}) the collinear regions, where  $k\sim\ell\sim P\to \infty$, but $k-\ell$ is small, and ({\itshape iv}) $k\sim\ell\sim P\to \infty$ with $k + \ell$ small; and, lastly, ({\itshape v}) both $k$ and $\ell$ large and non-collinear, $k\sim\ell\sim k+\ell\sim k-\ell\sim P\to\infty$.

For the lowest order skeleton diagrams of $K^{\mu\sigma}$, namely the one-particle exchange diagrams $(d_1)$ and $(d_2)$ of \fig{fig:BS_kernel_skeleton}, the asymptotic behavior can be determined from the results for $S$ and $\g^\mu$ given above, together with $\Delta_{\mu\nu}(q)\sim 1/q^2$, and $\g^{\mu\sigma\nu}(p-k,\ell-p,k-\ell)\sim k\,,\ell$, which follow from RG arguments.

For example, consider $K_1^{\mu\sigma}(p-k,\ell-p,k,-\ell)$. For $k\to\infty$ with $\ell$ soft, the non-Abelian diagram $(d_2)$ gives
\be\label{Kernel_asympt_step1}
K_1^{\mu\sigma}(p-k,\ell-p,k,-\ell) \sim \underbrace{\g^{\mu\sigma\nu}(p-k,\ell-p,k-\ell)}_{\sim k}\underbrace{\Delta_{\nu\rho}(k-\ell)}_{\sim 1/k^2}\underbrace{\g_1^\rho(\ell-k,k,-\ell)}_{\sim 1} \sim \frac{1}{k} \,,
\ee
which is easily shown to hold also for the abelian diagram $(d_1)$.
On the other hand, in the collinear region ({\itshape iv}), $k\sim\ell\sim P\to \infty$ with $\ell-k$ small, the gluon propagator $\Delta_{\nu\rho}(\ell-k)\sim1$ since its argument is kept fixed. Consequently, in this limit the non-Abelian diagram, $(d_2)$, falls off slower than the abelian one, and yields
\be\label{Kernel_asympt_step2}
K_1^{\mu\sigma}(p-k,\ell-p,k,-\ell) \sim \underbrace{\g^{\mu\sigma\nu}(p-k,\ell-p,k-\ell)}_{\sim P}\underbrace{\Delta_{\nu\rho}(k-\ell)}_{\sim 1}\underbrace{\g_1^\rho(\ell-k,k,-\ell)}_{\sim 1} \sim P \,,
\ee
\ie grows linearly with $P$. In the opposite collinear region ({\itshape v}), $k\sim\ell\sim P\to \infty$ with $\ell+k$ small, the quark propagator in the abelian, $(d_1)$, becomes constant, yielding a dominant contribution of
\be\label{Kernel_asympt_step3}
K_1^{\mu\sigma}(p-k,\ell-p,k,-\ell) \sim \underbrace{\g_1^{\sigma}(p-k,\ell+k-p,-\ell)}_{\sim 1}\underbrace{S_1(\ell+k-p)}_{\sim 1}\underbrace{\g_1^\mu(\ell-p,k,p-\ell-k)}_{\sim 1} \sim 1 \,.
\ee

A similar analysis may be applied to all one-particle exchange contributions to $K_{1,2}^{\mu\nu}$ in \fig{fig:BS_kernel_skeleton}. Then, under our assumption that the asymptotic behavior of a function is determined by its lowest-order nonvanishing contribution, we obtain the power counting rules for $K^{\mu\sigma}$ given in \fig{fig:PCR}. 

Finally, although we derived the above power counting rules by considering only the one-particle exchange diagrams of $K^{\mu\sigma}$, we have explicitly checked using Weinberg's theorem that the one-loop skeleton diagrams $(d_{3,4,5})$ in \fig{fig:BS_kernel_skeleton} possess the same asymptotics as the lowest-order ones, 
in accordance with  
assumption~\ref{cond2} in Sec.~\ref{sec:renSDEs}.

Note that, to arrive at this result, we also use that, at lowest order, 
$\g^{abcd}_{\alpha\mu\nu\rho}(q,r,p,t)\sim 1$.

\section{Integrals with powers of logarithms: subtractive renormalization }\label{sec:logint}

In this Appendix we review certain elementary facts about 
logarithmically divergent 
integrals and their subtractive renormalization,
mainly for the purpose of fixing the basic ideas employed
in the main body of the article.

After the implementation of 
the MR at the level of the various diagrams, 
one ends up with expressions
that are variants of the basic 
integral $\int dx/x = \ln x$,
which, in the presence of a hard ultraviolet cutoff
$\LambdaUV$, diverges logarithmically, \ie as $\ln \LambdaUV^2$. 

Let us first consider the standard 
one-loop integral 
\be
I(p^2) = \int \frac{d^4 k}{k^2 (k+p)^2} \,, 
\label{theI}
\ee
which may be easily computed 
by switching to the hyperspherical
coordinates of
\1eq{ang_msr}, 
yielding 
\be
I(p^2)
= \pi^2 \left[1+ \ln \left(\frac{\LambdaUV^2}{p^2}\right)\right] \,.
\label{angI}
\ee
Implementing subtractive renormalization at the level of $I(p^2)$ amounts to defining the (once) subtracted quantity
\be
I_{\s R}(p^2,\mu^2) = I(p^2) - I(\mu^2)   \,.
\label{Iren}
\ee
$I_{\s R}(p^2,\mu^2)$ is convergent as 
$\LambdaUV^2 \to \infty$, because 
the $\ln \Lambda^2$ 
in \1eq{angI}
cancels out when forming the 
difference of \1eq{Iren}. 

Equivalently, 
one may consider directly the 
difference of the two integrals,
combining the integrands 
under the same integral sign,
\bea
I_{\s R}(p^2,\mu^2) &=& 
\int \frac{d^4 k}{k^2 (k+p)^2}-
\int \frac{d^4 k}{k^2 (k+\mu)^2}
\nonumber\\
&=& \underbrace{\int d^4 k \,\frac{ \,
2k\cdot(p-\mu) + (p^2-\mu^2)
}{k^2 (k+p)^2 (k+\mu)^2} }_{\rm convergent} \,,
\label{Ifin}
\eea
which is convergent by naive power counting. 

Note that in the second procedure (subtraction before integration), no  
cutoff-dependent expressions are  generated 
at intermediate steps. In that sense, while a proper regularization is implicit, 
validating the algebraic manipulations, its concrete nature (\eg dimensional regularization or hard cutoff) 
remains unspecified. The  
manifestly finite expression of $I_{\s R}(p^2,\mu^2)$ in  \1eq{Ifin}
may then be 
computed following any  procedure of choice; of course, 
in practice, the finite integrals are almost always evaluated numerically. 

In the actual calculations, 
the basic integrals of the type given in  \1eq{theI} are  modified by
the presence of powers of logarithms,
originating from the anomalous dimensions of the various 
correlation functions composing
the kernels. 
The basic observation regarding such integrals is the following: if, in the 
absence of the logarithms, the integral is no more than logarithmically divergent, a single 
subtraction makes it
finite, {\it regardless} of the power of the 
accompanying logarithms.

In order to illustrate this key point in some detail, 
note that in the presence of powers of logarithms in the integrand, the original integral becomes 

\begin{equation}\label{int_n_minus_1}
\int \frac{dx}{x \ln^\gamma \!x} = 
\begin{dcases}
\frac{1}{(1-\gamma) \ln^{\gamma-1} x} \,, & \gamma \neq 1\,,\\[1ex]
\ln(\ln x) \,, & \gamma = 1\,.
\end{dcases}
\end{equation}

Evidently, the case $\gamma=0$ corresponds to original $\int dx/x = \ln x$.
We next introduce into the above integral a parameter $a$, which plays the role of an external momentum in a
Feynman diagram. Then,
focusing on the upper limit of the integration, we have
\begin{equation}
f(a,\LambdaUV^2) =\int^{\LambdaUV^2} \frac{dx}{(x+a)
\ln^\gamma \!z} \sim
\begin{dcases}
\ln^{1-\gamma}\! \LambdaUV^2\,, & \gamma > 1 \quad (\text{convergent}) \,,\\[1.5ex]
\ln(\ln \LambdaUV^2) \,,       & \gamma = 1 \quad (\text{divergent}) \,, \\[1.5ex]
\ln^{1-\gamma}\! \LambdaUV^2
\,, & \gamma < 1\quad (\text{divergent}) \,.
\end{dcases}
\label{cases}
\end{equation}

Since the 
upper limit of integration is independent of the 
parameter $a$, it is clear that the 
subtraction of the function at a different value, say 
$b$, yields a finite answer, regardless 
of the value of $\gamma$: 
$f_{\!\s R}(a,b) = f(a,\LambdaUV^2) - f(b,\LambdaUV^2)$ is finite
for any of the three cases listed in 
\1eq{cases}.

As before, the same 
result is reached by 
applying the subtraction directly at the level of the integrals and combining the integrands, without 
explicit reference to 
the r.h.s. of \1eq{cases}, namely \footnote{The convergence 
follows from the 
elementary fact that a positive power 
of $x$, no matter how small, 
eventually overtakes the 
logarithm, namely, for $\epsilon > 0$, 
$\lim\limits_{x \to \infty} x^{-\epsilon} \ln x = 0$. }

\be
f_{\!\s R}(a,b) =
(b-a) \underbrace{\int^{\infty} \frac{dx}{(x+a)(x+b)
\ln^\gamma \!x}}_
{\rm convergent \,\,\forall \,\gamma} \,.
\ee

Returning to the basic integral of \1eq{theI}, we consider the case where a logarithm, associated with an anomalous dimension, has been supplied, namely
\be 
{\tilde I}(p^2) = \int \frac{d^4 k}{k^2 \ln^{\gamma} \!\left(\frac{k^2}{\Lambda^2}\right)(k+p)^2} \,.
\label{Iandim}
\ee

The corresponding subtracted 
quantity ${\tilde I}_{\s R}(p^2,\mu^2)$ is obtained as in \1eq{Ifin}, yielding 
\be
{\tilde I}_{\s R}(p^2,\mu^2) = 
\underbrace{\int d^4 k \,\frac{ \,
2k\cdot(p-\mu) + (p^2-\mu^2)
}{k^2 \ln^{\gamma} \!\left(\frac{k^2}{\Lambda^2}\right)(k+p)^2 (k+\mu)^2} }_{\rm convergent \,\,\forall \,\gamma}
\label{tildeIconv} \,.
\ee

To complete this discussion, it is straightforward to determine the residual cutoff dependence of the above integrals for large but finite $\LambdaUV^2$. Since we are interested in the large $k$ behavior of the integrands, we drop the $p$ and $\mu$ in the denominators of \1eq{tildeIconv} for the remaining analysis to obtain
\be
{\tilde I}_{\s R}(p^2,\mu^2) \sim
\int^{\LambdaUV^2} d^4 k \,\frac{ \,
2k\cdot(p-\mu) + (p^2-\mu^2)
}{k^6 \ln^{\gamma} \!\left(\frac{k^2}{\Lambda^2}\right)}
\label{tildeIconv2} \,.
\ee
Passing to Euclidean space and using spherical coordinates, the $k\cdot(p-\mu)$ term vanishes by rotational invariance, leaving
\be
{\tilde I}_{\s R}(p^2,\mu^2) \sim
(p^2-\mu^2)\int^{\LambdaUV^2} dy \,\frac{1}{y^2 \ln^{\gamma} \!\left(\frac{y}{\Lambda^2}\right)}\sim \left[ \lim_{\LambdaUV\to\infty} {\tilde I}_{\s R}(p^2,\mu^2)\right] + \frac{\mu^2-p^2}{\LambdaUV^2\ln^\gamma(\LambdaUV^2/\Lambda^2)}
\label{typical} \,,
\ee
where we set $y = k^2$ and used \1eq{upper_gamma}. Hence,  up to logarithms,
the cutoff dependence of ${\tilde I}_{\s R}(p^2,\mu^2)$ is proportional to $1/\LambdaUV^2$.


\section{Ultraviolet behavior of the 
two-loop dressed diagrams}\label{sec:fin}

In this appendix, we complete the proof of renormalizability of the quark sector SDEs by demonstrating that the diagrams $(\bar{d}_5)$ of \fig{fig:dSigma_trick3} and $(\bar{b}_3)$ of \fig{fig:trick_step3} are either finite or made finite by a single subtraction, as required by \2eqs{A_eq}{B_eq}. 

Under the assumption \ref{cond2} of 
Sec.~\ref{sec:renSDEs}, the BS kernel decays in the ultraviolet at least as fast as its lowest-order perturbative form, up to logarithms. Hence, it suffices for the demonstration to consider the one-particle exchange diagrams $(d_1)$ and $(d_2)$ in the skeleton expansion of $K^{ab}_{\srm{BS},\mu\sigma}$ in \fig{fig:BS_kernel_skeleton}. Moreover, since all dressed Green's functions appearing in the diagrams are already renormalized, \ie they contain no further divergence, 
they fall off in the ultraviolet as dictated by perturbation theory,
in accordance with 
assumption \ref{cond2}. 
Consequently, 
our task boils down to the analysis of dressed two-loop diagrams, which can be accomplished as in perturbation theory, namely  
by invoking Weinberg's theorem~\cite{Weinberg:1959nj} and performing direct power counting of subdiagrams.

To this end, we introduce the following definitions and diagrammatic rules, adapted from Ch.~19 of \cite{Bjorken:1965zz}, listed as ($D_i$) below :
\begin{enumerate}
[label=({\itshape D}\textsubscript{\arabic*\,})]
\item\label{w1} For the purposes of the convergence analysis, we define a subdiagram $S$ of a diagram $d$ as any closed and connected subset of the internal lines and vertices of $d$.

\item\label{w2} 
In our diagrammatic notation, a given subdiagram is identified by coloring its constituent propagators blue. 
Since we isolate the asymptotic behavior of the integrand as its internal loop momenta approach infinity, the integration momenta 
circulating through the blue 
propagators and entering the vertices connected to them are scaled
toward the ultraviolet limit. Conversely, the momenta carried by black lines are soft,  
\ie are held fixed.

\item\label{w3} Let $G_i(p_1,\ldots,p_n,{\hat k}_1 P, \ldots, {\hat k}_m P)$ be a generic Green's function appearing in a subdiagram, where $p_j$ and $k_i \coloneqq {\hat k}_i P$ are soft and hard momenta, respectively, and the ${\hat k}_i$ represent unit vectors. We assume that, when $P\to \infty$, the $G_i$ is bounded by
\be 
|G_i(p_1,\ldots,p_n,{\hat k}_1 P, \ldots, {\hat k}_m P)| \leq C_i P^{\alpha_i}\ln^{\beta_i} P \,, \label{def_alpha_beta}
\ee
for some constants $C_i$, $\alpha_i$ and $\beta_i$, with $C_i,\,\beta_i\geq 0$, while $\alpha_i$ can be negative. This assumption follows from \ref{cond2}, after allowing for logarithmic corrections. 

The powers $\alpha_i$ of the various quantities relevant for the present analysis can be deduced from the asymptotic behaviors derived in App.~\ref{sec:PCR} and collected in \fig{fig:PCR}. When determining the values 
of the $\alpha_i$, note that they generally depend on the specific kinematic configuration and on the presence of a non-vanishing current quark mass. 
For example, consider 
the CSB component 
$\Gamma_2^\mu(q,p_2,-p_1)$ 
of the quark-gluon vertex,
shown in \fig{fig:PCR}. If the quark momentum, $p_2$, is soft, while $q\sim p_1 \sim P$ tend to infinity, $\Gamma_2^\mu(q,p_2,-p_1)\sim 1/P$,   corresponding to $\alpha = -1$. On the other hand, if the gluon momentum, $q$, is soft while $p_1\sim p_2\sim P\to \infty$, then the same vertex 
decays as 
$\Gamma_2^\mu(q,p_2,-p_1)\sim 1/P^3$ (\ie $\alpha = -3$) in the chiral limit, whereas it drops as $\Gamma_2^\mu(q,p_2,-p_1)\sim 1/P$ (\ie $\alpha = -1$) for $m\neq 0$.

\item\label{w4} The degree of divergence, $\omega(S)$, of a subdiagram containing closed loops is given by
\be 
\omega(S) \coloneqq 4L(S) + \sum_{j\in S} \alpha_j \,, \label{deg_div}
\ee
where $L(S)$ is the number of closed loops, and the $\alpha_j$ are the powers of momenta bounding the asymptotic behavior of the Green's functions $G_j$ entering the subdiagram, as defined in \ref{w3}.

\item\label{w5} Since we deal with renormalized equations which, in some cases, are subtracted at $p^2 = \mu^2$, we must evaluate the impact of such subtractions on the superficial degree of divergence of the corresponding subdiagrams. 
The important point to note is that
a subtraction does not globally suppress the 
superficial degree of divergence, $\omega(S)$, of every constituent subdiagram. Rather, 
a subtraction executed with respect to an external momentum $p$ reduces 
the degree of divergence of a subdiagram $S$ by exactly one unit, 
\ie
$\omega_{\srm{sub}}(S) = \omega(S) - 1$, provided the momentum routing can be 
chosen such that $p$ flows exclusively through lines internal to $S$ or through 
the external legs of the full diagram $d$.
In particular, the superficial degree of divergence of the full diagram, $d$, is reduced by a subtraction, since the only lines external to $d$ are its external legs.
\end{enumerate}

With the above terminology, Weinberg's theorem implies that a (possibly subtracted) diagram $d$ is finite if $\omega_{\rm sub}(S) < 0$ for every subdiagram $S$ of $d$.

\begin{figure}[h!]
\includegraphics[width=1\textwidth]{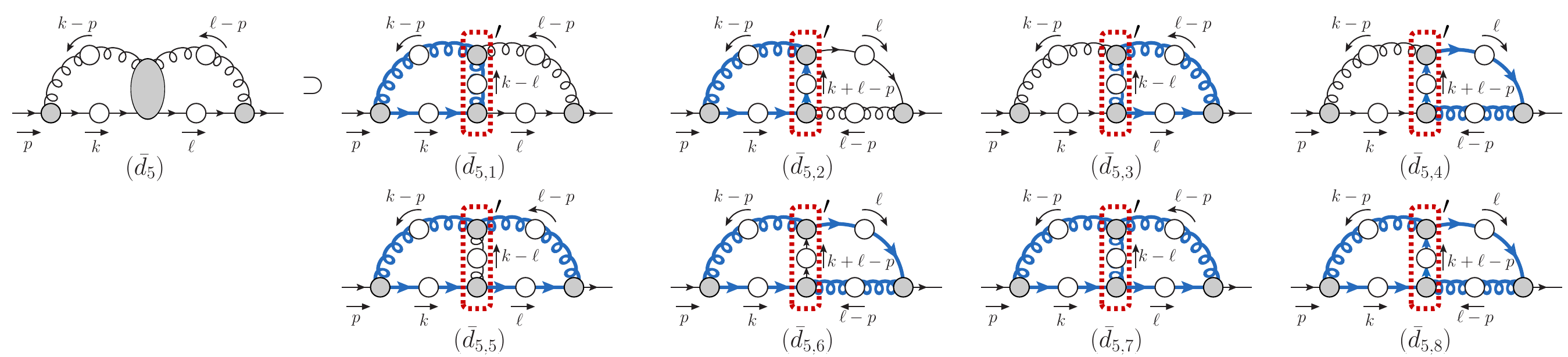}
\caption{Decomposition of $(\bar{d}_5)$ of \fig{fig:dSigma_trick3} into subdiagrams containing asymptotically large momenta, whose propagators are colored blue. Black propagators carry soft momenta.}
\label{d5_subdiags}
\end{figure}

Consider now diagram $(\bar{d}_5)$ of \fig{fig:dSigma_trick3}, with integration momenta $k$ and $\ell$,  and the momentum routing shown in \fig{d5_subdiags}. In the same figure, we show its eight subdiagrams, which correspond to the following kinematic regions of the 8-dimensional $k,\ell$ space:
\begin{enumerate}[label=({\itshape \roman*})]
\item $k\sim P\to\infty$, with $\ell$ soft [diagrams $(\bar{d}_{5,1})$ and $(\bar{d}_{5,2})$];
\item $\ell\sim P\to\infty$, with $k$ soft [$(\bar{d}_{5,3})$ and $(\bar{d}_{5,4})$];
\item $k,\ell,k+\ell\sim P\to\infty$, with $k-\ell$ soft, \ie the momentum flowing through the $t$ channel of the BS kernel is soft, corresponding to $(\bar{d}_{5,5})$;
\item $k,\ell,k-\ell\sim P\to\infty$, with $k+\ell$ soft, \ie the momentum flowing through the $u$ channel of the BS kernel is soft, corresponding to $(\bar{d}_{5,6})$;
\item $k,\ell,k-\ell,k+\ell\sim P\to\infty$, \ie all of the internal momenta tend to infinity together, corresponding to subdiagrams $(\bar{d}_{5,7})$ and $(\bar{d}_{5,8})$.
\end{enumerate}

\begin{table}[!t]
    \centering
    \setlength{\tabcolsep}{10pt} 
    \resizebox{\textwidth}{!}{%
    \begin{tabular}{lcccccccc}
    \toprule\toprule
        Subdiagram&
        $(\bar{d}_{5,1})$ &
        $(\bar{d}_{5,2})$ & $(\bar{d}_{5,3})$ & $(\bar{d}_{5,4})$ & $(\bar{d}_{5,5})$ & $(\bar{d}_{5,6})$ & $(\bar{d}_{5,7})$ & $(\bar{d}_{5,8})$\\
        \midrule
        $\omega(S)$ & -1 & -1 & -1 & -1 & -2 & -3 & 0 & 0 \\\hline
        $\omega_{\rm sub}(S)$ & -1 & -1 & -1 & - 1 & -3 & -4 & -1 & -1\\
    \bottomrule\bottomrule
    \end{tabular}
    }
    \caption{Degrees of divergence, $\omega(S)$, of the eight subdiagrams of $(\bar{d}_5)$ shown in \fig{d5_subdiags}. The last row shows the effect of the subtraction at $p^2 = \mu^2$ in \1eq{A_eq_ren}. Since $\omega_{\rm sub}(S)<0$ for every subdiagram, the subtracted $(\bar{d}_5)$ is finite.}
    \label{tab:deg_d5}
\end{table}

The degrees of divergence, $\omega(S)$, for $S = ({\bar d}_{5,i})$ can be computed straightforwardly from the power counting rules in \fig{fig:PCR}.

For example, consider the subdiagram $(d_{5,1})$ of \fig{d5_subdiags}. Schematically, it reads
\begin{align} 
({\bar d}_{5,1}) \sim&\, \underbrace{\int_k}_{\sim P^4} \underbrace{\Gamma^\alpha(\ell-k,k,-\ell)}_{\sim 1} \underbrace{S(k)}_{1/P} \underbrace{\g^\beta(k-p,p,-k)}_{\sim 1}\underbrace{\Delta_{\beta\rho}(k-p)}_{\sim 1/P^2} \underbrace{\Delta_{\alpha\sigma}(k-\ell)}_{1/P^2}\nonumber\\
&\,\times\underbrace{\frac{\partial}{\partial p^\mu}\Gamma^{\rho\sigma\nu}(p-k,k-\ell,\ell-p)}_{\sim 1} \,, \label{d51_powers}
\end{align}
where we omit everything that does not depend on the hard momentum, $k\sim P$ (for this reason, \1eq{d51_powers} has unsaturated Lorentz indices, $\mu$ and $\nu$). The powers of $P$ in the underbraces are obtained from \fig{fig:PCR}; note that $\Gamma^\mu\sim \Gamma_1^\mu$, \ie the quark-gluon vertex is dominated by its CS part and, similarly, $S(k) \sim S_1(k)$. Then, note that the derivative with respect to $p^\mu$ reduces by a unit the power of the momentum of the quantity on which it acts. In the present case, the three-gluon vertex, $\Gamma^{\rho\sigma\nu}\sim P$, becomes $\sim 1$ as the result of the differentiation.

Combining the powers of $P$ 
contained in 
the individual Green's functions and the integral measure in \1eq{d51_powers}, we obtain $\omega = -1$, and thus $(d_{5,1})$ is finite.
Note that since the external momentum $p$ necessarily has to flow to some adjacent internal line of the full diagram, the degree of divergence 
of $(d_{5,1})$ does not get reduced 
as a result of 
the subtraction at $p^2 = \mu^2$, so that $\omega_{\rm sub} = \omega = -1$. 

The degrees of divergence of the remaining diagrams can be computed similarly and are collected in Table~\ref{tab:deg_d5}, where the last row displays the degrees of divergence $\omega_{\rm sub}(S)$ obtained after the subtraction at $p^2 = \mu^2$ dictated by \1eq{A_eq_ren}. As it turns out, only $(\bar{d}_{5,7})$ and $(\bar{d}_{5,8})$ have $\omega(S) = 0$, \ie are logarithmically divergent. However, according to rule \ref{w5}, the subtraction at $p^2 = \mu^2$ 
reduces the 
degree of divergence of these diagrams, yielding $\omega_{\rm sub} = -1$. Hence, the renormalized diagram $(\bar{d}_{5})$ is finite.

A similar analysis can be performed for the graph $(\bar{b}_3)$ of \fig{fig:trick_step3}.

\begin{figure}[h!]
\includegraphics[width=1\textwidth]{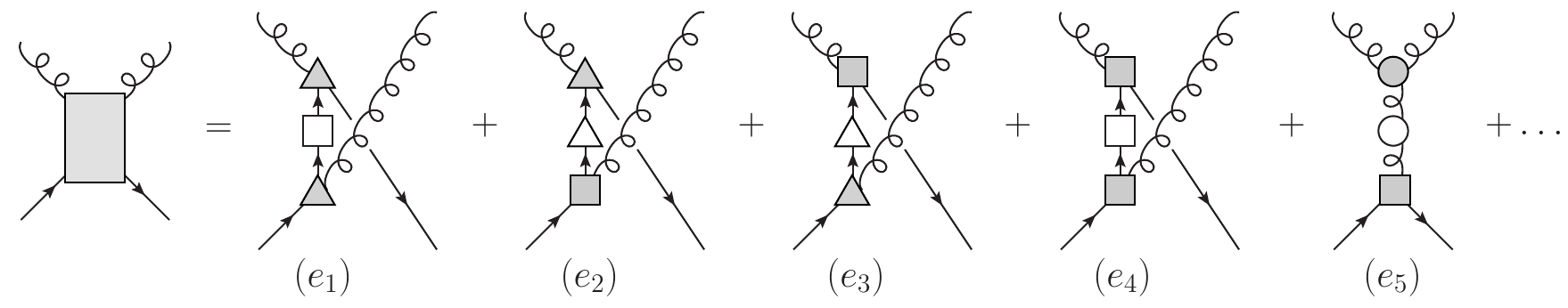}
\caption{Skeleton expansion of the CSB part of the BS kernel, $K_\srm{BS}$. For simplicity, we will consider only diagrams $(e_1)$ and $(e_5)$. The remaining diagrams fall off at least as fast as these in any kinematic configuration. }
\label{K2_ope}
\end{figure}

\begin{figure}[h!]
\includegraphics[width=1\textwidth]{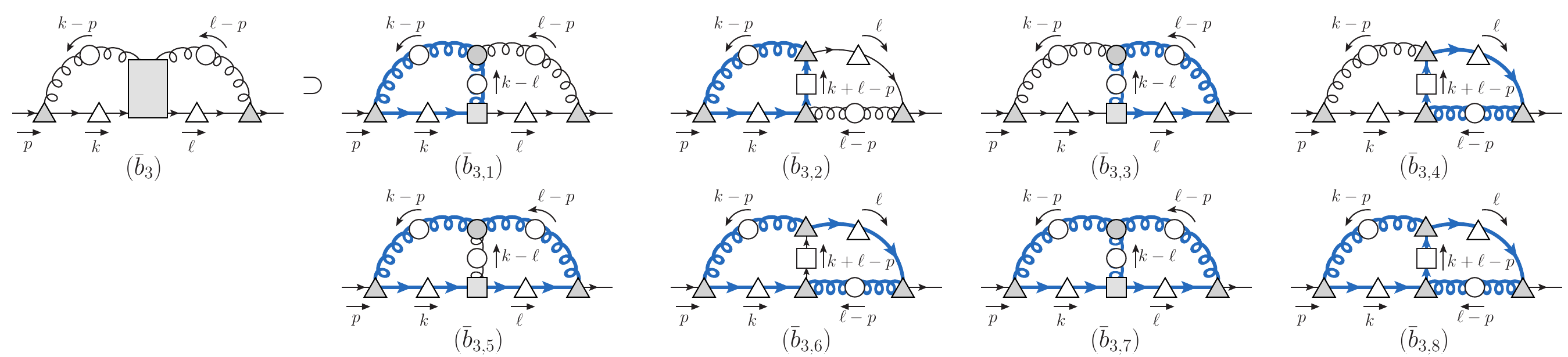}
\caption{Decomposition of $(\bar{b}_3)$ of \fig{fig:trick_step3} into subdiagrams containing asymptotically large momenta.}
\label{b3_subdiags}
\end{figure}

We begin by decomposing the one-particle exchange kernel into CS and CSB parts, as shown in \fig{K2_ope}. Using the power counting rules in \fig{fig:PCR}, it is straightforward to show that the momentum powers of $(e_{2,3,4})$ in \fig{K2_ope} are equal to or less than those of $(e_1)$, in any kinematic configuration. Hence, it suffices to consider only diagrams $(e_1)$ and $(e_5)$, which give rise to  the representative set of subdiagrams of $({\bar b}_3)$ shown in \fig{b3_subdiags}.

Then, the degrees of divergence of the subdiagrams in \fig{b3_subdiags} can be computed using the power counting rules of \fig{fig:PCR}. Importantly, since the momentum powers of the CSB functions depend on the current mass, the degrees of divergence must be calculated separately for the chiral limit and for $m\neq 0$.

The results are collected in Table~\ref{tab:deg_b3}. In particular, in the chiral limit, we find that every subdiagram is finite. On the other hand, for $m\neq 0$, $({\bar b}_{3,7})$ and $({\bar b}_{3,8})$ are logarithmically divergent. However, in this case \1eq{B_eq_ren} contains a subtraction at $p^2 = \mu^2$, which reduces the degree of divergence of these subdiagrams according to rule \ref{w5}.

\begin{table}[!t]
    \centering
    \setlength{\tabcolsep}{10pt} 
    \resizebox{\textwidth}{!}{
    \begin{tabular}{lccccccccc} 
    \toprule\toprule
        & Subdiagram
        &$(\bar{b}_{3,1})$ &
        $(\bar{b}_{3,2})$ & $(\bar{b}_{3,3})$ & $(\bar{b}_{3,4})$ & $(\bar{b}_{3,5})$ & $(\bar{b}_{3,6})$ & $(\bar{b}_{3,7})$ & $(\bar{b}_{3,8})$\\
        \midrule
        $m = 0$ & \multicolumn{1}{|c}{$\omega_{\rm sub}(S) = \omega(S)$} & -1 & -3 & -1 & -3 & -4 & -2 & -2 & -2 \\
        \hhline{----------} 
        \multirow{2}{*}{$m\neq 0$} & \multicolumn{1}{|c}{$\omega(S)$} & -1 & -1 & -1 & -1 & -2 & -2 & 0 & 0 \\
        \hhline{~|---------}
        & \multicolumn{1}{|c}{$\omega_{\rm sub}(S)$} & -1 & -1 & -1 & - 1 & -3 & -3 & -1 & -1\\
    \bottomrule\bottomrule
    \end{tabular}
    }
    \caption{Degrees of divergence, $\omega(S)$, of the eight subdiagrams of $(\bar{b}_3)$ in \fig{b3_subdiags}. Since \1eq{B_eq_ren} implies a subtraction at $p^2 = \mu^2$ only for $m\neq 0$, in the chiral limit we set $\omega_{\rm sub}(S) = \omega(S)$. Since $\omega_{\rm sub}(S)<0$ for every subdiagram, $(\bar{b}_3)$ is finite.}
    \label{tab:deg_b3}
\end{table}

We end this discussion with two concluding remarks.

First, according to Weinberg's theorem, if the powers of momenta [$\alpha_i$ in \1eq{def_alpha_beta}] are sufficiently negative to ensure the finiteness of a given diagram, the associated powers of logarithms ($\beta_i$) 
do not alter the 
global convergence of the integral.
Hence, even a suboptimal truncation that fails to reproduce the exact anomalous dimensions for the relevant Green's functions would still yield finite $(\bar{b}_3)$ and $(\bar{d}_5)$, provided the powers of momenta are correctly accounted for.

Second, Weinberg's theorem provides a \emph{sufficient} condition for the finiteness of a diagram. Under special circumstances, a diagram can be finite even if naive power counting leads to $\omega=0$. This can happen, for instance, if the powers of logarithms ($\beta_i$) are sufficiently negative [see the one-loop example of \1eq{cases}], or if the terms with the highest degree of divergence cancel for some reason, as happens with diagram ${\bar d}_1$ in the Landau gauge [see Sec.~\ref{d1_fin}].

\section{Renormalization group invariance}\label{sec:RG}

Beyond ensuring the finiteness of renormalized quantities, multiplicative 
renormalization dictates specific transformation rules for the Green's functions 
under changes of the renormalization scale $\mu$. In this Appendix, we examine 
the transformations of the main quantities considered in this work, demonstrating 
that the quark-sector SDEs derived from the three-loop 3PI effective action 
display precisely the expected evolution under RG transformations. This discussion 
is particularly crucial for our framework, since we employ external ingredients 
for the gauge sector rather than determining them self--consistently from their 
own equations. Specifically, when handling the three-gluon vertex form factor 
$\Ls$ [see \1eq{planar}], a systematic scheme conversion is required to maintain 
complete RG consistency.

Combining the multiplicative renormalization relations of \1eq{renconst} with 
the renormalization-scheme prescriptions of \1eq{MOM_cond} uniquely determines 
the values of the renormalization constants $Z_A(\mu^2)$, $Z_2(\mu^2)$, and 
$Z_1(\mu^2)$ in terms of the unrenormalized Green's functions:
\begin{equation} 
Z_A(\mu^2) = \mu^2 \Delta(\mu^2) \,, \qquad Z_2(\mu^2) = \frac{1}{A(\mu^2)} \,, \qquad Z_1(\mu^2) = \frac{1}{\lambda_1(\mu^2,\mu^2,\mu^2)}\,. 
\label{Zs_mu}
\end{equation}
Similarly, the mass renormalization constant is fixed by \2eqs{renconst}{MOM_cond}, 
while $Z_g(\mu^2)$ is obtained by combining \1eq{eq:sti_renorm} with the values 
of the remaining renormalization constants in \1eq{Zs_mu}. This yields:
\begin{equation} 
Z_g(\mu^2) = \frac{A^2(\mu^2)}{\mu^2\Delta(\mu^2)\lambda_1^2(\mu^2,\mu^2,\mu^2)} \,, \qquad Z_m(\mu^2) = \frac{m}{{\cal M}(\mu^2)} \,, 
\label{Zgm_mu}
\end{equation}
where we have utilized the fact that, by virtue of our renormalization prescriptions, 
\mbox{$m_{\srm{R}}(\mu^2) = B_{\srm{R}}(\mu^2,\mu^2) = {\cal M}(\mu^2)$} since 
$A_{\srm{R}}(\mu^2,\mu^2) = 1$. Here, the explicit dependence of the renormalized 
Green's functions on the renormalization point is displayed as the last 
argument; because the constituent mass function ${\cal M}(p^2)$ is itself an 
RGI quantity, it depends exclusively on the momentum scale.

Consequently, substituting these relations back into \1eq{renconst} allows the 
renormalized quantities to be expressed directly as ratios of their unrenormalized 
counterparts:
\begin{align} 
\Delta_{\srm{R}}(q^2,\mu^2) &= \frac{\Delta(q^2)}{\mu^2 \Delta(\mu^2)} \,, \qquad & A_{\srm{R}}(p^2,\mu^2) &= \frac{A(p^2)}{A(\mu^2)} \,, \label{RG_step_1}\\
 B_{\srm{R}}(p^2,\mu^2) &= \frac{B(p^2)}{A(\mu^2)} \,, \qquad &
\lambda_i^{\srm{R}}(q^2,p_2^2,p_1^2,\mu^2) &= \frac{\lambda_i(q^2,p_2^2,p_1^2)}{\lambda_1(\mu^2,\mu^2,\mu^2)} \,, \nonumber\\
m_{\srm{R}}(\mu^2) &= {\cal M}(\mu^2) \,, \qquad & g^2_{\srm{R}}(\mu^2) &= \frac{\mu^2 \Delta(\mu^2)\lambda_1^2(\mu^2,\mu^2,\mu^2)}{A^2(\mu^2)}g^2 \,. \nonumber
\end{align}
Evaluating these relations at the symmetric point $q^2 = p^2 = p_1^2 = p_2^2 = \nu^2$ 
and comparing the output with \1eq{Zs_mu} dictates the explicit RG evolution of 
the renormalization constants, yielding
\begin{align}
Z_A(\nu^2) &= \nu^2\Delta_{\srm{R}}(\nu^2,\mu^2)Z_A(\mu^2) \,, \qquad & Z_2(\nu^2) &= \frac{Z_2(\mu^2)}{A_{\srm{R}}(\nu^2,\mu^2)} \,, \label{RG_Zs} \\
Z_1(\nu^2) &= \frac{Z_1(\mu^2)}{\lambda_1^{\srm{R}}(\nu^2,\nu^2,\nu^2,\mu^2)} \,, \qquad & Z_m(\nu^2) &= \frac{{\cal M}(\mu^2)}{{\cal M}(\nu^2)}Z_m(\mu^2) \,. \nonumber
\end{align}

The transformation rules for the renormalized quantities under a change of the 
renormalization scale from $\mu$ to $\nu$ follow directly by comparing the ratios 
in \1eq{RG_step_1} written at both points,
to find
\begin{align} 
\Delta_{\s R}(q^2,\nu^2) =&\, \frac{\Delta_{\s R}(q^2,\mu^2)}{\nu^2 \Delta_{\s R}(\nu^2,\mu^2) } \,, \qquad &\, A_{\s R}(p^2,\nu^2) =&\, \frac{A_{\s R}(p^2,\mu^2)}{A_{\s R}(\nu^2,\mu^2)} \,, \label{RG}\\
B_{\s R}(p^2,\nu^2) =&\, \frac{B_{\s R}(p^2,\mu^2)}{A_{\s R}(\nu^2,\mu^2)} \,, \qquad &\, \lambda_i^{\!\s R}(q^2,p_2^2,p_1^2,\nu^2) =&\, \frac{\lambda_i^{\!\s R}(q^2,p_2^2,p_1^2,\mu^2)}{\lambda_1^{\!\s R}(\nu^2,\nu^2,\nu^2,\mu^2)} \,, \nonumber\\
m_{\s R}(\nu^2) =&\,{\cal M}(\nu^2) \,, \qquad &\, g^2_{\s R}(\nu^2) =&\, \frac{\nu^2 \Delta_{\s R}(\nu^2,\mu^2)[\lambda_1^{\!\s R}(\nu^2,\nu^2,\nu^2,\mu^2)]^2}{A^2_{\s R}(\nu^2,\mu^2)}g^2_{\s R}(\mu^2) \,,
\nonumber
\end{align}
which exclusively involves renormalized quantities. Hence, once the renormalized 
functions are established at a chosen reference scale, \1eq{RG} allows their 
evolution to any other scale.

The SDE for the quark-gluon vertex shown in \fig{fig:vertex_trunc}, derived 
from the three-loop 3PI effective action, introduces the three-gluon vertex. 
Importantly, the classical form factor $\Ls^{\srm{R}}(q^2,\mu^2)$ [see \1eq{planar}] 
is not explicitly constrained at $q^2 = \mu^2$ by the renormalization prescriptions 
of \1eq{MOM_cond}. Instead, to determine the gauge--sector renormalization 
constant $Z_3(\mu^2)$, we must enforce the uniqueness of the coupling ~\cite{Celmaster:1979km}
as dictated by the STIs. Specifically, 
employing \1eq{eq:sti_renorm} in conjunction with \1eq{Zs_mu}, we obtain
\be 
Z_3(\mu^2) = \frac{\mu^2\Delta(\mu^2)A(\mu^2)}{\lambda_1(\mu^2,\mu^2,\mu^2)} \,, 
\label{Z3_mu}
\ee
which explicitly mixes the gauge and quark sectors. From this relation, it 
follows that the renormalized form factor evolves according to
\be
\Ls^{\srm{R}}(q^2,\mu^2) = \frac{\mu^2\Delta(\mu^2)A(\mu^2)\Ls(q^2)}{\lambda_1(\mu^2,\mu^2,\mu^2)} \,. 
\label{Ls_mu}
\ee

In principle, \1eq{Ls_mu} could be used to determine $\Ls^{\!\s R}(q^2,\mu^2)$ and its associated RG evolution if the SDE of the three-gluon vertex were coupled to the system and consistently renormalized. However, in practice, we treat $\Ls$ as an externally determined input, obtained from the lattice study of~\cite{Aguilar:2019uob}. 
In that work, the vertex is renormalized within the 
asymmetric MOM scheme, denoted by the superscript ``asym''. The defining 
renormalization condition of this scheme is $\Ls^{\srm{asym}}(\mu^2,\mu^2) = 1$, 
which dictates that the relations collapse to
\be 
Z_3^\srm{asym}(\mu^2) = \frac{1}{\Ls(\mu^2)} \,, \qquad \Longrightarrow \qquad \Ls^\srm{asym}(q^2,\mu^2) = \frac{\Ls(q^2)}{\Ls(\mu^2)} \,, \label{Lasym_mu}
\ee
where the quantity $\Ls$ appearing without a superscript is strictly unrenormalized.

To maintain complete RG consistency and preserve the uniqueness of the coupling 
while utilizing an external input for $\Ls$, an explicit conversion between the 
different renormalization schemes must be carried out. This is achieved via a 
finite, renormalization point-dependent rescaling of $\Ls$. Specifically,  setting
\begin{equation} 
\Ls(q^2,\mu^2) = \zconv(\mu^2)\Ls^\srm{asym}(q^2,\mu^2) \,, 
\label{Ls_conv}
\end{equation}
the conversion factor $\zconv(\mu^2)$ is uniquely determined by eliminating the 
unrenormalized function $\Ls(q^2)$ between \2eqs{Ls_mu}{Lasym_mu}, to obtain
\begin{equation} 
\zconv(\mu^2) = \frac{\mu^2\Delta(\mu^2)A(\mu^2)\Ls(\mu^2)}{\lambda_1(\mu^2,\mu^2,\mu^2)} \,. 
\label{zconvdef}
\end{equation}

The RG evolution of $\Ls^\srm{asym}(q^2,\mu^2)$ follows directly from comparing 
\1eq{Lasym_mu} evaluated at the two distinct scales $\mu$ and $\nu$,
\be 
\Ls^\srm{asym}(q^2,\nu^2) = \frac{\Ls^\srm{asym}(q^2,\mu^2)}{\Ls^\srm{asym}(\nu^2,\mu^2)} \,. \label{RG_Lasym}
\ee
Substituting the above result in \1eq{Ls_conv} with $\mu\to \nu$, furnishes 
\be 
\Ls(q^2,\nu^2) = \zconv(\nu^2)\frac{\Ls^\srm{asym}(q^2,\mu^2)}{\Ls^\srm{asym}(\nu^2,\mu^2)} \,. \label{RG_Ls}
\ee

Ultimately, the RG evolution of the conversion factor $\zconv(\mu^2)$ is 
determined by evaluating the ratio $\zconv(\nu^2)/\zconv(\mu^2)$ via 
\3eqs{zconvdef}{RG_step_1}{RG_Lasym}, which gives 
\be 
\zconv(\nu^2) = \frac{\nu^2\Delta_{\s R}(\nu^2,\mu^2) A_{\s R}(\nu^2,\mu^2)\Ls^\srm{asym}(\nu^2,\mu^2)}{\lambda_1^{\!\s R}(\nu^2,\nu^2,\nu^2,\mu^2)}\zconv(\mu^2) \,. \label{RG_zconv}
\ee
To complete the procedure, the conversion factor $\zconv(\mu^2)$ must be evaluated 
at a single chosen reference scale $\mu$, allowing its evolution to any 
arbitrary scale $\nu$ through \1eq{RG_zconv}. Provided this reference point is 
chosen sufficiently large, the calculation simplifies to evaluating \1eq{zconvdef} 
using unrenormalized one--loop perturbative asymptotics. Following this  
procedure in App.~\ref{sec:pertrel}, we establish the reference value 
$\zconv(\mu^2) = 1.025$ at the reference scale $\mu = \mu_{\srm{SDE}} \coloneqq 10~\text{GeV}$.

In summary, our procedure consists of the following steps ($s_i$):
\begin{enumerate}[label=({\itshape s}\textsubscript{\arabic*\,})]
\item\label{s1} 
Two external elements are employed as inputs: ($\it i$) the perturbative value $\zconv(\mu_{\srm{SDE}}^2) = 1.025$, and ($\it ii$) the parameterized fits provided in \2eqs{gluon_fit}{Ls_fit}, which describe the raw lattice data of~\cite{Zafeiropoulos:2019flq,Aguilar:2019uob} for $\Delta_{\srm{R}}(q^2,\mu_{\srm{SDE}}^2)$ and $\Ls^\srm{asym}(q^2,\mu_{\srm{SDE}}^2)$. Given that these fits automatically satisfy \2eqs{RG}{RG_Lasym}, the lattice datasets -- originally renormalized at $\mu_{\star} = 4.3~\text{GeV}$ -- can be evolved to the reference scale of interest by evaluating \2eqs{gluon_fit}{Ls_fit} directly at $\mu = \mu_{\srm{SDE}}$.

\item\label{S2} 
Utilizing these established gauge-sector inputs, the coupled SDE 
system is solved at the renormalization scale $\mu = \mu_{\srm{SDE}}$ to yield the 
quark-sector dressing functions $A_{\srm{R}}(q^2,\mu_{\srm{SDE}}^2)$, 
$B_{\srm{R}}(q^2,\mu_{\srm{SDE}}^2)$, and the vertex form factors 
$\lambda_i^{\srm{R}}(q^2,p_2^2,p_1^2,\mu_{\srm{SDE}}^2)$.

\item\label{S3} 
The resulting non-perturbative solutions are subsequently evolved 
to any arbitrary renormalization scale by applying the transformation group 
relations in Eqs.~\eqref{RG}, \eqref{RG_Lasym}, and \eqref{RG_Ls}.

\end{enumerate}

It is now straightforward to demonstrate that the three-loop 3PI truncation scales correctly under RG evolution. Consider the vertex SDE of \fig{fig:vertex_trunc} renormalized at $\nu$, which we write schemmatically as
\begin{align}
\Gamma_\mu^{\!\s R}(\nu^2) =&\, Z_1(\nu^2) \Gamma_\mu^0 + g^2_{\s R}(\nu^2)\int \left[\Gamma_\mu^{\!\s R}(\nu^2)\right]^3 S^2_{\s R}(\nu^2) \Delta_{\s R}(\nu^2)  \nonumber\\
&\, + g^2_{\s R}(\nu^2)\int \left[\Gamma_\mu^{\!\s R}(\nu^2)\right]^2S_{\s R}(\nu^2) \Delta_{\s R}^2 (\nu^2) \zconv(\nu^2)\Ls^\srm{asym}(\nu^2) \,,
\end{align}
where we already used \1eq{Ls_conv} to write the equation in terms of $\Ls^\srm{asym}$. In the expressions above, we omit all momenta and ordering of Dirac structures, indicating only the renormalization point and the power with which each function appears.

Evidently, $\Gamma_\mu^{\!\s R}$ scales as the $\lambda_i^{\!\s R}$, whereas $S_{\s R}$ scales as $A^{-1}_{\s R}$. Hence, using Eq.~\eqref{RG_Zs}, \eqref{RG}, \eqref{RG_Lasym}, and \eqref{RG_zconv} to substitute quantities renormalized at $\mu$ for those renormalized at $\nu$
(including $Z_1$ and the coupling), 
we obtain
\begin{align}
\Gamma_\mu^{\!\s R}(\nu^2) =&\, \frac{1}{\lambda_1^{\s R}(\nu^2,\nu^2,\nu^2,\mu^2)}\left[ Z_1(\mu^2) \Gamma_\mu^0 + g^2_{\s R}(\mu^2)\int \left[\Gamma_\mu^{\!\s R}(\mu^2)\right]^3 S^2_{\s R}(\mu^2) \Delta_{\s R}(\mu^2) \right. \nonumber\\
&\, \left. + g^2_{\s R}(\mu^2)\int \left[\Gamma_\mu^{\!\s R}(\mu^2)\right]^2S_{\s R}(\mu^2) \Delta_{\s R}^2 (\mu^2) \zconv(\mu^2)\Ls^\srm{asym}(\mu^2)  \right] \nonumber\\
=&\,  \frac{\Gamma_\mu^{\!\s R}(\mu^2)}{\lambda_1^{\s R}(\nu^2,\nu^2,\nu^2,\mu^2)}\,,
\end{align}
which is the correct RG evolution of $\Gamma_\mu^{\!\s R}$,   
in accordance with \1eq{RG}. 

Following an identical procedure, it is straightforward to show that the gap equation also scales correctly; in this case, one also needs to use the RG evolution of $Z_2$, $Z_m$, and the current mass in \2eqs{RG_Zs}{RG}.

\section{Input fits}\label{sec:fits}

To fit the lattice data of~\cite{Zafeiropoulos:2019flq,Aguilar:2019uob} for the $N_f = 2 + 1$ gluon propagator, $\Delta(q^2)$, and the soft-gluon form factors, $\Ls(q^2)$, of the three-gluon vertex, we use physically motivated functional forms, constructed as minor modifications of those used for $\Delta(q^2)$ in~\cite{Ferreira:2025tzo}. Specifically,
\be
\Delta(q^2) = \frac{1}{q^2}\frac{J(\mu^2,\gamma_A)}{J(q^2,\gamma_A)} \,, \label{gluon_fit}
\ee
and
\be 
\Ls(q^2) = \zconv(\mu^2)\Ls^\srm{asym}(q^2) \,, \qquad \Ls^\srm{asym}(q^2) = \frac{J(q^2,\gamma_3)}{J(\mu^2,\gamma_3)} \,, \label{Ls_fit}
\ee
where $\Ls^\srm{asym}(q^2)$ is the soft-gluon form factor renormalized in the asymmetric MOM scheme used in the lattice study of~\cite{Aguilar:2019uob}, and $\zconv(\mu^2)$ is a scheme conversion factor [see App.~\ref{sec:RG}], calculated perturbatively in App.~\ref{sec:pertrel}. The function $J(q^2,\gamma)$ common in the above parametrizations is given by
\be 
J(q^2,\gamma) \coloneqq \left[ \eta(q^2)+ \ln\left( \eta(q^2) + \frac{q^2}{\Lambda_\srm{MOM}^2} \right) \right]^{\gamma/b_0} + \frac{\frac{z_\srm{sat}}{q^2}  -  z_\srm{mid} - z_\srm{gh} \ln\left(1 + \frac{1}{c_- q^2}\right)}{(1 + c_+ q^2)^2} \,,
\ee
where
\be 
\eta(q^2) := \frac{\kappa}{(1 + c_\srm{uv}q^2)^2 } \,.
\ee

The best-fit values of the various parameters in \2eqs{gluon_fit}{Ls_fit} are given in Table~\ref{tab:inputs}. Note that although we write \2eqs{gluon_fit}{Ls_fit} with the same function $J$ for both $\Delta(q^2)$ and $\Ls(q^2)$, the values of the parameters are different in each case.

\begin{table}[!t]
    \centering
    \setlength{\tabcolsep}{10pt} 
    \resizebox{\textwidth}{!}{%
    \begin{tabular}{lccccccc}
    \toprule\toprule
        &
        $z_\srm{sat}$ &
        $z_\srm{mid}$ &
        $z_\srm{gh}$ &
        $\kappa$ &
        $c_-~[\textrm{GeV}^{-2}]$ &
        $c_+~[\textrm{GeV}^{-2}]$ & $c_\srm{uv}~[\textrm{GeV}^{-2}]$\\
        \midrule
        $\Delta(q^2)$ & $0.294$ & $2.59$ & $0.0806$ & $7.49$ & $5.53$ & $0.126$ & $0.132$ \\\hline
        $\Ls(q^2)$ & $0$ & $0.355$ & $0.0969$ & $0.859$ & $5.53$ & $0.197$ & $0.0162$ \\
    \bottomrule\bottomrule
    \end{tabular}
    }
    \caption{Best-fit parameters 
    used in the fit of \2eqs{gluon_fit}{Ls_fit} for the gluon propagator, $\Delta(q^2)$, and the soft-gluon form factor, $\Ls(q^2)$, of the three-gluon vertex. In addition to the above, we use $\zconv(\mu^2) = 1.025$, computed in App.~\ref{sec:pertrel}, and $\Lambda_\srm{MOM} = 1.19$~GeV. }
    \label{tab:inputs}
\end{table}

\begin{figure}[h!]
\includegraphics[width=0.475\textwidth]{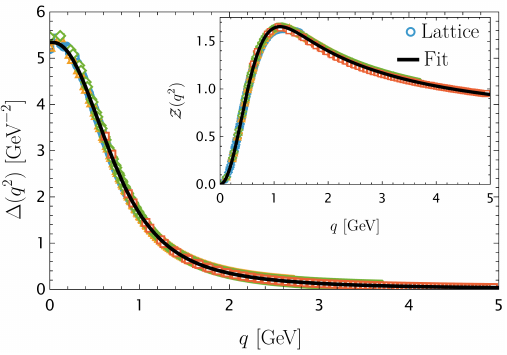}\hfil\includegraphics[width=0.475\textwidth]{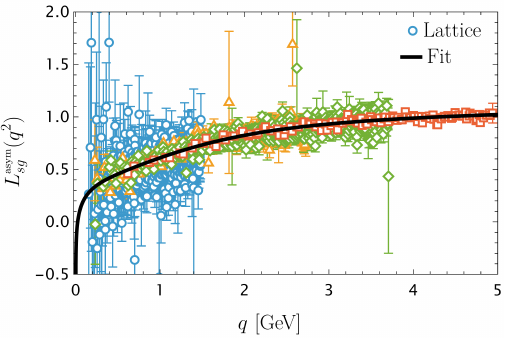}
\caption{Lattice results (points) from~\cite{Zafeiropoulos:2019flq,Aguilar:2019uob} for the gluon propagator, $\Delta(q^2)$, (left) and the soft-gluon form factor, $\Ls^{\srm{asym}}(q^2)$, of the three-gluon vertex (right) for $N_f = 2+1$ dynamical fermions. The black continuous lines show the corresponding fits, given by \2eqs{gluon_fit}{Ls_fit}, while the inset in the left panel shows the gluon dressing function, ${\cal Z}(q^2)$. }
\label{input_fits}
\end{figure}

The resulting fits (black continuous curves) are compared to the lattice data (points) of~\cite{Zafeiropoulos:2019flq,Aguilar:2019uob} in \fig{input_fits}.

It is straightforward to show that the fits in \2eqs{gluon_fit}{Ls_fit} display, by construction, various physical features of the gluon propagator and the three-gluon vertex. In particular, ({\itshape i})~the infrared saturation of $\Delta(q^2)$ at the origin, which manifests the dynamical gluon mass gap~\cite{Schwinger:1962tp,Cornwall:1981zr,Aguilar:2011xe,Ferreira:2025anh,Comitini:2026wmz}, is encoded in a nonzero $z_\srm{sat}$, while the $z_\srm{sat} = 0$ in $\Ls(q^2)$ ensures that the latter is pole free; ({\itshape ii})~the logarithmic divergences of $d\Delta(q^2)/dq^2$ and $\Ls(q^2)$ as $q\to 0$~\cite{Athenodorou:2016oyh,Duarte:2016ieu,Boucaud:2017obn,Sternbeck:2017ntv,Aguilar:2019uob,Aguilar:2021lke,Pinto-Gomez:2024mrk}, resulting from the massless ghost loops present in their SDEs~\cite{Aguilar:2013vaa}, are captured by the logarithm multiplying the $z_\srm{gh}$; ({\itshape iii})~expanding \2eqs{gluon_fit}{Ls_fit} for $q^2,\mu^2\to \infty$, where $\zconv(\mu^2)\to1$, yields the one loop resummed asymptotic behaviors of \1eq{A_Delta_Lsg_asympt}; lastly, ({\itshape iv})~\2eqs{gluon_fit}{Ls_fit} satisfy the RG relations of \2eqs{RG}{RG_Lasym} when the renormalization point is changed.

\section{Perturbative results}\label{sec:pertrel}

In this appendix, we collect perturbative results used in our analysis and show that the ultraviolet tails of the SDE solution obtained from the 3PI effective action at three loops reproduce the correct asymptotic behavior.

We only consider light quarks and expand all results to first order around $m = 0$. Consequently, quantities that depend on the current mass at order $m^2$ or higher appear independent of $m$ in the expressions below. This approximation considerably simplifies the expressions and remains accurate in the regime $p,\mu\gg m$ where we employ them.

\subsection{One--loop determination of \texorpdfstring{$\zconv(\mu^2)$}{zconv}}

We begin with the determination of the conversion factor, $\zconv(\mu^2)$, defined in \2eqs{Ls_conv}{zconvdef}, which relates the values of the soft-gluon form factor $\Ls(q^2)$ in our renormalization scheme to the asymmetric MOM scheme employed in the lattice study of~\cite{Aguilar:2019uob}.

To that end, we require only well-known one-loop results for the unrenormalized $A(q^2)$, $\Delta(q^2)$, $\Ls(q^2)$ and $\lambda_1(q^2,q^2,q^2)$ in Landau gauge~\cite{Pascual:1984zb,Davydychev:1996pb,Davydychev:2000rt}, namely 
\begin{align} 
A^{(1)}(p^2) =&\, 1 \,, \nonumber\\
{\cal Z}^{(1)}(p^2) =&\, 1 + \frac{\alpha_s}{144\pi}\left\lbrace (78 C_A - 48 N_f T_R )\left[\frac{1}{\tilde{\epsilon}} - \ln\left(\frac{p^2}{\nu^2}\right)\right] + 97 C_A - 80 N_f T_R  \right\rbrace \,, \nonumber\\
\Ls^{(1)}(p^2) =&\, 1 + \frac{\alpha_s}{288\pi}\left\lbrace 6(17C_A - 16 N_f T_R )\left[-\frac{1}{\tilde{\epsilon}} + \ln\left(\frac{p^2}{\nu^2}\right) \right] - 11 C_A + 64 N_f T_R \right\rbrace \,, \nonumber\\
\lambda_1^{(1)}(p^2,p^2,p^2) =&\, 1 + \frac{\alpha_s}{96\pi}\left\lbrace 18 C_A\left[ \frac{1}{\tilde{\epsilon}} - \ln\left(\frac{p^2}{\nu^2}\right)\right] + (13 C_A - 8 C_F )( 6 - I ) \right\rbrace \,, \label{AZL_unren}
\end{align}
where we recall that ${\cal Z}(q^2) = q^2\Delta(q^2)$ is the gluon dressing function, $d = 4 - 2 \epsilon$ is the number of space-time dimensions,  $1/\tilde{\epsilon} \coloneqq 1/\epsilon - \gamma_\srm{E} + \ln(4\pi)$, $\gamma_\srm{E}$ is the Euler-Mascheroni constant,  and $\nu$ denotes the 't Hooft mass. The constant $I$ is characteristic of triangle diagrams in the totally symmetric point and is given by~\cite{Celmaster:1979km}
\be 
I \coloneqq \frac{1}{3}\left[ \psi_1(1/3) - \psi_1(2/3) \right] \approx 2.34391\,,
\ee
where $\psi_1(z)$ is the trigamma function. Note that the results in~\cite{Pascual:1984zb,Davydychev:1996pb,Davydychev:2000rt} are reported for the complete vertices, $\g_{\alpha\mu\nu}$ and $\g_\mu$; these results were projected transversely and converted to our bases [see \2eqs{qg_basis}{planar}] to obtain the $\lambda_1$ and $\Ls$ in \1eq{AZL_unren}.  
    
Then, employing the unrenormalized results of \1eq{AZL_unren} in \1eq{zconvdef},  and expanding to first order in $\alpha_s$, we obtain 
\be 
\zconv(\mu^2) = 1 + \frac{\alpha_s(\mu^2)}{ 96 \pi }\left[ C_A( 13 I - 17 ) + 8C_F(6-I) - 32 N_f T_R \right] \,. \label{zconv_1loop}
\ee
For the setup used in our SDE analysis, $\alpha_s(\mu^2) = 0.24$ at $\mu = 10$~GeV and $N_f = 3$ (see, Subsec.~\ref{subsec:setup});
for these values, \1eq{zconv_1loop} yields 
$\zconv(\mu^2) = 1.025$.

\subsection{RG-improved one-loop quark-gluon vertex}

Next, to compare with the 
SDE results,
we derive RG-improved one-loop expressions for the form factors 
$\lambda_i(p^2,p^2,p^2)$ of the quark-gluon vertex in the totally symmetric configuration.

To begin, the general result of~\cite{Davydychev:2000rt}
is first recast in the basis of 
\1eq{MOM_cond}, and subsequently 
specialized from general kinematics 
to the totally symmetric point. Renormalizing according to \1eq{MOM_cond} furnishes
\begin{align}
\lambda_{1,\s{R}}^{(1)}(p^2,p^2,p^2) =&\, 1 - \frac{3\alpha_s(\mu^2) C_A}{16\pi}\ln\left(\frac{p^2}{\mu^2}\right) \,, \nonumber \\
\lambda_{i,\s{R}}^{(1)}(p^2,p^2,p^2) =&\, p^{-n_i} C_i \alpha_s(\mu^2) \,, \text{ for } i = 5,\,6,\, 7\,, \nonumber\\
\lambda_{i,\s{R}}^{(1)}(p^2,p^2,p^2) =&\, p^{-n_i} C_i \alpha_s(\mu^2)m(\mu^2) \,, \text{ for } i = 2,\,3,\,4,\, 8\,, \label{lambda_i_1loop}
\end{align}
where $n_8 = 4$ and $n_i = 2$ for $i=2,\ldots,7$, and the $C_i$ are given by
\begin{align}
C_2 = &\, \frac{1}{96 \pi}\left[ C_A(2I-3) - 24 C_F I \right] \,,  \quad &C_4 = &\,  \frac{1}{48 \pi}\left[ - 15 C_A I + 4 C_F ( 2 I - 3 ) \right] \,, \nonumber\\
C_5 =&\, \frac{1}{96\pi}\left( 11 C_A - 8 C_F \right)I \,,  \quad &C_6 = &\,  \frac{1}{96 \pi}\left[ C_A( 8 - 3 I) + 8 C_F ( I - 2 ) \right] \,, \nonumber\\
C_7 =&\, \frac{1}{48\pi}\left( 11 C_A - 8 C_F \right)I \,,  \quad &C_8 = &\,  \frac{1}{48 \pi}\left[ C_A(4 I - 3) + 8 C_F ( 1 - I ) \right] \,, \label{Ci}
\end{align}
while $C_3 = 0$ as a consequence of charge conjugation symmetry~\cite{Aguilar:2024ciu}.

Since the SDE solutions incorporate an infinite resummation of diagrams, a direct comparison with the one-loop results is insufficient. In particular, the SDE solution for $\lambda_1$ displays the RG-resummed behavior of \1eq{lambda_asympt}, as shown in Subsec.~\ref{subsec:asympt_lambda_1}, which the pure one-loop result of \1eq{lambda_i_1loop} 
fails to capture. This discrepancy is readily remedied through an RG improvement of \1eq{lambda_i_1loop}.

The general solution of the Callan-Symanzik equation for the quark-gluon vertex yields for the form factors $\lambda_i$~\cite{Collins:1984xc,Pascual:1984zb}
\be 
\lambda_i(p^2,p^2,p^2,\mu^2;\alpha_s(\mu^2),m(\mu^2)) = R(p^2,\mu^2)\lambda_i(p^2,p^2,p^2,p^2;\alpha_s(p^2),m(p^2)) \,, \label{RG_imp}
\ee
where we have written explicitly the dependence of $\lambda_i$ on the renormalization point $\mu$ and the running parameters  $\alpha_s(p^2)$ and $m(p^2)$, while
\be 
R(p^2,\mu^2) := \exp{\left[ -\int_{\alpha_s(\mu^2)}^{\alpha_s(p^2)} d\alpha_s\frac{\gamma_1(\alpha_s)}{\beta(\alpha_s)}\right] } \approx \left[ \frac{\alpha_s(\mu^2)}{\alpha_s(p^2)} \right]^{\gamma_1/b_0} \,, \label{R_fac}
\ee
with $\beta(\alpha_s)$ and $\gamma_1(\alpha_s)$ denoting the full $\beta$ function and quark-gluon anomalous dimension; the approximate form of $R$ in \1eq{R_fac} is obtained by retaining only the coefficients $b_0$ and $\gamma_1$ in \1eq{beta_gammaa_def}. In words, the RG-improved form factors $\lambda_i$ are obtained at leading-logarithm accuracy by substituting $\mu^2\to p^2$, which also entails $\alpha_s(\mu^2)\to \alpha_s(p^2)$ and $m(\mu^2)\to m(p^2)$, and multiplying the results by the anomalous dimension factor $R(p^2,\mu^2)$ of \1eq{R_fac}.

To maintain quantitative consistency with our determination of $\Lambda_\srm{MOM}$ in item \ref{inp1} of Sec.~\ref{subsec:setup}, we employ for $\alpha_s$ in \2eqs{RG_imp}{R_fac} the two--loop expression of \1eq{alpha_2loop}. This substitution constitutes a partial next-to-leading-logarithm improvement\footnote{A full next-to-leading-logarithm calculation would also require incorporating the $\alpha_s^2$ corrections to the $\lambda_i$ and to the anomalous dimension entering in $R(p^2,\mu^2)$,  a refinement we do not pursue 
here.}, while still reproducing the pure one-loop asymptotic behavior at large momenta. 

Applying the above procedure to the $\lambda_{i,\s{R}}^{(1)}$ of \1eq{lambda_i_1loop}, we obtain the final RG-improved expressions, denoted by $\lambda_{i,\s{RG}}$, namely, 
\begin{subequations}\label{lambda_i_RG}
\begin{align}
\lambda_{1,\s{RG}}(p^2,p^2,p^2) =&\, \left[ \frac{\alpha_s^{(2)}(\mu^2)}{\alpha_s^{(2)}(p^2)} \right]^{\gamma_1/b_0} \,, \label{lambda_1_RG} \\
\lambda_{i,\s{RG}}(p^2,p^2,p^2) =&\, p^{-n_i} C_i \alpha_s^{(2)}(p^2)\left[ \frac{\alpha_s^{(2)}(\mu^2)}{\alpha_s^{(2)}(p^2)} \right]^{\gamma_1/b_0} \,, \text{ for } i = 5,\,6,\, 7\,, \label{lambda_CS_RG} \\
\lambda_{i,\s{RG}}(p^2,p^2,p^2) =&\, p^{-n_i} C_i \hat{m}\ln^{\gamma_m/b_0}\left(\frac{p^2}{\Lambda_{\srm{MOM}}^2}\right) \alpha_s^{(2)}(p^2)\left[ \frac{\alpha_s^{(2)}(\mu^2)}{\alpha_s^{(2)}(p^2)} \right]^{\gamma_1/b_0} \,, \text{ for } i = 2,\,3,\,4,\, 8\,, \label{lambda_CSB_RG}
\end{align}
\end{subequations}
where $\hat{m}$ is defined in \1eq{mhat_def}. Note that for $\lambda_1$ the above expression reduces to \1eq{lambda_asympt} at large $p^2$ and $\mu^2$.

Using these results, one can readily verify the power-counting rules shown in 
\fig{fig:PCR}, at least for $m \neq 0$, when all momenta tend to infinity 
simultaneously. For example, $\lambda_4$ and $\lambda_8$ in 
\2eqs{lambda_i_1loop}{lambda_i_RG} decay as $1/p^2$ and $1/p^4$, respectively. 
Since the corresponding tensors $\tau_4$ and $\tau_8$ in \1eq{Taus} scale as 
$p$ and $p^3$, respectively, both terms impart the same asymptotic behavior 
to the CSB component, namely $\g_2^\mu \sim 1/p$, in agreement with~\fig{fig:PCR}.

\subsection{Comparison with SDE results}

Next, we perform a quantitative analysis of the ultraviolet tails of the SDE solution and compare them with the perturbative results reported above. Throughout this analysis, we use the values of $\Lambda_\srm{MOM} = 1.19$~GeV and $m(\mu_\srm{SDE}^2) = 7.4$~MeV determined in \ref{inp7} of Subsec.~\ref{subsec:setup}, with $\mu_\srm{SDE} = 10$~GeV. Inserting these values into \1eq{mhat_def} also yields \mbox{$\hat{m} = 13.8$~MeV}. Exceptionally in this subsection, we show the results renormalized at $\mu = \mu_\srm{SDE}$, so that the expressions above can be used directly, without further RG evolution.

We begin by examining the ultraviolet behavior of the constituent mass function, 
${\cal M}(p^2)$, which we compare with the asymptotic expression given in 
\1eq{eq:M_OPE_unified}. 
This comparison requires the value of the RGI chiral condensate, $\chicond$, which can be extracted by fitting \1eq{eq:M_OPE_unified} to the chiral-limit SDE solution for ${\cal M}(p^2)$ in the ultraviolet region, $p\in(10,100)$~GeV. We obtain $\chicond=-(280\text{ MeV})^3$, which is compatible with existing lattice, phenomenological, and SDE determinations~\cite{Williams:2006vva,FlavourLatticeAveragingGroupFLAG:2021npn,Gao:2021wun,Kneur:2020bph}, thus providing an additional indication of the quantitative reliability of our truncation~\footnote{Note that most results in the literature are quoted in the $\overline{\mathrm{MS}}$ scheme at $2 \text{ GeV}$, whereas our result is the RGI chiral condensate $\chicond$, extracted using a one-loop ultraviolet expression. A precise comparison would require higher-order corrections and renormalization-scheme conversion, which 
we do not address in the present work.}. 

\begin{figure}[h!]
\includegraphics[width=0.46\textwidth]{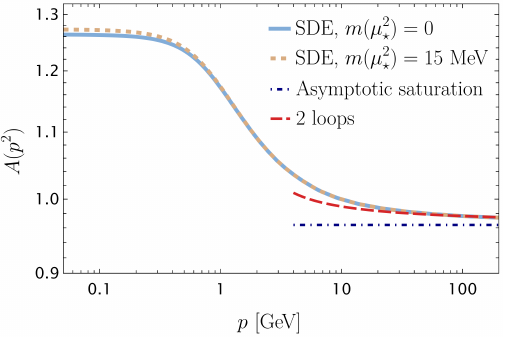}\hfil\includegraphics[width=0.475\textwidth]{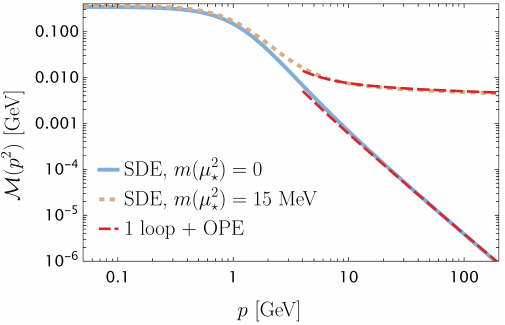}
\caption{Left panel: SDE solution for $A(p^2)$ compared to its two--loop asymptotic behavior of \1eq{A_2loops}. Right panel: constituent mass function ${\cal M}(p^2)$ compared to the asymptotic form in \1eq{eq:M_OPE_unified}, which combines leading perturbative and operator-product-expansion contributions~\cite{Lane:1974he,Politzer:1976tv}. In both panels, red dot-dashed lines denote the asymptotic expression, whereas SDE results are shown as blue solid for the chiral limit, and yellow dashed for $m \neq 0$. }
\label{M_A_vs_pert}
\end{figure}

The comparison is displayed in the right panel of \fig{M_A_vs_pert}, where the SDE results in the chiral limit (blue solid) and with a non-vanishing current quark mass (yellow dashed) are plotted against the corresponding asymptotic expression (red dot-dashed). In both cases, the numerical solutions approach the predicted asymptotic form of \1eq{eq:M_OPE_unified}. Moreover, the same value of the chiral condensate provides an accurate description of the mass function in the presence of a current quark mass, 
indicating that the leading non-perturbative contribution associated with the condensate is consistently incorporated in both cases.

We next turn to the 
vector dressing function 
$A(p^2)$. Since its one-loop anomalous dimension vanishes in the Landau gauge, its leading logarithmic evolution is governed by the two-loop contribution. Accordingly, we compare the SDE results with the two-loop resummed expression~\cite{Gracey:2011vw},
\be 
A(p^2) = A(\mu_{\rm{as}}^2)\left[ 1 + \frac{\gamma_{2}^{(2)}}{b_0^2\ln(p^2/\Lambda_\srm{MOM})} \right] \,, \qquad \gamma_{2}^{(2)} = C_F( 25 C_A - 6 C_F - 8 T_R N_f )/8 \,, \label{A_2loops}
\ee
where $\mu_{\rm{as}}\to\infty$ is an asymptotically large renormalization scale. Importantly, the vanishing of the one--loop anomalous dimension in this gauge implies that the two-loop quark field anomalous dimension, $\gamma_{2}^{(2)}$, is the same for all MOM schemes (see \eg \cite{Gracey:2011vw}). We can therefore use the result of~\cite{Gracey:2011vw} directly, without requiring a scheme conversion.

The corresponding comparison is shown in the left panel of \fig{M_A_vs_pert}. The asymptotic saturation value, $A(\mu_{\rm{as}}^2) = 0.964$, is determined by fitting \1eq{A_2loops} to the SDE data. Clearly, the SDE solution correctly reproduces the leading nonvanishing perturbative correction.

\begin{figure}[h!]
\includegraphics[width=0.475\textwidth]{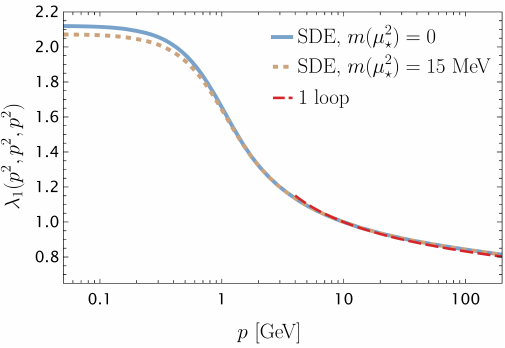}\hfil\includegraphics[width=0.475\textwidth]{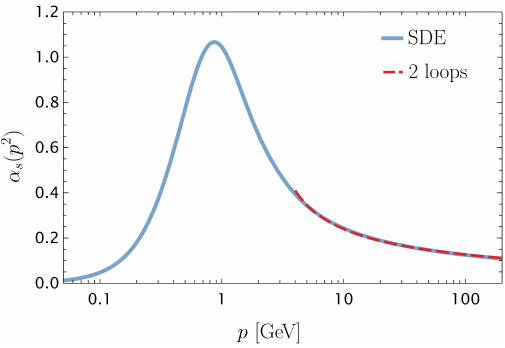}
\caption{Left panel: SDE solution for $\lambda_1(p^2,p^2,p^2)$ compared to its RG improved one--loop expression of \1eq{lambda_1_RG} (red-dashed). Right panel: Non-perturbative running coupling of \1eq{full-running-coupling}, defined from the quark-gluon vertex at the symmetric point, compared to the two--loop running coupling of \1eq{alpha_2loop} (red-dashed). The SDE results are shown as blue-solid for the chiral limit, and yellow-dashed for $m \neq 0$.}
\label{lambda_1_vs_pert}
\end{figure}

We now consider the ultraviolet behavior of the quark-gluon vertex, beginning with its leading form factor, $\lambda_1(p^2,p^2,p^2)$, evaluated at the symmetric point. In the left panel of \fig{lambda_1_vs_pert}, we compare the SDE solution with the RG-improved one-loop expression of \1eq{lambda_1_RG}. The agreement shows that the vertex dressing recovers the expected perturbative behavior at large momenta, corroborating our asymptotic analysis of Sec.~\ref{subsec:asympt_lambda_1}.

In our renormalization scheme, \1eq{MOM_cond}, the evolution of the gauge coupling, $g(p^2)$, is determined precisely by $\lambda_1(p^2,p^2,p^2)$, together with the quark and gluon dressing functions, according to \1eq{RG}. Expressed in terms of $\alpha_s(p^2) = g^2(p^2)/(4\pi)$, the full running coupling is recast as 
\be 
\alpha_s(p^2) = \alpha_s(\mu_\srm{SDE}^2)\lambda_1^2(p^2,p^2,p^2){\cal Z}(p^2) A^{-2}(p^2) \,. \label{full-running-coupling}
\ee
Since the value of $\alpha_s$ is fixed in the chiral limit [see item \ref{inp7} of Subsec.~\ref{subsec:setup}], the above expression must be evaluated using the corresponding chiral-limit solutions for  $\lambda_1(p^2,p^2,p^2)$ and $A(p^2)$. Setting  $\alpha_s(\mu_\srm{SDE}^2) = 0.24$, we obtain the blue curve in the right panel of \fig{lambda_1_vs_pert}.

\begin{figure}[h!]
\includegraphics[width=0.475\textwidth]{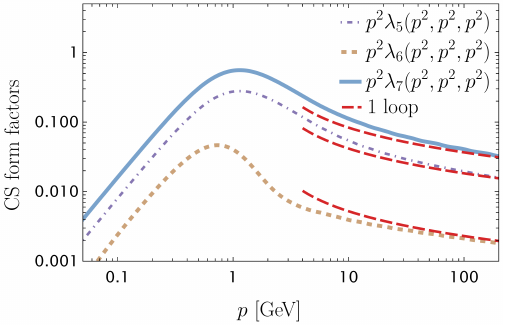}\hfil\includegraphics[width=0.475\textwidth]{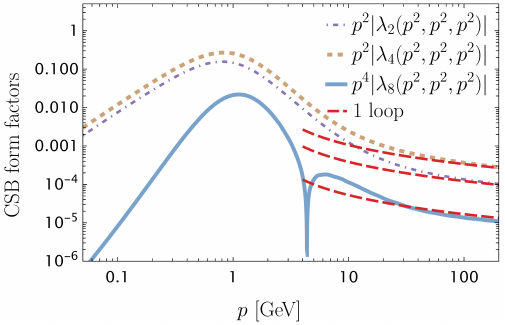}
\caption{SDE solution for the dimensionless combinations of quantum form factors, $p^{n_i}\lambda_i$ with $i=2,\ldots,8$ and $n_i$ defined below \1eq{lambda_i_1loop}, to their RG-improved one--loop counterparts given in \2eqs{lambda_CS_RG}{lambda_CSB_RG} (red-dashed). The CS and CSB form factors are shown in the left and right panels, respectively. For the CSB ones we plot the absolute value; $\lambda_{2,4}$ are negative for all $p$, while $\lambda_8$ is negative in the infrared, and positive in the ultraviolet.}
\label{lambda_i_vs_pert}
\end{figure}

The resulting non-perturbative coupling reproduces the two-loop running of \1eq{alpha_2loop} (red dashed) for all $p\gtrapprox 5$~GeV. This agreement with the two--loop running provides an independent consistency check of the value of $\Lambda_\srm{MOM}$ used throughout this analysis [see item \ref{inp2} of Subsec.~\ref{subsec:setup}].


Finally, we examine the quantum vertex form factors, $\lambda_i$, with $i=2,\ldots,8$, whose ultraviolet behavior is not covered by the asymptotic analysis of Sec.~\ref{sec:uv_behavior}. 

To facilitate comparisons, in \fig{lambda_i_vs_pert} we plot the dimensionless combinations $p^{n_i}\lambda_i$, where the exponents $n_i$ are specified below \1eq{lambda_i_1loop}. We consider separately the CS form factors (left panel) and the CSB ones (right panel), displaying only the results for $m\neq 0$. In both cases, the SDE solutions reproduce the ultraviolet behavior predicted by the RG-improved one-loop expressions of \2eqs{lambda_CS_RG}{lambda_CSB_RG}, including their relative signs, magnitudes, and momentum-dependence. An interesting example is provided by $\lambda_8$, which, despite being negative in the infrared, becomes positive at large momenta, in accordance with its perturbative prediction (see discussion in \ref{res2} of Sec.~\ref{res}). In conclusion, the ultraviolet behavior of the full vertex is recovered not only at the level of its classical form factor, but also across its quantum tensor structures.

\bibliography{main.bbl}

\end{document}